\documentclass[a4paper,11pt]{article}
\usepackage[
  left=2.2cm,
  right=2.2cm,
  top=2cm,
  bottom=2.5cm,
  footskip=35pt 
]{geometry}

\renewcommand{\arraystretch}{1.2}

\usepackage{caption}
\DeclareCaptionFormat{myformat}{%
  #1#2#3\par\vspace{4pt}\centerline{\rule{0.77\linewidth}{0.4pt}}
}
\usepackage[titles]{tocloft}
\renewenvironment{abstract}
  {\small
   \begin{center}\bfseries\abstractname\vspace{-0.2em}\end{center}
   \list{}{\setlength{\leftmargin}{0.6cm}\setlength{\rightmargin}{\leftmargin}}%
   \item\relax}
  {\endlist}

\usepackage[T1]{fontenc}
\usepackage{lmodern}
\usepackage{multirow}
\usepackage[pdftex]{graphicx}
\usepackage{amssymb}
\usepackage{amsmath}
\usepackage{cite}
\usepackage{braket}
\usepackage{slashed}
\usepackage{longtable}
\usepackage{booktabs}
\usepackage{array}
\usepackage[normalem]{ulem}
\usepackage{xurl}

\usepackage[dvipsnames]{xcolor}
\usepackage{xspace}

\usepackage{cancel}     
\usepackage{tabularx}   
\usepackage{tikz}       
\usetikzlibrary{decorations.pathmorphing,decorations.markings,arrows.meta}

\usepackage[]{hyperref}
\allowdisplaybreaks
\numberwithin{equation}{section}

\usepackage{enumitem}
\setlist[itemize]{leftmargin=*}
\setlist[enumerate]{leftmargin=*}

\makeatletter
\renewcommand\paragraph{\@startsection{paragraph}{4}{\z@}%
  {1.5ex \@plus .5ex \@minus .2ex}
  {-1em}
  {\normalfont\normalsize\bfseries}}
\makeatother

\newcommand{\refapp}[1]{\hyperref[app:#1]{App.~\ref*{app:#1}}}
\newcommand{\reffig}[1]{\hyperref[fig:#1]{Fig.~\ref*{fig:#1}}}
\newcommand{\refeq}[1]{\hyperref[eq:#1]{Eq.~(\ref*{eq:#1})}}
\newcommand{\refeqs}[2]{\hyperref[eq:#1]{Eqs.~(\ref*{eq:#1})--(\ref*{eq:#2})}}
\newcommand{\refeqa}[2]{\hyperref[eq:#1]{Eqs.~(\ref*{eq:#1})}~and~\hyperref[eq:#2]{(\ref*{eq:#2})}}
\newcommand{\refsec}[1]{\hyperref[sec:#1]{\S~\ref*{sec:#1}}}
\newcommand{\refsubsec}[1]{\hyperref[subsec:#1]{\S\ref*{subsec:#1}}}
\newcommand{\reftab}[1]{\hyperref[tab:#1]{Table~\ref*{tab:#1}}}

\newcommand{\B}{\mathcal{B}}

\renewcommand{\L}{\mathcal{L}}
\newcommand{\cO}{\mathcal{O}}
\newcommand{\T}{\mathcal{T}}

\newcommand{\QCD}{\text{QCD}}

\newcommand{\GeV}{\text{GeV}}

\renewcommand{\O}{\mathcal{O}}
\newcommand{\A}{\mathcal{A}}
\newcommand{\QED}{\text{QED}}

\newcommand{\FM}[2][B\to M]{\ensuremath{\mathcal{F}^{#1}_{#2}}}
\newcommand{\HM}[2][B\to M]{\ensuremath{\mathcal{H}^{#1}_{#2}}}
\newcommand{\GM}[2][B\to M]{\ensuremath{\mathcal{G}^{#1}_{#2}}}
\newcommand{\KM}[2][B\to M]{\ensuremath{\mathcal{K}^{#1}_{#2}}}

\newcommand{\bs}[1]{\boldsymbol{#1}}
\renewcommand{\bf}[1]{\textbf{#1}}

\begin{document}

\thispagestyle{empty}

\begin{center}
\fontsize{15}{20}\selectfont
\bf{
\boldmath
Interplay between $b\to d$ and $b\to s$ transitions\\ in the Standard
Model and in a $Z^\prime$ Model}
\end{center}

\vspace{-1mm}

\begin{center}
{Ben Allanach$^{\,a}$, Nico Gubernari$^{\,b}$, and Elie Hammou$^{\,c}$}\\[5mm]
{\it\small
{$^{\, a}$}
DAMTP, University of Cambridge, Wilberforce Road, Cambridge, CB3 0WA, United Kingdom
\\[1mm]
{$^{\, b}$}
Helmholtz-Institut f\"ur Strahlen- und Kernphysik, Universit\"at Bonn, 53115 Bonn, Germany
\\[1mm]
{$^{\, c}$}
Nikhef Theory Group, Science Park 105, 1098 XG Amsterdam, The Netherlands
\\[2mm]
E-mail:{\textnormal{
    \texttt{ben.allanach.work@gmail.com},
    \texttt{nicogubernari@gmail.com},
    \texttt{e.hammou@nikhef.nl}}}
}
\end{center}

\vspace{-1mm}
\begin{abstract}\noindent
\noindent
The branching fractions and angular observables of $b\to s\mu^+\mu^-$ decays exhibit persistent tensions with state-of-the-art Standard Model (SM) predictions.
These tensions can be explained by either new physics (NP) or underestimated hadronic effects, as both can mimic a shift in the Wilson coefficient $C_9$.
To distinguish between these two explanations, we perform a combined analysis of $b\to s$ and $b\to d$ transitions.
The hadronic effects known as charm-loop contributions arise through analogous mechanisms in both transitions and are therefore expected to affect $b\to s$ and $b\to d$ decays in a correlated way, whereas NP contributions need not exhibit such a correlation.
We confront both explanations with an updated set of $b\to s\ell^+\ell^-$ and $b\to d\ell^+\ell^-$ measurements, including the latest LHCb and CMS results, in the finest available binning.
We find that both a residual charm-loop contribution, parametrised through a shift $\Delta C_9(q^2)$, and the Plan~B $Z^\prime$ Model, extended here to include $b\to d$ transitions, provide a significantly better description of the data than state-of-the-art SM predictions, with an improvement of $\sim 7\sigma$.
Interestingly, current $B^+\to\pi^+\mu^+\mu^-$ data mildly disfavour a charm-loop contribution common to both transitions.
Future measurements can tell the two explanations apart: the ratio of $B\to\pi\mu^+\mu^-$ and $B\to K\mu^+\mu^-$ branching fractions tests the correlation between the two transitions, while lepton-flavour-universality ratios can be lowered only by the $Z^\prime$.
For instance, with the projected LHCb Upgrade~II dataset, $R_K$ alone is expected to separate the SM and the Plan~B $Z^\prime$ Model by about~$6\sigma$.
\end{abstract}

\vspace*{-0.2cm}
\tableofcontents

\newpage

\section{Introduction}
\label{sec:intro}

For more than a decade, the rare decays mediated by the transition $b\to s\ell^+\ell^-$ have been at the centre of the search for physics beyond the Standard Model (SM).
Flavour-changing neutral-current $b\to s$ transitions have been a cornerstone of SM tests since the first observation of the radiative penguin decay $B\to K^*\gamma$ by CLEO~\cite{CLEO:1993nic}, and the semileptonic mode $B\to K\ell^+\ell^-$ was observed by Belle in 2001~\cite{Belle:2001oey}.
This central role stems from their strong suppression in the SM: they arise
only through loops and are suppressed by small CKM matrix elements, so that heavy new particles can compete with the SM amplitude even if their masses lie far beyond the reach of direct searches, which makes them sensitive probes of new physics (NP)~\cite{Buchalla:1995vs,Altmannshofer:2008dz,Isidori:2010kg}.
The interest grew strongly after LHCb reported a deviation in the angular observable $P'_5$ in 2013~\cite{LHCb:2013ghj} and a hint of lepton-flavour-universality violation in $R_K$ in 2014~\cite{LHCb:2014vgu}.
This triggered intense activity in model building~\cite{Hiller:2014yaa,Glashow:2014iga,Greljo:2015mma,Barbieri:2015yvd,Crivellin:2016ejn,Bordone:2017bld}, until an updated
analysis in 2022 found the lepton-flavour-universality ratios to be
compatible with SM predictions~\cite{LHCb:2022qnv,LHCb:2022vje}.
However, the tensions in the branching fractions and angular observables remain and keep $b \to s \ell^+\ell^-$ decays as a
focus of attention~\cite{Capdevila:2023yhq,Crivellin:2023zui}.
Among the $b\to s\ell^+\ell^-$ decays, $B\to K^{(*)}\mu^+\mu^-$ are an ideal laboratory: they occur roughly once in a million $B$ decays, the two muons give a clean signature even at hadron colliders, and the angular distribution of $B\to K^*\mu^+\mu^-$ offers a whole set of observables, each probing a different combination of short-distance couplings~\cite{Altmannshofer:2008dz,Descotes-Genon:2012isb,Altmannshofer:2026cwk}.
Over the past fifteen years, observables in $B\to K^{(*)}\mu^+\mu^-$ and
$B_s\to\phi\mu^+\mu^-$ decays have
been precisely measured at LHCb~\cite{LHCb:2014cxe,LHCb:2020lmf,LHCb:2020gog,LHCb:2021zwz,LHCb:2021xxq,LHCb:2025mqb}, CMS~\cite{CMS:2017rzx,CMS:2024atz,CMS:2024syx}, ATLAS~\cite{ATLAS:2018gqc}, CDF~\cite{CDF:2012qwd}, and Belle~\cite{Belle:2016fev,BELLE:2019xld,Belle:2019oag}.

The precision of the SM predictions is limited by hadronic effects.
The local form factors, which describe the matrix elements of quark currents, are computed using lattice QCD~\cite{Horgan:2013hoa,Bailey:2015dka,Parrott:2022rgu} and light-cone sum rules~\cite{Bharucha:2015bzk,Gubernari:2018wyi}, with their associated uncertainties generally considered to be well under control.
The non-local contributions are more challenging to determine reliably, as they arise from the interplay of four-quark operators with the electromagnetic current and introduce substantial systematic uncertainties in the theoretical predictions.
Of particular relevance are the so-called charm-loop contributions, in which a $c\bar c$ pair couples to the lepton pair through a virtual photon~\cite{Beneke:2001at,Khodjamirian:2010vf,Khodjamirian:2012rm,Gubernari:2020eft,Gubernari:2022hxn}.
Their effect on the decay amplitude can mimic a shift in the Weak Effective Theory (WET) Wilson coefficient $C_9$.
However, it is equivalent to such a shift only if the contribution is independent of $q^2$, the final-state meson, and its helicity, which is not guaranteed.
The charm-loop contributions also include long-distance effects, such as the rescattering of charmed-meson pairs, which has been discussed in Refs.~\cite{Ciuchini:2022wbq,Mutke:2024tww}.
Explicit estimates find these effects small unless the strong phases of different contributions conspire~\cite{Isidori:2024lng,Isidori:2025dkp}.
Dispersive approaches must also account for anomalous thresholds, which, however, do not appear to change this picture significantly~\cite{Lucha:2006vc,Mutke:2024tww,Gopal:2024mgb,Gubernari:2026sqc,Hoferichter:2026jlh}.
A strategy to compute the full non-local contributions in lattice QCD has recently been developed~\cite{Frezzotti:2025hif}.

Despite these uncertainties, the measurements show a consistent pattern of tensions with the SM predictions.
The branching fractions of $B\to K\mu^+\mu^-$, $B\to K^*\mu^+\mu^-$, and $B_s\to\phi\mu^+\mu^-$ lie below the predictions at low and at high $q^2$~\cite{LHCb:2014cxe,LHCb:2021zwz,CMS:2024syx,Parrott:2022zte,Gubernari:2022hxn}, and the angular observable $P'_5$ deviates from its prediction in the region $4\lesssim q^2\lesssim8\,\GeV^2$~\cite{LHCb:2013ghj,LHCb:2015svh,LHCb:2020lmf,LHCb:2025mqb,CMS:2024atz}.
Since the lepton-flavour-universality ratios, such as $R_K$ and $R_{K^{*0}}$, are compatible with SM predictions~\cite{LHCb:2022qnv,LHCb:2022vje,CMS:2024syx,LHCb:2025ilq,LHCb:2026hjr}, these tensions suggest an effect that is common to both di-electron and di-muon final states.
Global fits to WET coefficients describe these tensions as shifts of the
Wilson coefficients, mainly of
$C_9$~\cite{Descotes-Genon:2013wba,Altmannshofer:2013foa,Capdevila:2017bsm,Altmannshofer:2021qrr,Gubernari:2022hxn}, and,
after the updated lepton-flavour-universality measurements, prefer a negative shift in \(C_9\) of order one relative to its SM value~\cite{Ciuchini:2022wbq,Alguero:2023jeh,Hurth:2023jwr,Ciuchini:2026hxy}.

Clarifying the origin of these tensions is therefore of paramount importance for progress in the field.
Both short-distance NP contributions, such as those arising from a heavy $Z^\prime$ boson~\cite{Gauld:2013qba,Buras:2013qja,Altmannshofer:2014cfa,Crivellin:2015mga,Crivellin:2015lwa,Falkowski:2015zwa,Celis:2015ara,Bonilla:2017lsq,Alonso:2017uky,Allanach:2018lvl,Allanach:2020kss,Greljo:2021xmg,Greljo:2021npi,Allanach:2023uxz,Allanach:2024ozu}, and underestimated charm-loop effects can produce similar patterns in the observables, making them difficult to distinguish using current measurements alone~\cite{Jager:2012uw,Lyon:2014hpa,Ciuchini:2015qxb,Jager:2017gal,Ciuchini:2022wbq}.
Several strategies have been proposed to separate the two: improved predictions of the non-local contributions~\cite{Gubernari:2020eft,Gubernari:2022hxn,Hurth:2025neo}, data-driven analyses that test the $q^2$ and helicity dependence of the shift in $C_9$~\cite{Bordone:2024hui,Bordone:2026wov,Altmannshofer:2026cwk}, amplitude analyses that fit short- and long-distance contributions together~\cite{LHCb:2016due,LHCb:2023gpo,LHCb:2023gel,LHCb:2024onj}, and comparisons of inclusive and exclusive decays~\cite{Alvarez-Cartelle:2026nhp}.
So far, these analyses find no significant $q^2$ or helicity
dependence~\cite{Bordone:2024hui,Bordone:2026wov,Altmannshofer:2026cwk}, as
expected for a short-distance NP effect, although a constant hadronic contribution cannot be excluded.

In this paper, instead of refining the theory predictions for $b\to s\ell^+\ell^-$ decays, we follow a complementary approach and study them together with $b\to d\ell^+\ell^-$ decays.
These transitions are further suppressed by CKM elements, but the decay $B^+\to\pi^+\mu^+\mu^-$ has been observed and is now measured differentially~\cite{LHCb:2012de,LHCb:2015hsa,LHCb:2026huw,LHCb:2026xvw}, and evidence for $B_s\to\bar K^{*0}\mu^+\mu^-$ and $B^+\to\pi^+e^+e^-$ has been reported~\cite{LHCb:2018rym,LHCb:2026dfm}.
Their SM predictions involve the same kinds of hadronic effects~\cite{Ali:2013zfa,Hambrock:2015wka,FermilabLattice:2015cdh}, and model-independent analyses have shown that combining $b\to d$ with $b\to s$ data tests the flavour structure of possible NP~\cite{Rusov:2019ixr,Bause:2022rrs,Biswas:2022lhu}.

The central idea of this work is that hadronic charm-loop effects and NP contributions may produce distinct patterns in the observables.
The charm-loop effects arise in the same way in $b\to s$ and $b\to d$
transitions, so that we may fix their residual contribution to $b\to d$ decays
by their contribution to $b\to s$ decays up to small
$SU(3)$-breaking effects.
They also couple to leptons only through the photon and are therefore lepton-flavour universal.
An NP contribution need not respect these relations.
We parametrise the residual charm-loop contribution, i.e.\ the part not
captured by the perturbative and factorisable contributions implemented in
the \texttt{flavio} computer program~\cite{Straub:2018kue}, as a $q^2$-dependent shift $\Delta C_9(q^2)$, and fit it in three scenarios of decreasing flexibility to an updated set of $b\to s\ell^+\ell^-$ and $b\to d\ell^+\ell^-$ measurements in the finest available bins.
As an NP benchmark, we consider the Plan~B $Z^\prime$ Model~\cite{Allanach:2023uxz}, in which a TeV-scale $Z^\prime$ couples to third-family quarks and first- and second-family leptons through family non-universal interactions.
Its mass can be as low as $1.2$~TeV~\cite{Allanach:2024jls}, and it describes the $b\to s\ell^+\ell^-$ data well~\cite{Allanach:2023uxz,Allanach:2024ozu}.
We extend the model by a $d$--$b$ mixing angle and a $CP$-violating phase, so that it predicts correlated but independent effects in $b\to s$ and $b\to d$ transitions and in $B_s$, $B_d$, and $K$ meson mixing.
We find that both interpretations improve the description of the data by about
$7\sigma$ with respect to the SM, so that the present fit quality does not single
out one of them.\footnote{%
    Here and in the following, `SM' refers to predictions that include charm-loop contributions as implemented in the default \texttt{flavio}~\cite{Straub:2018kue} setup.
    In this setup, factorisable charm-loop contributions are included explicitly, while non-factorisable contributions are accounted for only through theoretical uncertainties, with their central values set to zero, see \refsec{SM_pred}.
}
We then identify the observables that can distinguish them, in particular the lepton-flavour-universality ratios and the ratio of $B\to\pi\mu^+\mu^-$ and $B\to K\mu^+\mu^-$ branching fractions, and estimate the reach of future measurements at the HL-LHC and the FCC-ee.

This paper is organised as follows.
In \refsec{SM_pred} we review the WET for $b\to q\ell^+\ell^-$ decays and introduce our parametrisation of the residual charm-loop contributions.
In \refsec{Zp_model} we describe the Plan~B $Z^\prime$ Model and its matching onto the Standard Model Effective Field Theory (SMEFT) and the WET.
In \refsec{fit_results} we present the experimental inputs and the fits, compare the two interpretations, and discuss future prospects.
We conclude in \refsec{conclusion}.
\section{Weak effective theory and parametrisation of non-local effects}
\label{sec:SM_pred}

The amplitudes of rare $B$ decays induced by $b\to q\ell^+\ell^-$, with $q=d,s$, depend on two ingredients.
The first is short-distance physics, encoded in the Wilson coefficients of the WET.
The second is long-distance physics, encoded in hadronic matrix elements, which include local form factors and non-local contributions such as charm loops.
In this section we fix our conventions and summarise the nuisance-parameter
description used in our \texttt{flavio} fits.
All predictions are computed with a modified version of \texttt{flavio}~\cite{Straub:2018kue}, based on release v2.6.2, and the likelihoods are built with a modified version of \texttt{smelli}~\cite{Aebischer:2018iyb}, based on release v2.4.2.
Both are publicly available at \url{https://github.com/gubernari/flavio} and \url{https://github.com/gubernari/smelli}.
The changes to the theory predictions are described in \refsubsec{flavio_param}, those to the experimental inputs in \refsubsec{dataset}.

\subsection{Weak effective theory}

Below the electroweak scale, the relevant effective theory is the WET:
\begin{align}
    \L_{\rm WET}^{qb\ell\ell}
    =
    \L_{\QED}+\L_{\QCD}+\L_{D=6}^{qb\ell\ell}
    \,,
\end{align}
where $\L_{\QED}$ and $\L_{\QCD}$ are the Lagrangians describing electromagnetic and strong interactions among leptons and the five active quark flavours, and $\L_{D=6}^{qb \ell\ell}$ contains the dimension-six WET operators for $b\to q\ell^+\ell^-$  transitions.
Charge-conjugate modes are implied throughout.
Restricting ourselves to the structures that enter the SM analysis, we write
\begin{align}
\label{eq:LD6}
    \L_{D=6}^{qb\ell\ell}
    =
    \frac{4G_F}{\sqrt{2}}
    \left[
        \lambda_t^q
        \left(
            \sum_{i=1}^2 C_i \cO_i^c
            +
            \sum_{i=3}^{10} C_i \cO_i
        \right)
        +
        \lambda_u^q
        \left(
            \sum_{i=1}^2 C_i \left( \cO_i^c-\cO_i^u \right)
        \right)
    \right]
    + \text{h.c.}
    \,,
\end{align}
where $G_F$ is the Fermi constant and $\lambda_p^q:=V_{pb}V_{pq}^*$.
We use the operator basis of Ref.~\cite{Chetyrkin:1996vx}:
\begin{align}
    \cO_1^p
    &:=
    (\bar q_L \gamma_\mu T^a p_L)(\bar p_L \gamma^\mu T^a b_L)
    \,, &
    \cO_2^p
    &:=
    (\bar q_L \gamma_\mu p_L)(\bar p_L \gamma^\mu b_L)
    \,, \nonumber\\
    \cO_3
    &:=
    (\bar q_L \gamma_\mu b_L)\sum_p(\bar p \gamma^\mu p)
    \,, &
    \cO_4
    &:=
    (\bar q_L \gamma_\mu T^a b_L)\sum_p(\bar p \gamma^\mu T^a p)
    \,, \nonumber\\
    \cO_5
    &:=
    (\bar q_L \gamma_\mu \gamma_\nu \gamma_\rho b_L)
    \sum_p(\bar p \gamma^\mu \gamma^\nu \gamma^\rho p)
    \,, &
    \cO_6
    &:=
    (\bar q_L \gamma_\mu \gamma_\nu \gamma_\rho T^a b_L)
    \sum_p(\bar p \gamma^\mu \gamma^\nu \gamma^\rho T^a p)
    \,, \nonumber\\
    \cO_7
    &:=
    \frac{e}{16\pi^2} m_b (\bar q_L \sigma^{\mu\nu} b_R) F_{\mu\nu}
    \,, &
    \cO_8
    &:=
    \frac{g_s}{16\pi^2} m_b (\bar q_L \sigma^{\mu\nu} T^a b_R) G_{\mu\nu}^a
    \,, \nonumber\\
    \cO_9
    &:=
    \frac{e^2}{16\pi^2}
    (\bar q_L \gamma_\mu b_L)(\bar\ell\gamma^\mu\ell)
    \,, &
    \cO_{10}
    &:=
    \frac{e^2}{16\pi^2}
    (\bar q_L \gamma_\mu b_L)(\bar\ell\gamma^\mu\gamma_5\ell)
    \,.
\end{align}
Here $p=u,c$ in $\cO_{1,2}^p$, while the sums in $\cO_{3\text{--}6}$ run over all quark flavours except the top quark.
The chiral fields are $q_{L,R}:=P_{L,R}\,q$, with $P_{L,R}:=(1\mp\gamma_5)/2$, and $\sigma_{\mu\nu}:=\frac{i}{2}[\gamma_\mu,\gamma_\nu]$.
The electromagnetic and strong couplings are $e$ and $g_s$, $F_{\mu\nu}$ and $G^a_{\mu\nu}$ are the photon and gluon field-strength tensors, and $T^a$ ($a=1,\ldots,8$) are the $SU(3)_c$ generators.
The covariant derivative is $D_\mu q:=(\partial_\mu+ieQ_qA_\mu+ig_sT^aG^a_\mu)\,q$, where $A_\mu$ and $G^a_\mu$ are the photon and gluon fields and $Q_q$ is the electric charge of quark $q$ in units of $e$.
The $b$-quark mass $m_b\equiv m_b(\mu)$ is defined in the $\overline{\rm MS}$ scheme, where $\mu$ is the renormalisation scale, which we set to $\mu=4.8\,\GeV$.

\subsection{Non-local hadronic matrix elements}

For $\bar B\to M \ell^+\ell^-$ decays
the amplitude can be written as (see, e.g., Refs.~\cite{Altmannshofer:2008dz,Khodjamirian:2012rm,Gubernari:2022hxn})
\begin{multline}
\label{eq:amplitude}
    \A^{M\ell\ell}
    =
    \frac{G_F \alpha_e \lambda_t^q}{\sqrt{2}\pi}
    \bigg\{
        \left(C_9 L_V^\mu + C_{10} L_A^\mu\right) \FM[B\to M]{\mu}
        -
        2 i m_b \frac{L_V^\mu}{q^2} C_7 \FM[B\to M]{T,\mu}
    \\
        -
        16\pi^2 \frac{L_V^\mu}{q^2}
        \left[
            \left(1+\epsilon_u\right)\HM{\mu}
            + \GM{\mu}
            - \epsilon_u\KM{\mu}
        \right]
    \bigg\}
    \,,
\end{multline}
with $\epsilon_u:=\lambda_u^q/\lambda_t^q=V_{ub}V_{uq}^*/(V_{tb}V_{tq}^*)$, $\alpha_e:=e^2/(4\pi)$, $L_{V(A)}^\mu:=\bar u_\ell(q_1)\gamma^\mu(\gamma_5)v_\ell(q_2)$, and $q^2$ the di-lepton invariant mass squared.
The local  matrix elements are
\begin{align}
    \FM{\mu}(k,q)
    &:=
    \langle M(k)|\bar q \gamma_\mu P_L b|\bar B(q+k)\rangle
    \,, \label{eq:def-Fmu}\\
    \FM{T,\mu}(k,q)
    &:=
    \langle M(k)|\bar q \sigma_{\mu\nu} q^\nu P_R b|\bar B(q+k)\rangle
    \,, \label{eq:def-FTmu}
\end{align}
while the non-local contributions are decomposed as
\begin{align}
    \label{eq:Hpmu}
    \HM{\mu}(k,q) &:= \sum_p \HM{p,\mu}(k,q)
    \\*
    &=
    i \sum_p Q_p \int d^4x\, e^{i q\cdot x}
    \bra{M(k)}
    \T \left\{
        \bar p \gamma_\mu p(x),
        \left(C_1 \cO_1^c + C_2 \cO_2^c\right)(0)
    \right\}
    \ket{\bar B(q+k)}
    , \nonumber\\
    \label{eq:Gpmu}
    \GM{\mu}(k,q) &:= \sum_p \GM{p,\mu}(k,q)
    \\*
    &=
    i \sum_p Q_p \int d^4x\, e^{i q\cdot x}
    \bra{M(k)}
    \T \left\{
        \bar p \gamma_\mu p(x),
        \left(\sum_{i=3}^{6} C_i \cO_i + C_8 \cO_8\right)(0)
    \right\}
    \ket{\bar B(q+k)}
    , \nonumber\\
    \label{eq:Kpmu}
    \KM{\mu}(k,q) &:= \sum_p \KM{p,\mu}(k,q)\\*
    &=
    i \sum_p Q_p \int d^4x\, e^{i q\cdot x}
    \bra{M(k)}
    \T \left\{
        \bar p \gamma_\mu p(x),
        \left(C_1 \cO_1^u + C_2 \cO_2^u\right)(0)
    \right\}
    \ket{\bar B(q+k)}
    , \nonumber
\end{align}
with $p=u,d,s,c,b$.
Both the local and the non-local matrix elements are usually decomposed into scalar functions of $q^2$, the local form factors $\FM{\lambda}$ and the non-local form factors $\HM{\lambda}$, where $\lambda$ labels the polarisation of the final-state meson (see, e.g., Ref.~\cite{Gubernari:2022hxn}).
We use the definitions of Appendix~A of Ref.~\cite{Gubernari:2022hxn}.
The term $\HM{\mu}$, which is the focus of this work, is commonly referred to as the \emph{charm-loop} contribution, while $\KM{\mu}$ denotes the analogous up-quark contribution.
This terminology originates from the leading-order contraction of the $c$ and $\bar c$ fields in $\cO_{1,2}^c$ with the charm-quark component of the electromagnetic current, giving rise to a closed charm-quark loop coupled to a virtual photon.

The charm-loop contribution $\HM{\mu}$ arises in the same way in $b\to s$ and $b\to d$ transitions: the operators $\cO_{1,2}^c$ create a $c\bar c$ pair, which then annihilates into the photon.
The only difference is whether an $s$ or a $d$ quark ends up in the final meson.
Hence, for example, $\HM[B\to K]{\mu}$ and $\HM[B\to\pi]{\mu}$ are related by $SU(3)$ flavour symmetry and become equal in the $SU(3)$ limit.
The non-local matrix elements have large theory uncertainties, so $SU(3)$-breaking effects are small in comparison and we neglect them.
As \refeq{amplitude} shows, the two transitions differ mainly in the CKM ratio $\epsilon_u$.
The CKM counting explains why the distinction between $\HM{\mu}$ and $\KM{\mu}$ matters much more for $b\to d$ than for $b\to s$ transitions:
\begin{equation}
\lambda_u^d \sim \O(\lambda_W^3),
\qquad
\lambda_t^d \sim \O(\lambda_W^3),
\qquad
\lambda_u^s \sim \O(\lambda_W^4),
\qquad
\lambda_t^s \sim \O(\lambda_W^2),
\end{equation}
with the Wolfenstein parameter $\lambda_W:=|V_{us}|\simeq 0.225$.
Hence $\epsilon_u\sim\O(1)$ for $b\to d$ and $\epsilon_u\sim\O(\lambda_W^2)$ for $b\to s$.
Therefore, $\HM{\mu}$ and $\KM{\mu}$ enter at the same parametric order for $b\to d\ell^+\ell^-$, while the $\KM{\mu}$ term is CKM suppressed with respect to $\HM{\mu}$ for $b\to s\ell^+\ell^-$.

As shown in Refs.~\cite{Beneke:2001at,Khodjamirian:2012rm,Gubernari:2022hxn,Hurth:2025neo}, the contribution of $\GM{\mu}$ is numerically subleading in the SM.
In particular, perturbative factorisable contributions from $\cO_{3\text{--}6}$ can be absorbed into the effective coefficient $C_9^{\rm eff}(q^2)$, penguin-annihilation topologies are suppressed by small Wilson coefficients, and the contribution of $\cO_8$ is also numerically subleading.
We retain the perturbative contributions implemented in \texttt{flavio}, as well as its QCD-factorisation contributions from weak annihilation and spectator scattering for $B\to V\ell^+\ell^-$ at low $q^2$.
Throughout this paper, we neglect additional non-local contributions associated with $\GM{\mu}$ beyond this treatment.

\subsection{Parametrisation of non-local matrix elements in \texttt{flavio}}
\label{subsec:flavio_param}

We use the factorised perturbative contributions implemented in \texttt{flavio}~\cite{Straub:2018kue}, which follows Ref.~\cite{Beneke:2001at}, and have modified \texttt{flavio} to parametrise the residual charm-loop effects through effective shifts in the Wilson coefficient $C_9$ at the amplitude level.
This treatment is inspired by Ref.~\cite{Altmannshofer:2014rta} and the original \texttt{flavio} implementation, although we adopt a slightly different parametrisation of the non-local effects, as described below.

We define the residual charm-loop contribution in terms of the form factors $\FM{\lambda}$ and $\HM{\lambda}$ introduced above.
For pseudoscalar final states, it is defined through
\begin{align}
    \HM[B\to P]{0}(q^2) = \HM[B\to P]{0,{\rm fac}}(q^2) - \frac{q^2}{32\pi^2 m_B^2}\,\Delta C_9(q^2)\,\FM[B\to P]{0}(q^2).
\end{align}
This relation defines $\Delta C_9(q^2)$ as the effective, process-dependent shift generated by the residual non-local charm matrix element after subtracting the factorisable contribution; it is a hadronic nuisance function, not a shift of the process-independent WET Wilson coefficient.
For vector final states, the same construction holds helicity by helicity,
\begin{align}
    \HM[B\to V]{\lambda}(q^2) = \HM[B\to V]{\lambda,{\rm fac}}(q^2) - \frac{q^2}{32\pi^2 m_B^2}\,\Delta C_{9,\lambda}(q^2)\,\FM[B\to V]{\lambda}(q^2),
\end{align}
so that the effective shift is in general helicity dependent.
Ref.~\cite{Gubernari:2022hxn} uses the transversity basis $\lambda=\perp,\parallel,0$, whereas the \texttt{flavio} angular amplitudes are written in the helicity basis $\lambda=+,-,0$.
For the longitudinal amplitude the two conventions coincide.
For the transverse amplitudes, however, the effective shifts must be converted, e.g.\ when comparing our fitted coefficients with the predictions of Ref.~\cite{Gubernari:2022hxn}, at the level of the products $\Delta C_{9,\lambda}\FM[B\to V]{\lambda}$.
This is because \texttt{flavio}'s $+$ and $-$ amplitudes are proportional
to the local-form-factor combinations $\FM[B\to V]{\parallel}-\FM[B\to
  V]{\perp}$ and $\FM[B\to V]{\parallel}+\FM[B\to V]{\perp}$, respectively,
up to the
common phase and sign conventions of the helicity amplitudes.
The corresponding conversion is therefore
\begin{align}
    \Delta C_{9,+}(q^2)
    &=
    \frac{
        \FM[B\to V]{\parallel}(q^2)\Delta C_{9,\parallel}(q^2)
        -\FM[B\to V]{\perp}(q^2)\Delta C_{9,\perp}(q^2)
    }{
        \FM[B\to V]{\parallel}(q^2)-\FM[B\to V]{\perp}(q^2)
    },
    \\
    \Delta C_{9,-}(q^2)
    &=
    \frac{
        \FM[B\to V]{\parallel}(q^2)\Delta C_{9,\parallel}(q^2)
        +\FM[B\to V]{\perp}(q^2)\Delta C_{9,\perp}(q^2)
    }{
        \FM[B\to V]{\parallel}(q^2)+\FM[B\to V]{\perp}(q^2)
    }.
\end{align}

In \texttt{flavio} the factorised parts of the four-quark contributions $\HM{\mu}$, $\GM{\mu}$, and $\KM{\mu}$ are absorbed into the effective coefficient
\begin{align}
    \label{eq:C9eff}
    C_{9,\rm eff}^{\rm pert}(q^2) = C_9 + Y(q^2) + \epsilon_u\,Y_u(q^2) + \delta C_9^{\rm pert}(q^2),
\end{align}
where $\epsilon_u$ is defined in \refeq{amplitude}.
The function $Y$ contains the factorised parts of $\HM{\mu}$ and $\GM{\mu}$, while $\epsilon_u Y_u$ contains those of $\epsilon_u(\HM{\mu}-\KM{\mu})$, with
\begin{align}
    Y_u(q^2)
    =
    \left(\frac{4}{3}C_1 + C_2\right)
    \left[h(q^2,m_c,\mu)-h(q^2,0,\mu)\right].
\end{align}
Both functions are defined in \nolinkurl{flavio.physics.bdecays.matrixelements}.
Here $\delta C_9^{\rm pert}$ denotes the higher-order perturbative matrix-element correction implemented as \nolinkurl{matrixelements.delta\_C9}; it is distinct from the fitted hadronic nuisance function $\Delta C_9$ defined above.
The latter is added separately to the vector helicity amplitudes and is only amplitude-equivalent to a process-dependent shift in $C_9$.
For $B\to V\ell^+\ell^-$ at low $q^2$, \texttt{flavio} also includes the standard factorised spectator-scattering contribution from QCD factorisation~\cite{Beneke:2001at}.
Since our focus is on charm-loop effects, we assume that the light-quark contribution $\KM{\mu}$ is adequately described by the factorised calculation and vary only the residual charm-loop contribution $\HM{\mu}$.
Accordingly, the non-local nuisance parameters introduced below, and fitted in both $b\to d\ell^+\ell^-$ and $b\to s\ell^+\ell^-$ transitions, describe charm-loop effects only.
Since $\Delta C_9$ is defined relative to the local form factor, the $SU(3)$ relation between the charm loops discussed above carries over to $\Delta C_9$.
We can therefore use the same function for both decays, e.g.\ $\Delta C_9^{B\to K}=\Delta C_9^{B\to\pi}$.
As discussed previously, the $SU(3)$-breaking effects neglected here are small compared to the uncertainties associated with the non-local matrix elements themselves.

For $b\to d$ transitions, \refeq{amplitude} shows that $\Delta C_9$ enters the physical amplitude multiplied by $(1+\epsilon_u)$.
Since $\epsilon_u$ is complex and $|\epsilon_u|\approx0.4$ for $b\to d$, the physical correction is complex even though the fitted coefficients are real.
For $b\to s$ transitions, $|\epsilon_u|\approx0.02$ is negligible and $\Delta C_9$ is applied directly.
Once more precise data on $b\to d\ell^+\ell^-$ transitions become available, a combined fit of the two sets of hadronic parameters entering $\KM{\mu}$ and $\HM{\mu}$ will be advisable.
\medskip

In \texttt{flavio}, the parametrisation of $\Delta C_9$ distinguishes between the low-$q^2$ ($q^2\leq 9\,\mathrm{GeV}^2$) and high-$q^2$ ($q^2>14\,\mathrm{GeV}^2$) regions, assigning a priori independent parameters to each.
In the intermediate region, no residual correction is introduced.
At low $q^2$, however, we only use bins with $q^2\leq 6\,\mathrm{GeV}^2$, because the factorised treatment of the charm loop on which the low-$q^2$ predictions rely is not well controlled closer to the $c\bar c$ threshold~\cite{Beneke:2001at,Gubernari:2022hxn}.
At high $q^2$, we use bins with $q^2\gtrsim 14\,\mathrm{GeV}^2$ (\refsubsec{dataset}).
The coefficients are therefore determined only in these two ranges and are not used to interpolate across the charmonium region.
For pseudoscalar final states, we parametrise the residual contribution at low $q^2$ as
\begin{align}
    \Delta C_9(q^2)
    =
    \frac{a_0}{q^2}+a_1+a_2 q^2,
    \label{eq:deltaC9-low-P}
\end{align}
while at high $q^2$ we adopt a linear parametrisation,
\begin{align}
    \Delta C_9(q^2)=c_1+c_2\,(q^2-q_0^2),
    \qquad q_0^2=17\,\GeV^2.
    \label{eq:deltaC9-high-P}
\end{align}
The reference point $q_0^2$ is chosen near the centre of the fitted high-$q^2$ range, such that $c_1$ represents the correction at this point, reducing its correlation with the slope parameter $c_2$.
We assume all five coefficients to be real.
The $CP$-averaged observables used in our fit depend mainly on $\mathrm{Re}\,\Delta C_9$ through its interference with $C_9$, while an imaginary part enters only quadratically and is therefore poorly constrained by current data.
Restricting to real coefficients thus avoids introducing largely unconstrained parameters, and makes $\Delta C_9$ directly comparable to a real NP shift in $C_9$.
The coefficients $a_0$, $a_1$, $a_2$, $c_1$, and $c_2$ are given in units of $\mathrm{GeV}^2$, $1$, $\mathrm{GeV}^{-2}$, $1$, and $\mathrm{GeV}^{-2}$, respectively.

For vector final states, we introduce a similar expansion for each helicity:
\begin{align}
    \Delta C_{9,\lambda}(q^2)
    =
    \frac{a_{0,\lambda}}{q^2}
    +a_{1,\lambda}
    +a_{2,\lambda}q^2,
    \qquad
    \lambda=0,+,-,
    \label{eq:deltaC9-low-V}
\end{align}
at low $q^2$, and
\begin{align}
    \Delta C_{9,\lambda}(q^2)=c_{1,\lambda}+c_{2,\lambda}\,(q^2-q_0^2),
    \qquad
    \lambda=0,+,-,
    \label{eq:deltaC9-high-V}
\end{align}
at high $q^2$.
In our modified \texttt{flavio} version, $\Delta C_{9,\lambda}$ enters the vector amplitude multiplied by the corresponding local helicity form factor $\FM[B\to V]{\lambda}$.
Thus, for coefficients of natural size, the large-recoil suppression of the positive-helicity form factor also suppresses the $\lambda=+$ correction~\cite{Jager:2012uw}; fits with independent helicity coefficients do not impose any additional power-counting prior.
The modified version of \texttt{flavio} is based on release v2.6.2 and is publicly available at \url{https://github.com/gubernari/flavio}.
The non-local parametrisation is implemented in \nolinkurl{bpll_subleading.py} and \nolinkurl{bvll/subleading.py}, and the corresponding nuisance parameters in \nolinkurl{parameters_uncorrelated.yml}.


\subsection{Charm-loop fit scenarios}
\label{subsec:charm_fit_scenarios}

To investigate how residual charm-loop contributions can modify SM predictions, we consider three nested scenarios based on \refeqs{deltaC9-low-P}{deltaC9-high-V}.
In all scenarios, the short-distance Wilson coefficients retain their SM values, and the fitted hadronic coefficients are real and independent of the lepton flavour.
The pseudoscalar class comprises $B\to K\ell^+\ell^-$ and $B\to \pi\ell^+\ell^-$, while the vector class comprises $B\to K^*\ell^+\ell^-$ and $B_s\to\phi\ell^+\ell^-$; baryonic $\Lambda_b\to\Lambda\ell^+\ell^-$ decays are not included in these fits.
The $B_s\to K^{(*)}\ell^+\ell^-$ decays would belong to the same classes, but they do not enter the fits, since no measurements in sufficiently narrow $q^2$ bins are available for them (\refsubsec{dataset}).
Within each class, $b\to s$ and $b\to d$ decays share the same coefficients, as motivated in \refsubsec{flavio_param}; for example, $B\to K\ell^+\ell^-$ and $B\to\pi\ell^+\ell^-$ are described by the same $\Delta C_9(q^2)$.
Since the only $b\to d$ data in our fits are on $B^+\to\pi^+\mu^+\mu^-$, this choice affects only the pseudoscalar coefficients.

In all scenarios, we set the pole coefficients to zero, $a_0=a_{0,\lambda}=0$.
Since only bins with $q^2\gtrsim1\,\GeV^2$ enter the fits (\refsubsec{dataset}), the $1/q^2$ term is only weakly constrained and strongly correlated with $a_1$ over the fitted range.
Moreover, because of the factor $q^2$ multiplying $\Delta C_9$ in the non-local matrix elements, a non-zero $a_{0,\lambda}$ for vector final states contributes at $q^2=0$ like a shift of the radiative, $C_7$-like amplitude, which would have to be confronted with radiative decays such as $B\to K^*\gamma$ that are not part of these fits.
We use fits with free $a_0$ only as a cross-check.
These fits, discussed in \refsubsec{SM_params_fit}, confirm this choice: $a_0$ is poorly determined and largely degenerate with $a_1$ and~$a_2$.

The slope $c_2$ of the high-$q^2$ correction can be tested because we include the measurements above the charmonium resonances in the finest available binning (see \refsubsec{dataset} for details).
In particular, the $B^+\to K^+\mu^+\mu^-$ branching fraction enters in $1\,\GeV^2$ bins from LHCb and CMS, and the $B^0\to K^{*0}\mu^+\mu^-$ branching fraction and angular observables in $1\,\GeV^2$ bins from LHCb.
A single wide bin over the whole high-$q^2$ region would constrain only $c_1$.

In the remainder of this subsection, we define the three scenarios, starting from the most general one.
Each scenario is a special case of the previous one, obtained by imposing further relations among the coefficients.
Scenario~1 has eight free parameters, Scenario~2 four, and Scenario~3 only one.

\paragraph{Scenario 1: separate pseudoscalar and vector contributions.}
In the most general scenario, we allow the effective correction in $B\to P\ell^+\ell^-$ to differ from that in $B\to V\ell^+\ell^-$, while retaining a common correction for the three vector helicities.
With
\begin{align}
\begin{aligned}
    a_i            &= a_i^P, &\qquad
    c_j            &= c_j^P, &\qquad
    i,j            &= 1,2,
    \\
    a_{i,\lambda}  &= a_i^V, &
    c_{j,\lambda}  &= c_j^V, &
    \lambda        &= 0,+,-.
    \label{eq:charm-spin-separated}
\end{aligned}
\end{align}
Scenario~1 has eight independent parameters,
\begin{align}
    \{a_1^P,a_2^P,c_1^P,c_2^P,
      a_1^V,a_2^V,c_1^V,c_2^V\}.
\end{align}
The coefficients are common to all pseudoscalar final states and, separately, to all vector final states.
This scenario tests whether the data favour different residual charm corrections for pseudoscalar and vector final states, whose non-local matrix elements need not be proportional to their local form factors with the same coefficient.
Equality among the vector-helicity shifts preserves the large-recoil helicity hierarchy discussed above, since each $\Delta C_{9,\lambda}$ multiplies $\FM[B\to V]{\lambda}$, while imposing additional correlations among their magnitudes and $q^2$ dependences.

\paragraph{Scenario 2: universal contribution.}
We next assume a common effective charm correction for all pseudoscalar and vector meson channels described by the parametrisation, including all three vector helicities:
\begin{align}
    a_{i,\lambda}=a_i,\qquad
    c_{j,\lambda}=c_j,
    \qquad i,j=1,2,\quad \lambda=0,+,-.
    \label{eq:charm-universal}
\end{align}
The four independent parameters, 
\begin{align}
    \{a_1,a_2,c_1,c_2\},
\end{align}
are shared by all processes and, for vector final states, by all helicities.
Scenario~2 is the special case of Scenario~1 with $a_i^P=a_i^V$ and $c_j^P=c_j^V$.
It still allows independent linear $q^2$ dependences in the low- and high-$q^2$ regions.

\paragraph{Scenario 3: constant contribution.}
Finally, we restrict Scenario~2 to
\begin{align}
    a_1=c_1,\qquad a_2=c_2=0.
    \label{eq:charm-constant}
\end{align}
The correction then has a single free parameter and takes the same constant value for all channels and in both $q^2$ regions.
It mimics a real, $q^2$-independent short-distance shift of $C_9$ in the fitted $b\to s\ell^+\ell^-$ amplitudes.

\section{The Plan~B \texorpdfstring{$\boldsymbol{Z^\prime}$}{Z'} Model}
\label{sec:Zp_model}

In this section we introduce the $Z^\prime$ model used in our fits.
$Z^\prime$ explanations of the $b\to s\ell^+\ell^-$ data~\cite{Gauld:2013qba,Buras:2013qja,Altmannshofer:2014cfa,Crivellin:2015mga,Crivellin:2015lwa,Falkowski:2015zwa,Celis:2015ara,Bonilla:2017lsq,Alonso:2017uky,Allanach:2018lvl,Allanach:2020kss,Greljo:2021xmg,Greljo:2021npi,Allanach:2024ozu}, such as the Plan~B Model of Ref.~\cite{Allanach:2023uxz}, are usually tested on $b\to s$ transitions alone.
Here we bring in the $b\to d$ sector as an independent test of the $Z^\prime$ hypothesis.
To do so, we let the $Z^\prime$ couple to $b$ and $d$ quarks as well, through a new mixing angle and a complex phase.
The $Z^\prime$ then predicts correlated effects in $b\to s\ell^+\ell^-$ and $b\to d\ell^+\ell^-$ decays, and in $B_s$, $B_d$ and $K$ meson mixing.
This pattern differs from that of the residual charm-loop contributions of
\refsec{SM_pred}: their $b\to d$ effects are fixed by the $b\to s$ ones,
whereas for the $Z^\prime$ the ratio is set by a free mixing angle and phase (see \refeq{c9dbmm}).
The $b\to d$ sector can therefore help to tell a $Z^\prime$ apart from charm-loop effects.
We define the model in \refsubsec{UV_model} and \refsubsec{Zp_interactions}, introduce our mixing ansatz in \refsubsec{mixing_ansatzes}, and match the model onto the SMEFT and the WET in \refsubsec{EFT_Matching}.
We describe the fitting methodology relying on the \texttt{SMEFiT}~\cite{Giani:2023gfq,Celada:2024mcf} framework in \refsubsec{fit_methodology}.

\subsection{Gauge structure and parameters}
\label{subsec:UV_model}
The Plan~B Model~\cite{Allanach:2023uxz} extends the SM gauge group by an additional
spontaneously broken
 $U(1)_{X}$ factor, where
$X = 3B_3 - L_1 - 2L_2$ (i.e.\ thrice third-family baryon number, minus first-family lepton number, minus twice second-family lepton number).
$X$ is an anomaly-free charge assignment if three
right-handed neutrino fields are added to the model.
The spontaneous $U(1)_X$ breaking scale is assumed to be around the TeV scale,
resulting in a TeV-scale colour-singlet, electrically neutral vector boson, the
$Z^\prime$.
We also assume that the right-handed neutrinos are sufficiently heavy to decouple from the observables considered here.
We neglect kinetic mixing between the $Z^\prime$ and the hypercharge gauge boson,
assuming that it is much smaller than one~\cite{Allanach:2024ozu}. The complex SM-singlet scalar
$\theta$ that breaks the $U(1)_X$ gauge symmetry, the flavon, is assumed
not to mix with the Higgs boson. The $U(1)_X$ gauge coupling
$g_{Z^\prime}$ is related to $M_{Z^\prime}$ via
\begin{equation}
M_{Z^\prime} = g_{Z^\prime} v_\theta.
\end{equation}
Here, the charge of $\theta$ under $U(1)_X$ has been set to $+1$ and
$\theta = (v_\theta + \vartheta + i a_\theta) / \sqrt{2}$,
where $\vartheta$ is a physical real scalar flavon field and $a_\theta$ is
the would-be Goldstone boson eaten by the $Z^\prime$.

The main motivation for exploring the Plan~B Model is that it enables
\emph{tree-level} flavour-changing
neutral currents (FCNCs),
which are absent in the SM. These FCNCs appear only after
rotating the left-handed quark fields from the gauge
eigenbasis $\{d' _L\}$ to the mass eigenbasis $\{d _L\}$.
The rotation comes from the diagonalisation of the SM quark mass matrices ($3
\times 3$ matrices in family space) $M_u$ and
    {$M_d$} in
\begin{equation}
    \mathcal{L}^{\text{Yukawa}}_{\text{SM}} =  -\bar{u}'_L {M_u} u'_R -
    \bar{d}'_L {M_d} d'_R + \text{h.c.},
\end{equation}
using the unitary matrices $V_{u_L}$, $V_{d_L}$, $V_{u_R}$ and $V_{d_R}$ such that $V_{u_L}^\dagger {M_u} V_{u_R} = \text{diag}(m_u, m_c, m_t)$ and
$V_{d_L}^\dagger {M_d} V_{d_R} = \text{diag}(m_d, m_s, m_b)$ for the up
and down quarks, respectively,
where the gauge- and mass-eigenstate fields are related by
$q' = V_q q$.
\subsection{\texorpdfstring{$\boldsymbol{Z^\prime}$}{Z'} interactions}
\label{subsec:Zp_interactions}
The $Z^\prime$ couples to mass-eigenbasis fermion fields via the
Lagrangian terms~\cite{Allanach:2023uxz}
\begin{align}
{\mathcal L}_I &= - g_{Z^\prime} \left(\overline{{u_L}_i} \slashed{Z}^\prime {\Lambda_\xi^{u_L}}_{ij}{u_{L}}_j +
\overline{{d_L}_i} {\slashed{Z}^\prime\Lambda_\xi^{d_L} }_{ij}{ d_L}_j +
  \overline{{u_R}_i} {\slashed{Z}^\prime\Lambda_\xi^{u_R} }_{ij}{ u_R}_j +
  \overline{{d_R}_i} {\slashed{Z}^\prime\Lambda_\xi^{d_R} }_{ij}{ d_R}_j +
  \right. \nonumber \\
  &\quad \left.
  \overline{{e_L}_i} {\slashed{Z}^\prime\Lambda_\Xi^{e_L} }_{ij}{ e_L}_j +
  \overline{{e_R}_i} {\slashed{Z}^\prime\Lambda_\Xi^{e_R} }_{ij}{ e_R}_j +
  \overline{{\nu_L}_i} {\slashed{Z}^\prime\Lambda_\Xi^{\nu_L} }_{ij}{\nu_L}_j +
  \overline{{\nu_R}_i} {\slashed{Z}^\prime\Lambda_\Xi^{\nu_R} }_{ij}{\nu_R}_j \right), \label{eq:intsMass}
\end{align}
where $i,j,k,l \in\{1,2,3\}$ are family indices and we subscribe to the
Einstein summation convention.
In \refeq{intsMass}, we have defined
\begin{equation}
  {\Lambda_{\xi}^{P}}_{ij}:={V_{P}^\dag}_{ik}\, \xi_{kl}\, {V_{P}}_{lj}
  \qquad\text{and}\qquad
  {\Lambda_{\Xi}^{P}}_{ij}:={V_{P}^\dag}_{ik}\, \Xi_{kl}\, {V_{P}}_{lj}
  \,.
\end{equation}
Here ${P} \in \{{u_L},\ {d_L},\ {u_R},\ {d_R}\}$ for the quarks in $\Lambda_\xi^P$ and ${P} \in \{{e_L},\ {e}_{R},\ {\nu_L},\ {\nu_R}\}$ for the leptons in $\Lambda_\Xi^P$, with
\begin{equation}
  \xi_{ij} := \delta_{i3} \delta_{j3}
  \qquad\text{and}\qquad
  \Xi_{ij} := -\delta_{i1} \delta_{j1} - 2 \delta_{i2} \delta_{j2}
  \,.
  \label{eq:xi}
  \end{equation}
In general, the various $V_P$ are $3 \times 3$ unitary matrices describing the mismatch between
the gauge and mass eigenbases of the chiral fermion species $P$.
Here, we shall take these matrices to have the same standard
parametrisation as the CKM matrix~\cite{ParticleDataGroup:2024cfk}
\begin{align}
    V(s_{12}, s_{13}, s_{23}, \delta) =&
    \begin{pmatrix}
        c_{12} c_{13} & s_{12} c_{13} & s_{13} e^{-i \delta} \\
        -s_{12} c_{23} - c_{12} s_{23} s_{13} e^{i \delta}
        & c_{12} c_{23} - s_{12} s_{23} s_{13} e^{i \delta} & s_{23} c_{13} \\
        s_{12} s_{23} - c_{12} c_{23} s_{13} e^{i \delta} & -c_{12} s_{23} -
        s_{12} c_{23} s_{13} e^{i \delta}
        & c_{23} c_{13}
    \end{pmatrix},
    \label{eq:V_param_full}
\end{align}
where $c_{ij}:=\cos \theta_{ij}$ and $s_{ij}:=\sin \theta_{ij}$.\footnote{In principle,
a general $3\times 3$ unitary matrix has five further independent phases
beyond the one in \refeq{V_param_full}; some of them can be removed by
rephasing the gauge-eigenstate fields, since $\xi$ and $\Xi$ are diagonal,
while the others would mainly affect $CP$-violating observables, and the
present data cannot significantly constrain all of them together with
$\delta$. We therefore set them to zero.}
In order to
showcase the phenomenology of the Plan~B Model, an ansatz is made for these
mixing matrices:
$V_{u_R}$, $V_{d_R}$, $V_{e_R}$ and $V_{e_L}$ are equal to
the identity matrix.
Since $V_{CKM}=V_{u_L}^\dagger V_{d_L}$, one must then impose
 \begin{equation}V_{u_L}=V_{d_L}
  V_{CKM}^\dag,\label{eq:CKM}\end{equation} where we take $V_{CKM}$
 to be equal to the standard parametrisation with the
central values of the mixing angles and phase from a world-average
fit~\cite{ParticleDataGroup:2024cfk}:
\begin{equation}V_{CKM}=V(0.22501,\ 0.003732,\ 0.04183,\ 1.147).
\label{eq:VCKM}
\end{equation} Similar
reasoning to that leading to \refeq{CKM}
implies that
  $V_{\nu_L}=V_{e_L} U$, where $U:=V_{e_L}^\dag V_{\nu_L}$ is the
Pontecorvo--Maki--Nakagawa--Sakata (PMNS) matrix. Since neutrino flavour is not
resolved by the collider experiments used in the present paper, the assumed
numerical values of $U$ do not affect the collider phenomenology, and
in practice we fix $U$ to the identity matrix, following Ref.~\cite{Allanach:2023uxz}.

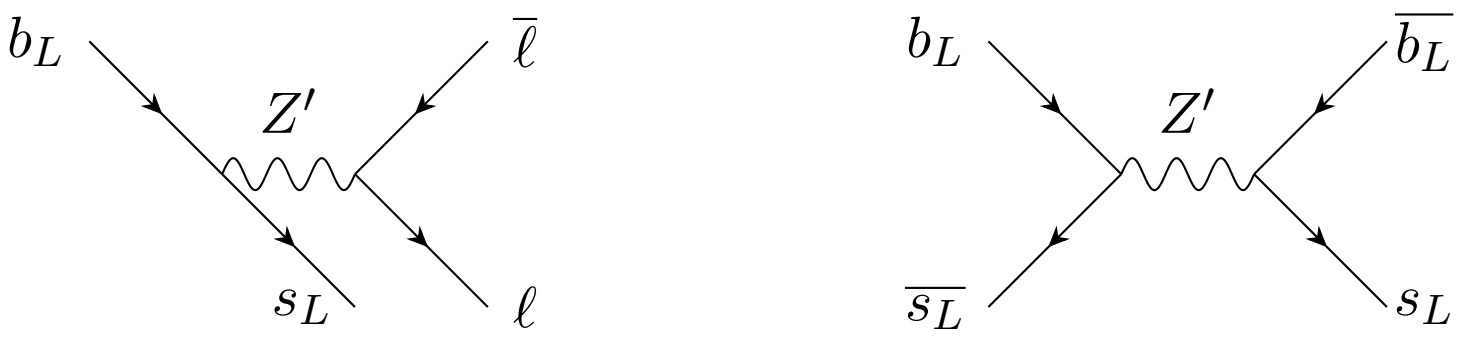
\begin{figure}
  \tikzset{
    fermion/.style={postaction={decorate},
      decoration={markings,mark=at position 0.55 with {\arrow{Stealth[length=4pt,width=3.5pt]}}}},
  }
  \begin{center}
    \begin{tikzpicture}[x=1pt,y=1pt]
      \useasboundingbox (-57,-6) rectangle (48,56);
      \draw[fermion] (-40,50) -- (-15,25);
      \draw[fermion] (-15,25) -- (10,0);
      \draw[fermion] (35,50) -- (10,25);
      \draw[fermion] (10,25) -- (35,0);
      \draw[domain=0:1,samples=90,smooth,variable=\t] plot ({-15+25*\t},{25+3*sin(1080*\t)});
      \node at (-2.5,37) {$Z^\prime$};
      \node at (-50,50) {$b_L$};
      \node at (0,0) {$s_L$};
      \node at (42,50) {$\overline{\ell}$};
      \node at (42,0) {$\ell$};
    \end{tikzpicture}
    \hspace{2cm}
    \begin{tikzpicture}[x=1pt,y=1pt]
      \useasboundingbox (-57,-6) rectangle (48,56);
      \draw[fermion] (-40,50) -- (-15,25);
      \draw[fermion] (-15,25) -- (-40,0);
      \draw[fermion] (35,50) -- (10,25);
      \draw[fermion] (10,25) -- (35,0);
      \draw[domain=0:1,samples=90,smooth,variable=\t] plot ({-15+25*\t},{25+3*sin(1080*\t)});
      \node at (-2.5,37) {$Z^\prime$};
      \node at (-50,50) {$b_L$};
      \node at (-50,0) {$\overline{s_L}$};
      \node at (42,50) {$\overline{b_L}$};
      \node at (42,0) {$s_L$};
    \end{tikzpicture}
  \end{center}
      \caption{\label{fig:feyn1}  Feynman diagrams describing a leading
        $Z^\prime$ contribution to (left) $b \rightarrow s \ell^+ \ell^-$ processes
        and (right) $B_s$--$\bar B_s$ mixing. Replacing $s \rightarrow d$
        in the diagrams, one depicts the leading $Z^\prime$ contributions to
        $b \rightarrow d \ell^+ \ell^-$ processes and $B_d$--$\bar B_d$ mixing,
        respectively. }
  \end{figure}

Of particular importance here are the flavour-changing $Z^\prime$ coupling to left-handed
down-type quarks and its coupling to lepton pairs:
\begin{align}
{\mathcal L}_I &= - g_{Z^\prime} \left(({V_{d_L}}_{32})^\ast {V_{d_L}}_{33}
\overline{s_L} \slashed{Z}^\prime b_L + {V_{d_L}}_{32} ({V_{d_L}}_{33})^\ast
\overline{b_L} \slashed{Z}^\prime s_L -
\bar e \slashed{Z}^\prime e -  2\bar \mu \slashed{Z}^\prime  \mu \right) +   \ldots \nonumber\\
&= g_{Z^\prime} c_{13}c_{23} \left[\left(c_{12}s_{23}+s_{12}c_{23}s_{13}e^{-i \delta}\right)
  \overline{s_L} \slashed{Z}^\prime b_L +
\left(c_{12}s_{23}+s_{12}c_{23}s_{13}e^{i \delta}\right)
\overline{b_L} \slashed{Z}^\prime s_L
\right] + \nonumber \\ &\quad
g_{Z^\prime} \left(\bar e \slashed{Z}^\prime e +  2\bar \mu
\slashed{Z}^\prime  \mu \right) +
\ldots  . \label{eq:lepton_couplings}
\end{align}
The flavour-changing interaction between the second- and third-family down quarks is generically non-zero if $s_{23}\neq 0$ (or $s_{12}s_{13} \neq 0$).
With the couplings in \refeq{lepton_couplings},
we obtain the interaction in the left-hand panel of \reffig{feyn1}, which
interferes with the SM amplitude for $b \rightarrow s \ell^+ \ell^-$, and a
contribution to $B_s$--$\bar B_s$ mixing, shown in the right-hand panel.
We note that for non-zero $s_{13}$ or $s_{12}s_{23}$
we also
generate a $Z^\prime$ coupling to left-handed down and bottom quarks via
\begin{equation}
  (\Lambda^{d_L}_{{\xi}})_{13} = c_{13} c_{23} \left( s_{12} s_{23} - c_{12} c_{23} s_{13}
  e^{-i\delta} \right). \label{eq:dl13}
\end{equation}
Replacing $s$ by $d$ everywhere in \reffig{feyn1} then gives the tree-level
contributions to $b\to d\ell^+\ell^-$ processes and to $B_d$--$\bar B_d$ mixing, respectively.
\subsection{Mixing ans\"atze}
\label{subsec:mixing_ansatzes}
In Ref.~\cite{Allanach:2023uxz}, $V_{d_L}$ was taken to be $V(0,0,\sin
\theta_{sb},0)$, i.e.\ it only depended upon a single free parameter
$\theta_{sb}$,
the mixing angle between the second- and third-family left-handed down quarks.
$V_{u_L}$ was fixed by \refeq{CKM} and then all other $V_P$ were fixed to be
the identity matrix.
By fitting
$\theta_{sb}$ and $g_{Z^\prime}/M_{Z^\prime}$,
the agreement between theory predictions and
experimental measurements for $b \rightarrow s \ell^+ \ell^-$ transitions was
improved considerably.
However, the purpose of our paper is to investigate the interplay of
$b \rightarrow s$ and
$b \rightarrow d$ effects, so we allow for both by taking
\[V_{d_L}=V(0,\sin \theta_{db},\sin\theta_{sb},\delta)\] in
\refeq{V_param_full}, i.e.\ we expand around the ansatz of
Ref.~\cite{Allanach:2023uxz} by switching on the $d$--$b$ mixing angle
$\theta_{db}$ and the phase $\delta$, while keeping $\theta_{ds}\equiv\theta_{12}=0$.
As in Ref.~\cite{Allanach:2023uxz}, $V_{u_L}$ is then again fixed by \refeq{CKM} and all other $V_P$ are fixed to the identity matrix.
Our set of free parameters is then $\{ M_{Z^\prime}, g_{Z^\prime}, \theta_{db},
\theta_{sb}, \delta \}$, although we shall often be interested in the case
$\delta=0$ in order to highlight the $b\rightarrow d$/$b \rightarrow s$
interplay with real $Z^\prime$ couplings.
Even for $\delta=0$, however, the $Z^\prime$ contributions to $b\to d$ transitions and to $B_d$ mixing are not aligned with the SM weak phase (see \refsubsec{EFT_Matching}), and the $CP$-violating observables of $B_d$ and $K$ mixing, $S_{\psi K}$ and $\epsilon_K$, are the main source of the $\chi^2$ improvement when $\delta$ is left free.\footnote{%
    $S_{\psi K}$ is the mixing-induced $CP$ asymmetry in $B_d\to J/\psi K_S$ and measures the phase of $B_d$--$\bar B_d$ mixing, while $\epsilon_K$ measures $CP$ violation in $K$--$\bar K$ mixing.
    Both are measured precisely and are therefore sensitive to new $CP$-violating phases in meson mixing.
    The $Z^\prime$ changes them directly, through its contributions to $B_d$ and $K$ mixing, and indirectly, through the CKM elements, see \refsubsec{EFT_Matching}.}
We shall see in \refsubsec{EFT_Matching} that, for
$\theta_{ds}=0$, the phase $\delta$ enters only the $Z^\prime$ couplings
involving the down quark: it affects $b \rightarrow d$ transitions and
$B_d$--$\bar B_d$ and $K$--$\bar K$ mixing, but neither $b \rightarrow s$
transitions nor $B_s$--$\bar B_s$ mixing.
At tree level, the dimension-six SMEFT coefficients
(\refsubsec{EFT_Matching}) depend on $g_{Z^\prime}$ and $M_{Z^\prime}$ only
through the ratio $g_{Z^\prime}/M_{Z^\prime}$. The renormalisation-group
evolution included in our numerical analysis introduces a mild additional
dependence on the matching scale. We neglect higher orders in the
effective-field-theory expansion and fix
$M_{Z^\prime} = 3$~TeV, safely above the lower bound of 1.2~TeV from direct
searches quoted in \refsec{intro}. Such a value is also far above the energies
of all measurements entering the likelihood, the highest of which are the LEP-2
measurements at $\sqrt s \simeq 209$~GeV, so that the SMEFT description is
valid.

\subsection{Matching to the SMEFT and the WET}
\label{subsec:EFT_Matching}

Since $M_{Z^\prime}$ lies far above the energies of all of the measurements
that we use, we describe the effects of the $Z^\prime$ within an effective field
theory. At the scale $\mu = M_{Z^\prime}$, the model is matched at tree level
onto the dimension-six operators of the SMEFT in the Warsaw
basis~\cite{Grzadkowski:2010es}. The Wilson coefficients are then evolved to
the electroweak scale, matched onto the WET and evolved to the scale of each
observable by \texttt{wilson}~\cite{Aebischer:2018bkb}, which uses the
conventions of the Wilson coefficient exchange format (WCxf) standard~\cite{Aebischer:2017ugx}, as called by
\texttt{smelli}~\cite{Aebischer:2018iyb}. Here we summarise the tree-level
matching~\cite{Jenkins:2017jig}, which suffices to understand the pattern of
effects; one-loop
renormalisation-group
evolution~\cite{Jenkins:2013zja,Jenkins:2013wua,Alonso:2013hga} is included in
the numerical analysis.

Writing \refeq{intsMass} as ${\mathcal L}_I = -Z^\prime_\mu J^\mu$, where
\begin{equation}
  J^\mu := g_{Z^\prime} \sum_P \overline{P}_i \gamma^\mu {(\Lambda^P)}_{ij} P_j
\end{equation}
is the $U(1)_X$ current in the mass eigenbasis (with $\Lambda^P :=
\Lambda^P_\xi$ for quarks and $\Lambda^P := \Lambda^P_\Xi$ for leptons), the
tree-level exchange of the $Z^\prime$ yields
\begin{equation}
  {\mathcal L}_{\rm eff} = -\frac{J^\mu J_\mu}{2 M_{Z^\prime}^2} +
  \mathcal{O}\left(\frac{1}{M_{Z^\prime}^4}\right). \label{eq:Leff}
\end{equation}
Since $J^\mu$ is a sum of vector currents of complete $SU(2)_L$
multiplets, \refeq{Leff} generates only four-fermion operators with
$SU(2)_L$-singlet current--current structure: no operators containing the
Higgs doublet (we have neglected kinetic mixing and flavon--Higgs mixing) and
none of the triplet operators such as $\mathcal{O}_{lq}^{(3)}$. In the
flavour basis used by WCxf, in which the down-type quark and charged-lepton
mass matrices are diagonal, the quark doublets carry the matrix
$\Lambda^{d_L}$ (the up-type components following from \refeq{CKM}), the
lepton doublets carry $\Lambda^{e_L}=\Xi$, and the right-handed fields carry
$\xi$ or $\Xi$ since their mixing matrices are the identity. For two
different fermion bilinears $A$ and $B$ with charge matrices $X_A$ and
$X_B$, the coefficient of the corresponding Warsaw-basis operator is
$-g_{Z^\prime}^2 (X_A)_{ij} (X_B)_{kl}/M_{Z^\prime}^2$, whereas for the
product of a bilinear with itself it is $-g_{Z^\prime}^2 (X_A)_{ij}
(X_A)_{kl}/(2 M_{Z^\prime}^2)$, each independent operator being counted once
in the Lagrangian. The Wilson coefficients of the operators relevant to the observables in our fits are
\begin{align}
  \left[C_{lq}^{(1)}\right]_{\ell\ell ij} &= \left[C_{qe}\right]_{ij\ell\ell} =
  -\frac{g_{Z^\prime}^2}{M_{Z^\prime}^2}\, \Xi_{\ell\ell} {(\Lambda^{d_L})}_{ij},
  \qquad
  \left[C_{qq}^{(1)}\right]_{ijkl} = -\frac{g_{Z^\prime}^2}{n_{ijkl}\, M_{Z^\prime}^2}\,
  {(\Lambda^{d_L})}_{ij} {(\Lambda^{d_L})}_{kl}, \nonumber \\
  \left[C_{ll}\right]_{\ell\ell\ell\ell} &= \left[C_{ee}\right]_{\ell\ell\ell\ell} =
  -\frac{g_{Z^\prime}^2}{2 M_{Z^\prime}^2}\, \Xi_{\ell\ell}^2, \qquad
  \left[C_{le}\right]_{\ell\ell\ell\ell} = -\frac{g_{Z^\prime}^2}{M_{Z^\prime}^2}\,
  \Xi_{\ell\ell}^2, \nonumber \\
  \left[C_{ll}\right]_{\ell\ell\ell^\prime\ell^\prime} &=
  \left[C_{ee}\right]_{\ell\ell\ell^\prime\ell^\prime} =
  \left[C_{le}\right]_{\ell\ell\ell^\prime\ell^\prime} =
  \left[C_{le}\right]_{\ell^\prime\ell^\prime\ell\ell} =
  -\frac{g_{Z^\prime}^2}{M_{Z^\prime}^2}\, \Xi_{\ell\ell} \Xi_{\ell^\prime\ell^\prime}
  \qquad (\ell \neq \ell^\prime), \label{eq:SMEFT_matching}
\end{align}
where $n_{ijkl}:=2$ for $(ij)=(kl)$ and $n_{ijkl}:=1$ otherwise, and the
operators are defined as in Ref.~\cite{Grzadkowski:2010es}, e.g.\
$\mathcal{O}_{lq}^{(1)}{}_{\ell\ell ij} = (\bar l_\ell \gamma_\mu l_\ell)(\bar
q_i \gamma^\mu q_j)$.
The $Z^\prime$ also couples to the right-handed
third-family quarks and, through \refeq{CKM}, to the up-type quarks, so that
$\mathcal{O}_{ld}$, $\mathcal{O}_{ed}$, $\mathcal{O}_{lu}$,
$\mathcal{O}_{eu}$, $\mathcal{O}_{qu}^{(1)}$, $\mathcal{O}_{qd}^{(1)}$,
$\mathcal{O}_{ud}^{(1)}$, $\mathcal{O}_{uu}$ and $\mathcal{O}_{dd}$ are
generated (with third-family indices on the right-handed fields) by the same
rules; these do not contribute
at tree level to the observables that drive our fits, although all of them are
retained in the numerical analysis. Since $\Xi_{33}=0$ and $\Xi$ is
diagonal, no operator with $\tau$ leptons and no lepton-flavour-violating
operator is generated at tree level; in particular $\mathcal{O}_{ll}{}_{1221}$,
which would shift the muon decay constant, is absent, and the electroweak
precision observables are affected only through renormalisation-group mixing.

At the electroweak scale, the operators in \refeq{SMEFT_matching} match at
tree level onto the WET operators of \refsec{SM_pred}.
Throughout this paper, $C_i^{qb\ell\ell}$ and their primed counterparts refer exclusively to the NP contributions to the corresponding WET coefficients, while $C_i$ denotes the SM coefficients.
In the normalisation of
\refeq{LD6}, one obtains (see e.g.\ Refs.~\cite{Aebischer:2015fzz,Jenkins:2017jig})
\begin{equation}
  C_9^{q b \ell\ell} = \frac{\pi}{\sqrt{2}\, G_F \alpha_e \lambda_t^q}
  \left( \left[C_{lq}^{(1)}\right]_{\ell\ell qb} + \left[C_{qe}\right]_{qb\ell\ell}
  \right), \qquad
  C_{10}^{q b \ell\ell} = \frac{\pi}{\sqrt{2}\, G_F \alpha_e \lambda_t^q}
  \left( \left[C_{qe}\right]_{qb\ell\ell} - \left[C_{lq}^{(1)}\right]_{\ell\ell qb}
  \right),
\end{equation}
where $q=d,s$ labels the $b\to q \ell^+\ell^-$ transition and
$\lambda_t^q$ is defined in \refsec{SM_pred}. Inserting \refeq{SMEFT_matching},
\begin{equation}
  C_9^{q b \ell\ell} = -\frac{\sqrt{2}\, \pi}{G_F \alpha_e \lambda_t^q}\,
  \frac{g_{Z^\prime}^2\, \Xi_{\ell\ell}\, {(\Lambda^{d_L})}_{qb}}{M_{Z^\prime}^2},
  \qquad C_{10}^{q b \ell\ell} = C_9^{\prime\, q b \ell\ell} = C_{10}^{\prime\, q b \ell\ell} = 0,
  \label{eq:C9_matching}
\end{equation}
so that $C_{10}^{qb\ell\ell}$ vanishes because the $Z^\prime$ couples vectorially to
the charged leptons, the primed (right-handed quark current) coefficients
vanish because $V_{d_R}$ is the identity, and
$C_9^{qb ee} = C_9^{qb \mu\mu}/2$ because $\Xi_{11}/\Xi_{22} = 1/2$.
For the ansatz $V_{d_L} = V(0, \sin\theta_{db}, \sin\theta_{sb}, \delta)$ of
\refsubsec{mixing_ansatzes}, the third row of \refeq{V_param_full} is
$(-\cos\theta_{sb}\sin\theta_{db}\, e^{i\delta},\ -\sin\theta_{sb},\
\cos\theta_{sb}\cos\theta_{db})$, so that the relevant entries of
$\Lambda^{d_L}$ are
\begin{align}
\begin{aligned}
  {(\Lambda^{d_L})}_{23} &= -\sin\theta_{sb} \cos\theta_{sb} \cos\theta_{db}\,,
  \\
  {(\Lambda^{d_L})}_{13} &= -\sin\theta_{db} \cos\theta_{db} \cos^2\theta_{sb}\, e^{-i\delta}\,,
  \\
  {(\Lambda^{d_L})}_{12} &= \sin\theta_{db} \sin\theta_{sb} \cos\theta_{sb}\, e^{-i\delta}\,.
  \label{eq:Lambda_ansatz}
\end{aligned}
\end{align}
Thus, for $\theta_{ds}=0$, ${(\Lambda^{d_L})}_{23}$ is real and independent
of $\delta$: the phase affects only the couplings involving the down quark,
and it is physical because it is defined relative to the phase convention of
$V_{CKM}$, with which the $Z^\prime$ amplitudes interfere. Inserting
\refeq{Lambda_ansatz} into \refeq{C9_matching},
\begin{equation}
  C_9^{sb\mu\mu} = \frac{2\sqrt{2}\,\pi}{G_F \alpha_e V_{tb} V_{ts}^*}\,
  \frac{g_{Z^\prime}^2 {(\Lambda^{d_L})}_{23}}{M_{Z^\prime}^2}
  \simeq 1.4 \times 10^{2}\, g_{Z^\prime}^2 \sin 2\theta_{sb}
  \left( \frac{3~\text{TeV}}{M_{Z^\prime}}
  \right)^2,
 \label{eq:C9_numerical}
\end{equation}
where the numerical estimate in \refeq{C9_numerical}
uses $\alpha_e(m_b) \simeq 1/133$ and $\cos\theta_{db}\simeq1$, and neglects
the renormalisation-group evolution,
which changes the coefficient by up to about $10\%$. The estimate also neglects an
imaginary part which is some 50 times smaller than the real part, due to the small phase of $V_{ts}$.
\refeq{C9_numerical} implies that negative $C_9^{sb\mu\mu}$,
as preferred by the $B$ decay measurements, requires $\theta_{sb} < 0$ in our
conventions.
We also have
\begin{equation}
  \frac{C_9^{db\ell\ell}}{C_9^{sb\ell\ell}} = \frac{V_{ts}^*}{V_{td}^*}\,
  \frac{\sin \theta_{db}}{\tan \theta_{sb}}\, e^{-i\delta};
  \label{eq:c9dbmm}
\end{equation}
Since $|V_{ts}/V_{td}|\simeq4.8$, a $b\to d$ effect of the same relative size as in $b\to s$, $|C_9^{db\ell\ell}|\sim|C_9^{sb\ell\ell}|$, requires only $|\theta_{db}|\sim|V_{td}/V_{ts}|\,|\theta_{sb}|\approx0.2\,|\theta_{sb}|$.
Note also that $C_9^{db\ell\ell}$ is generically complex:
up to the sign of $\sin\theta_{db}/\tan\theta_{sb}$, its phase is
approximately
$\arg(V_{ts}^*/V_{td}^*) - \delta$, where
$\arg(V_{ts}^*/V_{td}^*) =2.73 $ with the inputs
in \refeq{VCKM}.
For $\delta = 0$ the phase is therefore fixed by the CKM matrix,
whereas a free $\delta$ allows the $Z^\prime$ contribution to $b
\rightarrow d \ell^+\ell^-$ to be aligned with, or orthogonal to, the SM
amplitude. Since the weak phase of the $Z^\prime$ contribution differs from
that of the SM short-distance amplitude (which is $\propto\lambda_t^d$, see \refeq{amplitude}),
already for $\delta=0$, it modifies the direct $CP$ asymmetries in
 $B \rightarrow \pi
 \ell^+\ell^-$ through the interference with the
 strong phases of the SM non-local contributions.

The $\Delta F=2$ operators in \refeq{SMEFT_matching} match directly onto the
WET; for $B_s$--$\bar B_s$ mixing,
\begin{equation}
  {\mathcal L}_{\rm eff}^{Z^\prime} \supset -\frac{g_{Z^\prime}^2 {(\Lambda^{d_L})}_{23}^2}{2
    M_{Z^\prime}^2}\, (\bar s_L \gamma^\mu b_L)(\bar s_L \gamma_\mu b_L) + \text{h.c.},
  \label{eq:DF2_matching}
\end{equation}
with the analogous contributions to $B_d$--$\bar B_d$ mixing and to
$K$--$\bar K$ mixing obtained by the replacements ${(\Lambda^{d_L})}_{23}
\to {(\Lambda^{d_L})}_{13}$, $\bar s_L \gamma^\mu b_L \to \bar d_L \gamma^\mu
b_L$ and ${(\Lambda^{d_L})}_{23} \to {(\Lambda^{d_L})}_{12}$, $\bar s_L
\gamma^\mu b_L \to \bar d_L \gamma^\mu s_L$, respectively. We note from
\refeq{Lambda_ansatz} that $K$--$\bar K$ mixing is affected as soon as
$\sin \theta_{db}$ and $\sin\theta_{sb}$ are non-zero. Comparing
\refeq{DF2_matching} with the SM contribution, ${\mathcal L}_{\rm eff}^{\rm SM}
\supset -\frac{G_F^2 M_W^2}{4\pi^2} (V_{tb} V_{ts}^*)^2 S_0(x_t) (\bar s_L
\gamma^\mu b_L)(\bar s_L \gamma_\mu b_L) + \text{h.c.}$, where $S_0(x_t)
\simeq 2.3$ is the Inami--Lim function~\cite{Inami:1980fz,Buchalla:1995vs} of
$x_t := m_t^2/M_W^2$, and using \refeq{C9_matching} to eliminate
${(\Lambda^{d_L})}_{23}$, the mass difference becomes
\begin{equation}
  \frac{\Delta M_s}{\Delta M_s^{\rm SM}} = \left| 1 + \frac{2\pi^2 g_{Z^\prime}^2
    {(\Lambda^{d_L})}_{23}^2}{G_F^2 M_W^2 S_0(x_t) (V_{tb} V_{ts}^*)^2
    M_{Z^\prime}^2} \right|
  \simeq 1 + \frac{\alpha_e^2 \left(C_9^{sb\mu\mu}\right)^2}{4 S_0(x_t)}
  \left( \frac{M_{Z^\prime}}{g_{Z^\prime} M_W} \right)^2 ,
  \label{eq:DeltaMs}
\end{equation}
up to QCD renormalisation-group factors of about 0.9, which are included in the
numerical analysis.
Thus, at fixed $C_9^{sb\mu\mu}$, the
$Z^\prime$ contribution to
$\Delta M_s$ scales as $(M_{Z^\prime}/g_{Z^\prime})^2$, as seen from \refeq{DeltaMs}:
for $C_9^{sb\mu\mu} = -0.8$, $M_{Z^\prime} = 3$~TeV and $g_{Z^\prime} = 0.5$, it
amounts to a contribution of 2\% of the total,
smaller than estimates of the current relative uncertainty on the SM
  prediction of around 3.5\%~\cite{Albrecht:2024oyn}.
At our best-fit point, with $g_{Z^\prime}\simeq0.15$ and $C_9^{sb\mu\mu}\simeq-0.6$ (see \refsubsec{charm_vs_Zp}), the $Z^\prime$ contribution instead reaches about $14\%$, well above this uncertainty, so that $\Delta M_s$ is one of the observables that limit the $Z^\prime$ couplings~\cite{DiLuzio:2017fdq,DiLuzio:2019jyq}.

For $B_d$--$\bar B_d$ mixing, $C_9^{db\mu\mu}$ is generically complex, as implied by \refeq{c9dbmm}.
We obtain
\begin{equation}
  \frac{\Delta M_d}{\Delta M_d^{\rm SM}}  = \left| 1 + \frac{\alpha_e^2
    \left(C_9^{db\mu\mu}\right)^2}{4 S_0(x_t)} \left( \frac{M_{Z^\prime}}{g_{Z^\prime}
    M_W} \right)^2 \right|, \qquad
  \phi_d - \phi_d^{\rm SM} =
  \arg\left[
     1 + \frac{\alpha_e^2
    \left(C_9^{db\mu\mu}\right)^2}{4 S_0(x_t)} \left( \frac{M_{Z^\prime}}{g_{Z^\prime}
    M_W} \right)^2
  \right],
  \label{eq:DeltaMd}
\end{equation}
where $\phi_d$ is the phase of the $B_d$--$\bar B_d$ mixing amplitude,
which is measured through $S_{\psi K}$.
Similarly, the $Z^\prime$ contribution to $K$--$\bar K$ mixing is proportional
to ${(\Lambda^{d_L})}_{12}^2 \propto \sin^2\theta_{db}\sin^2\theta_{sb}\,
e^{-2i\delta}$, whose imaginary part, $\propto \sin 2\delta$, contributes
to $\epsilon_K$.
In \texttt{smelli}, the CKM elements are not free parameters but are determined from four observables, one of which is $\Delta M_d/\Delta M_s$, which mostly fixes the angle $\gamma$ of the CKM unitarity triangle.\footnote{%
    The other three observables are the ratio of the $K^+\to\mu^+\nu_\mu$ and $\pi^+\to\mu^+\nu_\mu$ decay rates, $\mathcal{B}(B\to X_c e\nu)$, and $\mathcal{B}(B^+\to\tau^+\nu_\tau)$, which mostly fix $|V_{us}|$, $|V_{cb}|$, and $|V_{ub}|$, respectively.
    The CKM elements obtained in this way inherit the uncertainties of these four inputs, which \texttt{smelli} propagates, together with their correlations, to the theory covariance of all other observables.}
Hence $\Delta M_d$ does not enter the likelihood separately: instead, the Plan~B Model's prediction of $\Delta M_d/\Delta M_s$ shifts the extracted value of $\gamma$.
In turn, this alters the prediction for $\epsilon_K$, the measure of indirect $CP$ violation in the kaon sector, and for $S_{\psi K}$.
$\Delta M_s$, $S_{\psi K}$, and $\epsilon_K$ instead enter the likelihood directly.
For $C_9^{sb\mu\mu}$ fixed by $b\to s\ell^+\ell^-$ data, $\Delta M_s$ (and indirectly $\epsilon_K$ and $S_{\psi K}$ through the CKM elements) bounds $M_{Z^\prime}/g_{Z^\prime}$ from above,
whereas direct searches~\cite{Greljo:2017vvb,Greljo:2022jac} and the LEP-2
measurements of $e^+ e^- \to \ell^+ \ell^-$ (which probe
$\left[C_{ll}\right]_{11\ell\ell}$ etc., i.e.\ $M_{Z^\prime}/g_{Z^\prime}$
without any dependence on $\theta_{sb}$, $\theta_{db}$ or $\delta$)
bound it from below.

\subsection{Fit methodology}
\label{subsec:fit_methodology}

We determine the $Z^\prime$ parameters with Bayesian inference.
The free parameters are $g_{Z^\prime}$, $\theta_{sb}$, and $\theta_{db}$, and in some fits also the phase $\delta$, while $M_{Z^\prime}=3$~TeV is fixed, as discussed in \refsubsec{mixing_ansatzes}.
For each parameter point, we compute the SMEFT Wilson coefficients at $\mu=M_{Z^\prime}$ with the tree-level matching of \refsubsec{EFT_Matching}, evolve them to the electroweak scale, match them onto the WET with \texttt{wilson}~\cite{Aebischer:2018bkb}, and compute the observables with \texttt{flavio}~\cite{Straub:2018kue}.
The likelihood $\mathcal{L}$ combines the four \texttt{smelli} likelihoods of \refsubsec{dataset}: the quark-flavour observables, the lepton-flavour-universality (LFU) ratios, the electroweak precision observables, and the LEP-2 measurements of $e^+e^-\to\ell^+\ell^-$, with $618$ observables in total.
We quote it through $\chi^2=-2\ln\mathcal{L}$, up to a constant.

For parameters $\theta$ of a model $M$ and data $D$, Bayes' theorem gives the posterior distribution
\begin{equation}
  P(\theta \mid D, M) = \frac{\mathcal{L}(D \mid \theta, M)\,\pi(\theta \mid M)}{\mathcal{Z}(D \mid M)}\,,
  \qquad
  \mathcal{Z}(D \mid M) = \int \mathcal{L}(D \mid \theta, M)\,\pi(\theta \mid M)\,\mathrm{d}\theta\,,
  \label{eq:bayesian_stat}
\end{equation}
where $\pi$ is the prior distribution and $\mathcal{Z}$ the Bayesian evidence.
We use uniform priors for all parameters, with the ranges given in \refsubsec{UV_model_selection}.
We sample the posterior and compute the evidence with nested sampling~\cite{Skilling:2006gxv}, as implemented in \texttt{SMEFiT}~\cite{Giani:2023gfq,Celada:2024mcf}.
The best-fit point is the point with the largest likelihood, and the parameter uncertainties are credible intervals of the posterior.

Nested sampling needs millions of likelihood evaluations, which would take too long with the full \texttt{smelli} likelihood.
We therefore replace the \texttt{smelli} likelihood by a surrogate that is computed once and is orders of magnitude faster to evaluate.
The surrogate uses the fact that most \texttt{flavio} predictions are quadratic forms in the WET Wilson coefficients, or ratios of such forms.
These forms are determined exactly from a finite number of \texttt{flavio} evaluations, and the surrogate rebuilds the predictions from them, keeping the Wilson coefficients that are relevant for the observables of the likelihood.
The electroweak precision observables and the LEP-2 measurements are described in the same way, as quadratic forms in the SMEFT Wilson coefficients.
The surrogate is written in \texttt{JAX}, so that the likelihood can be evaluated for many parameter points at once.
We have validated it against the full \texttt{smelli} likelihood and pass it to \texttt{SMEFiT} as an external likelihood, following Ref.~\cite{Gialidi:2026tao}.

The evidence measures how well a model predicts the data on average over its prior, and we use it in \refsubsec{UV_model_selection} to compare different sets of free parameters.
It complements the maximum likelihood (the minimum $\chi^2$): besides rewarding a good fit, it also \emph{penalises unnecessary model complexity}.
This becomes explicit when the log-evidence is rewritten as~\cite{Hergt:2021qlh}
\begin{equation}
  \ln \mathcal{Z} =
  \underbrace{\langle \ln \mathcal{L} \rangle_{P}}_{\text{goodness of fit}}
  \; - \;
  \underbrace{D_{\mathrm{KL}}(P \,\|\, \pi)}_{\text{Occam penalty}} ,
  \qquad
  D_{\mathrm{KL}}(P \,\|\, \pi) = \int P \ln\!\left(\frac{P}{\pi}\right) \mathrm{d}\theta ,
  \label{eq:evidence_kl}
\end{equation}
where the first term is the log-likelihood averaged over the posterior, and the second is the Kullback--Leibler divergence between posterior and prior.
The latter measures how much the data narrow down the parameter space allowed by the prior.
An additional parameter that the data constrain therefore increases the evidence only if it improves the fit enough to compensate for the larger penalty.
We compare two models through the difference of their log-evidences, $\Delta\ln\mathcal{Z}$.
Following common practice~\cite{Trotta:2008qt}, we regard $|\Delta\ln\mathcal{Z}|<1$ as inconclusive, $1\leq|\Delta\ln\mathcal{Z}|<2.5$ as weak, $2.5\leq|\Delta\ln\mathcal{Z}|<5$ as moderate, and larger values as strong evidence in favour of the model with the larger evidence.
Only such differences are meaningful, since $\mathcal{L}$ is defined up to a constant.
Moreover, $\Delta\ln\mathcal{Z}$ depends on the prior ranges of the parameters that the two models do not share, as discussed in \refsubsec{UV_model_selection}.

\section{Fit setup and results}
\label{sec:fit_results}

In this section we confront with data the two interpretations of the $b\to s\ell^+\ell^-$ anomalies introduced above: residual charm-loop contributions within the SM (\refsec{SM_pred}) and the $Z^\prime$ model (\refsec{Zp_model}).
Both are tested on the same experimental inputs, which we describe in \refsubsec{dataset}.
In \refsubsec{UV_model_selection} we specify the priors, fit the parameters of the $Z^\prime$ model, and compare different subsets of them using the Bayesian evidence.
In \refsubsec{SM_params_fit} we keep the Wilson coefficients at their SM values and fit the residual charm-loop functions $\Delta C_9(q^2)$ instead.
In \refsubsec{charm_vs_Zp} we compare the two interpretations on a common likelihood and point out the observables that can tell them apart.
Finally, in \refsubsec{prospects} we estimate how well measurements at the HL-LHC and the FCC-ee can separate them.

\subsection{Experimental inputs}
\label{subsec:dataset}

The program \texttt{smelli}, which organises the computation of the global likelihood, defines several sets of observables~\cite{Aebischer:2018iyb}, each specified by its own \texttt{yaml} file.
We now describe each set that we use and that impacts our fits.
The likelihood for 421 observables, \nolinkurl{fast\_likelihood\_quarks.yaml}, includes the branching fractions and angular observables of exclusive mesonic decays involving the $b\to s\ell^+\ell^-$ and $b\to d\ell^+\ell^-$ transitions.
It also includes observables characterising $B_s$--$\bar B_s$, $B_d$--$\bar B_d$, and $K$--$\bar K$ mixing, as well as $\epsilon_K$ parametrising $CP$-violating effects in the kaon system.
The LFU ratios $R_K$, $R_{K^{*0}}$, and $R_\phi$, together with the $B\to\tau^+\tau^-$ decays and mesonic decays involving the $b \to s \tau^+ \tau^-$ transition, are collected in \nolinkurl{likelihood\_lfu\_fcnc.yaml}, which contains 21 observables.
The Plan~B $Z^\prime$ Model fits of \refsubsec{UV_model_selection} additionally include the 28 electroweak precision observables, \nolinkurl{likelihood\_ewpt.yaml}, and the 148 LEP and LEP-2 measurements of $e^+e^- \to \ell^+ \ell^-$, \nolinkurl{likelihood\_eell.yaml}; the latter set was developed in Ref.~\cite{Allanach:2024ozu} and is not part of the standard \texttt{smelli} or \texttt{flavio} sets.
The $\Delta C_9$ fits of \refsubsec{SM_params_fit} use only \nolinkurl{fast\_likelihood\_quarks.yaml}, since the residual charm-loop contributions are lepton-flavour universal and do not affect the observables of the other likelihoods.
Compared with the default \texttt{smelli} implementation, we have revised all exclusive $b\to s\ell^+\ell^-$ and $b\to d\ell^+\ell^-$ inputs of \nolinkurl{fast\_likelihood\_quarks.yaml} and \nolinkurl{likelihood\_lfu\_fcnc.yaml}, as described below.
This modified version of \texttt{smelli}, based on release v2.4.2, is publicly available at \url{https://github.com/gubernari/smelli}, together with the corresponding \texttt{flavio} measurement files at \url{https://github.com/gubernari/flavio}.
The resulting data set is summarised in \reftab{bsll_inputs}.

\begin{table}[p]
    \centering
    \small
    \renewcommand{\arraystretch}{1.15}
    \begin{tabularx}{\linewidth}{@{}l l l >{\raggedright\arraybackslash}X@{}}
        \toprule
        Decay & Exp. & Observables & $q^2$ bins [$\GeV^2$] \\
        \midrule
        \multicolumn{4}{@{}l}{\textit{Fast likelihood for quark-flavour observables}} \\
        \midrule
        $B^+\to K^+\mu^+\mu^-$
            & LHCb~\cite{LHCb:2014cxe} & $d\B/dq^2$ & $[1.1,2]$, $1\,\GeV^2$ bins in $[2,6]$ and in $[15,22]$ \\
            & CMS~\cite{CMS:2024syx}   & $d\B/dq^2$ & $[1.1,2]$, $1\,\GeV^2$ bins in $[2,6]$; $[14.82,16]$, $[16,17]$, $[17,18]$, $[18,19.24]$, $[19.24,22.9]$ \\
            & Belle~\cite{BELLE:2019xld} & $d\B/dq^2$ & $[1,6]$; $[14.18,23]$ \\
            & CDF~\cite{CDF:2012qwd}   & $d\B/dq^2$ & $[1,6]$; $[14.18,16]$, $[16,23]$ \\
        \midrule
        $B^0\to K^0\mu^+\mu^-$
            & LHCb~\cite{LHCb:2014cxe} & $d\B/dq^2$ & $[2,4]$, $[4,6]$; $[15,17]$, $[17,22]$ \\
            & CDF~\cite{CDF:2012qwd}   & $d\B/dq^2$ & $[1,6]$; $[14.18,16]$, $[16,23]$ \\
        \midrule
        $B^0\to K^{*0}\mu^+\mu^-$
            & LHCb~\cite{LHCb:2025mqb}   & $d\B/dq^2$, $F_L$, $S_{3,4,5,7,8,9}$, $A_{\rm FB}$ & $[1.1,1.8]$, $[1.8,2.5]$, $[2.5,3.25]$, $[3.25,4]$, $[4,5]$, $[5,6]$; $1\,\GeV^2$ bins in $[15,19]$ \\
            & CMS~\cite{CMS:2024atz}     & $F_L$, $P_{1,2,3}$, $P'_{4,5,6,8}$ & $[1.1,2]$, $[2,4.3]$, $[4.3,6]$; $[14.18,16]$ \\
            & CMS~\cite{CMS:2017rzx}     & $P_1$, $P'_5$ & $[1,2]$, $[2,4.3]$, $[4.3,6]$; $[14.18,16]$, $[16,19]$ \\
            & CMS~\cite{CMS:2015bcy}     & $d\B/dq^2$, $F_L$, $A_{\rm FB}$ & $[1,2]$, $[2,4.3]$, $[4.3,6]$; $[14.18,16]$, $[16,19]$ \\
            & ATLAS~\cite{ATLAS:2018gqc} & $F_L$, $S_{3,4,5,7,8}$ & $[2,4]$, $[4,6]$ \\
            & CDF~\cite{CDF:2012qwd}     & $d\B/dq^2$, $F_L$, $A_{\rm FB}$ & $[2,4.3]$; $[14.18,16]$, $[16,19.3]$ \\
        \midrule
        $B^+\to K^{*+}\mu^+\mu^-$
            & LHCb~\cite{LHCb:2014cxe} & $d\B/dq^2$ & $[2,4]$, $[4,6]$; $[15,17]$, $[17,19]$ \\
            & LHCb~\cite{LHCb:2020gog} & $F_L$, $P_{1,2,3}$, $P'_{4,5,6,8}$ & $[1.1,2.5]$, $[2.5,4]$, $[4,6]$; $[15,17]$, $[17,19]$ \\
            & CDF~\cite{CDF:2012qwd}   & $d\B/dq^2$ & $[1,6]$; $[14.18,16]$, $[16,19.3]$ \\
        \midrule
        $B_s\to\phi\mu^+\mu^-$
            & LHCb~\cite{LHCb:2021zwz} & $d\B/dq^2$ & $[1.1,2.5]$, $[2.5,4]$, $[4,6]$; $[15,17]$, $[17,19]$ \\
            & LHCb~\cite{LHCb:2021xxq} & $F_L$, $S_{3,4,7}$ & $[1.1,4]$, $[4,6]$; $[15,18.9]$ \\
            & CDF~\cite{CDF:2012qwd}   & $d\B/dq^2$ & $[1,6]$; $[14.18,16]$, $[16,18.9]$ \\
        \midrule
        $B^0\to K^{*0}e^+e^-$
            & LHCb~\cite{LHCb:2025pxz} & $F_L$, $P_{1,2,3}$, $P'_{4,5,6,8}$ & $[1.1,6]$ \\
        $B_s\to\phi e^+e^-$
            & LHCb~\cite{LHCb:2025rfy} & $F_L$, $S_3$ & $[1.1,6]$; $[15,19]$ \\
        \midrule
        $B^+\to\pi^+\mu^+\mu^-$
            & LHCb~\cite{LHCb:2026huw} & $d\B/dq^2$, $A_{CP}$ & $[2,4]$, $[4,6]$; $[15,17]$, $[17,19]$, $[19,22]$, $[22,25]$ \\
            & LHCb~\cite{LHCb:2026xvw} & $A_{\rm FB}$, $F_H$ & $[1.1,6]$; $[15,22]$ \\
        \midrule
        \multicolumn{4}{@{}l}{\textit{Likelihood for LFU ratios}} \\
        \midrule
        $B^+\to K^+\ell^+\ell^-$
            & LHCb~\cite{LHCb:2022qnv,LHCb:2022vje} & $R_K$ & $[1.1,6]$ \\
            & LHCb~\cite{LHCb:2025ilq}   & $R_K$ & $[14.3,23]$ \\
            & CMS~\cite{CMS:2024syx}     & $R_K$ & $[1.1,6]$ \\
            & Belle~\cite{BELLE:2019xld} & $R_K$ & $[1,6]$; $[14.18,23]$ \\
        $B^0\to K^0\ell^+\ell^-$
            & LHCb~\cite{LHCb:2021lvy}   & $R_{K_S^0}$ & $[1.1,6]$ \\
            & Belle~\cite{BELLE:2019xld} & $R_{K^0}$ & $[1,6]$; $[14.18,23]$ \\
        $B^0\to K^{*0}\ell^+\ell^-$
            & LHCb~\cite{LHCb:2022qnv,LHCb:2022vje} & $R_{K^{*0}}$ & $[1.1,6]$ \\
            & LHCb~\cite{LHCb:2026hjr}   & $R_{K^{*0}}$ & $[14,22]$ \\
            & Belle~\cite{Belle:2019oag} & $R_{K^{*0}}$ & $[1.1,6]$; $[15,19]$ \\
            & Belle~\cite{Belle:2016fev} & $P'_{4,5}(\mu)-P'_{4,5}(e)$ & $[1,6]$; $[14.18,19]$ \\
        $B^+\to K^{*+}\ell^+\ell^-$
            & Belle~\cite{Belle:2019oag} & $R_{K^{*+}}$ & $[1.1,6]$; $[15,19]$ \\
        $B_s\to\phi\ell^+\ell^-$
            & LHCb~\cite{LHCb:2024rto}   & $R_\phi$ & $[1.1,6]$; $[15,19]$ \\
        \bottomrule
    \end{tabularx}
    \captionsetup{format=plain} 
    \caption{Measurements of exclusive mesonic decays involving the $b\to s\ell^+\ell^-$ and $b\to d\ell^+\ell^-$ transitions used in our fits, with $\ell=\mu$ unless indicated otherwise.
    A semicolon separates the low- and high-$q^2$ bins.
    All angular observables are $CP$-averaged, except $A_{CP}$.
    Bins below about $1\,\GeV^2$, between $6$ and $14\,\GeV^2$, or straddling these boundaries are not used (see text).
    Entries sharing a bin and an observable, such as the CMS and CDF $B^0\to K^{*0}\mu^+\mu^-$ results at $[2,4.3]$ and $[14.18,16]\,\GeV^2$, enter as independent measurements of the same quantity.}
    \label{tab:bsll_inputs}
\end{table}

We only use bins that lie entirely in the low-$q^2$ region, $1\lesssim q^2\leq 6\,\GeV^2$, or in the high-$q^2$ region, $q^2\gtrsim 14\,\GeV^2$.
Below about $1\,\GeV^2$, the decays receive contributions from the light vector resonances $\rho$, $\omega$, and $\phi$, which decay into $\ell^+\ell^-$ through the electromagnetic current.
These non-local hadronic contributions have amplitudes and strong phases that
cannot be reliably predicted, and they are not included in \texttt{flavio}.
Since the measurements do not typically veto such resonances, we exclude all bins with data below $1\,\GeV^2$ to avoid biasing our fits with $q^2$ regions where we do not trust our predictions.
Between $6$ and $14\,\GeV^2$, the narrow charmonium resonances $J/\psi$ and $\psi(2S)$ dominate, and the factorised treatment of the charm loop used at low $q^2$ is not well controlled above about $6\,\GeV^2$ (\refsubsec{flavio_param}).
Measurements in this region exist, but we deliberately exclude them, together with all bins that straddle the boundaries of the two regions.
The precise edges follow the experimental binning: the low-$q^2$ bins start at $1.0$ or $1.1\,\GeV^2$, and the high-$q^2$ bins start between $14$ and $15\,\GeV^2$.

For each measurement, we use the finest published binning, which is needed to resolve the $q^2$ dependence of the residual charm-loop contributions in \refeqs{deltaC9-low-P}{deltaC9-high-V}.
We never combine a wide bin with finer bins of the same measurement, which would count the same events twice.
Whenever available, statistical and systematic uncertainties are kept separate and the published correlations among observables and between bins are retained.
\medskip

The following inputs are new or differ from their implementation in the public \texttt{flavio} and \texttt{smelli} releases.

\begin{itemize}
    \item \textbf{The $\bs{B^0\to K^{*0}\mu^+\mu^-}$ comprehensive analysis by LHCb.}
    Ref.~\cite{LHCb:2025mqb} analyses $8.4\,\mathrm{fb}^{-1}$ of Run~1 and Run~2 data and presents its results in several fit configurations.
    We use the configuration with half-sized $q^2$ bins, which provides $d\B/dq^2$ together with the $CP$-averaged observables $F_L$, $S_{3,4,5,7,8,9}$, and $A_{\rm FB}$ in the bins listed in \reftab{bsll_inputs}.
    We include the coverage-corrected central values and uncertainties together with the total correlation matrix supplied by LHCb, which correlates all 90 inputs across observables and bins.
    In our implementation, $F_L$ is identified with $-S_{2c}$.
    These data supersede the previous LHCb angular analysis~\cite{LHCb:2020lmf} and branching-fraction measurement~\cite{LHCb:2016ykl}.

    \item \textbf{The differential $\bs{B^+\to K^+\mu^+\mu^-}$ branching fraction by CMS.}
    Ref.~\cite{CMS:2024syx} measures the branching fraction in 15 $q^2$ bins.
    We use the ten bins that satisfy the selection above, five at low and five at high $q^2$, together with the correlation matrix of the simultaneous fit, instead of the integrated value over $[1.1,6]\,\GeV^2$.
    The LFU ratio $R_K$ from the same analysis enters the LFU likelihood.

    \item \textbf{Finer binning of the LHCb branching fractions.}
    For $B\to K^{(*)}\mu^+\mu^-$~\cite{LHCb:2014cxe} and $B_s\to\phi\mu^+\mu^-$~\cite{LHCb:2021zwz}, we now use the narrowest published bins in both $q^2$ regions, including all high-$q^2$ bins, rather than the wide bins.
    Since no correlations between bins are published, we treat the statistical uncertainties as uncorrelated and the systematic uncertainties, including the normalisation uncertainty for $B_s\to\phi\mu^+\mu^-$, as fully correlated across bins.

    \item \textbf{The $\bs{B^0\to K^{*0}\mu^+\mu^-}$ angular analyses by ATLAS and CMS.}
    For ATLAS~\cite{ATLAS:2018gqc}, we use the published results in the $S$ basis with their statistical correlations, which replace the preliminary values previously implemented in \texttt{flavio}.
    For the CMS analysis at $\sqrt{s}=8\,\mathrm{TeV}$, we likewise use the published values of $P_1$ and $P'_5$~\cite{Descotes-Genon:2012isb,CMS:2017rzx}.
    For the CMS analysis at $\sqrt{s}=13\,\mathrm{TeV}$~\cite{CMS:2024atz}, we account for the different definitions of $P'_4$, $P'_6$, and $P'_8$.
    As stated in Ref.~\cite{CMS:2024atz}, $P'_4=2P'^{\,\rm LHCb}_4$, $P'_6=-P'^{\,\rm LHCb}_6$, and $P'_8=-2P'^{\,\rm LHCb}_8$, while \texttt{flavio} uses the LHCb convention; we convert the CMS values, uncertainties, and correlations accordingly.
    We have checked that the \texttt{flavio} predictions quoted by CMS on HEPData agree with ours after this conversion.
    We include the statistical correlations from HEPData.
    For both experiments, systematic uncertainties are treated as
    uncorrelated.

    \item \textbf{The $\bs{B^0\to K^{*0}e^+e^-}$ angular analysis.}
    Ref.~\cite{LHCb:2025pxz} measures $F_L$, $P_{1,2,3}$, and $P'_{4,5,6,8}$ in several $q^2$ bins, of which only $[1.1,6.0]\,\GeV^2$ satisfies our selection.
    We combine the published statistical and systematic correlation matrices into a total correlation matrix.

    \item \textbf{The $\bs{B_s\to\phi e^+e^-}$ angular analysis.}
    Ref.~\cite{LHCb:2025rfy} analyses the full $9\,\mathrm{fb}^{-1}$ Run~1 and Run~2 sample in the three intervals $q^2\in[0.1,1.1]$, $[1.1,6.0]$, and $[15.0,19.0]\,\GeV^2$, of which the last two satisfy our selection.
    We include the $CP$-averaged observables $F_L$ and $S_3$, the two quantities of this analysis that probe the hypotheses studied here.
    We do not use the other two measured quantities, $A'_6$ and $A_9$, which are $CP$ asymmetries.
    They are negligible in the SM, in our fit scenarios, and in the $Z^\prime$
    model, since none of these introduces a new weak phase in $b\to s$
    transitions, also for $\delta\neq0$, see \refeq{Lambda_ansatz}, and they
    only become relevant for fits with complex
    coefficients.
    The inputs enter as independent measurements, as no experimental
    correlation matrix is provided.

    \item \textbf{Belle measurements of $\bs{B\to K^{(*)}\ell^+\ell^-}$.}
    We use the published values of $R_K$ for charged and neutral $B$ mesons and of the $B^+\to K^+\mu^+\mu^-$ branching fraction from Ref.~\cite{BELLE:2019xld}, and of $R_{K^{*0}}$ and $R_{K^{*+}}$ from Ref.~\cite{Belle:2019oag}, at both low and high $q^2$.

    \item \textbf{LFU ratios at high $\bs{q^2}$.}
    The LHCb determinations of $R_K$ and $R_{K^{*0}}$ above the $\psi(2S)$ resonance are included in the intervals $q^2\in[14.3,23]\,\GeV^2$~\cite{LHCb:2025ilq} and $q^2\in[14,22]\,\GeV^2$~\cite{LHCb:2026hjr}, respectively.
    In the first such measurement of $R_{K^{*0}}$ at a hadron collider, LHCb uses $9\,\mathrm{fb}^{-1}$ of data and finds
    \begin{equation}
        R_{K^{*0}} = 1.08^{+0.14}_{-0.12}\,(\mathrm{stat})
        \pm 0.07\,(\mathrm{syst})\,.
    \end{equation}
    Together with $R_\phi$~\cite{LHCb:2024rto} and the Belle results above, the LFU likelihood thus contains high-$q^2$ ratios for $B\to K$, $B\to K^*$, and $B_s\to\phi$ decays.

    \item \textbf{The $\bs{B^+\to\pi^+\mu^+\mu^-}$ angular analysis.}
    The first measurements of the forward--backward asymmetry $A_{\rm FB}$ and the flat term $F_H$ in this decay are included from Ref.~\cite{LHCb:2026xvw}.
    Both observables are measured with the $9\,\mathrm{fb}^{-1}$ data set in a low-mass bin, $q^2\in[1.1,6.0]\,\GeV^2$, and a high-mass bin, $q^2\in[15.0,22.0]\,\GeV^2$.

    \item \textbf{The updated differential $\bs{B^\pm\to\pi^\pm\mu^+\mu^-}$ measurement.}
    The latest LHCb analysis~\cite{LHCb:2026huw} supersedes the earlier $3\,\mathrm{fb}^{-1}$ result.
    It provides $d\B/dq^2$ and the direct $CP$ asymmetry in nine bins, $[0.1,2.0]$, $[2.0,4.0]$, $[4.0,6.0]$, $[6.0,8.0]$, $[11.0,12.5]$, $[15.0,17.0]$, $[17.0,19.0]$, $[19.0,22.0]$, and $[22.0,25.0]\,\GeV^2$, using $9\,\mathrm{fb}^{-1}$ of data.
    We use the six bins that satisfy our selection criteria.
\end{itemize}

We do not use measurements that are only available in wide $q^2$ ranges overlapping the excluded regions: the $B_s\to\bar K^{*0}\mu^+\mu^-$ branching fraction for $0.1<q^2<19\,\GeV^2$~\cite{LHCb:2018rym}, the Belle measurement of $B^+\to\pi^+e^+e^-$~\cite{Belle:2008tjs}, and the LHCb measurements of $R_{K^{*+}}$~\cite{LHCb:2021lvy} and of $B^+\to\pi^+e^+e^-$~\cite{LHCb:2026dfm} for $q^2\in[0.045,6.0]\,\GeV^2$, where light-resonance contributions make a reliable SM prediction very challenging.
For future measurements, it would therefore be important to provide a finer binning that separates the light-resonance region, $q^2<1.1\,\GeV^2$, from the rest of the low-$q^2$ region.
At high $q^2$, Ref.~\cite{LHCb:2026dfm} only gives an upper limit, which we also do not include.

Finally, the CMS and Belle measurements of $R_K$ and of the $B^+\to K^+\mu^+\mu^-$ branching fraction use the same muon events.
Since the two quantities enter different likelihoods, we neglect this correlation.
The impact of this correlation is small.
For CMS, the uncertainty of $R_K$, $30$--$60\%$, comes mostly from the small electron sample and is much larger than that of the branching fraction, about $6\%$, so that the two are only weakly correlated.
The Belle measurements, with uncertainties of $20$--$30\%$ or larger, carry little weight in the fits compared with the LHCb and CMS results.

For $B_s\to\mu^+\mu^-$ and $B^0\to\mu^+\mu^-$, we replace the combination used by default in \texttt{smelli}~\cite{Greljo:2022jac} with the 2025 update of the PDG averages of the ATLAS, CMS, and LHCb branching-fraction measurements~\cite{ParticleDataGroup:2024cfk}, $\B(B_s\to\mu^+\mu^-)=(3.34\pm0.27)\times10^{-9}$ and $\B(B^0\to\mu^+\mu^-)<1.5\times10^{-10}$ at $90\%$ CL.
In addition, we include the effective lifetime of $B_s\to\mu^+\mu^-$ measured by LHCb~\cite{LHCb:2021awg} and CMS~\cite{CMS:2022mgd}, which is a separate observable and not part of these averages.
The recent LHCb measurement with Run~3 data~\cite{LHCb:2026oio}, which finds evidence for $B^0\to\mu^+\mu^-$ and improves the precision on the $B_s\to\mu^+\mu^-$ branching fraction and effective lifetime, is not yet part of these averages.
Neither the residual charm-loop contributions nor the Plan~B $Z^\prime$ Model changes $C_{10}$ at leading order, so these decays have little impact on the comparison of the two hypotheses.

\subsection{Fits of the Plan~B \texorpdfstring{$\boldsymbol{Z^\prime}$}{Z'} Model}
\label{subsec:UV_model_selection}

The Plan~B $Z^\prime$ Model as described in \refsec{Zp_model} has four free parameters, $\{g_{Z^\prime},\theta_{sb},\theta_{db},\delta\}$, once we fix $M_{Z^\prime}=3$~TeV.
The Wilson coefficients only depend upon the ratio $g_{Z^\prime}/M_{Z^\prime}$ to a good approximation~\cite{Allanach:2024ozu}, so one can scale $g_{Z^\prime}$ to find a fit for a different value of $M_{Z^\prime}$.
In this subsection we examine how much each parameter contributes to the fit by computing the minimum $\chi^2$ and the Bayesian evidence ${\mathcal Z}$ for fits with different subsets of parameters, see \refsubsec{fit_methodology}.
We always include the coupling $g_{Z^\prime}$, since for $g_{Z^\prime}=0$ the $Z^\prime$ does not interact with the SM fermions.
We also include $\theta_{sb}$, since it generates the shift of $C_9^{sb\mu\mu}$ needed to address the $b\to s\ell^+\ell^-$ tensions.
The comparison therefore concerns only $\theta_{db}$ and $\delta$.
By \refeq{V_param_full}, $\delta$ always appears together with a factor $\sin\theta_{db}$, so it affects the observables only if $\theta_{db}\neq0$.
Besides the $\{g_{Z^\prime},\theta_{sb}\}$ fit studied in Ref.~\cite{Allanach:2023uxz}, which we repeat for comparison, only two parameter sets are therefore useful: $\{g_{Z^\prime},\theta_{sb},\theta_{db}\}$ and $\{g_{Z^\prime},\theta_{sb},\theta_{db},\delta\}$.
We call these the two-, three-, and four-parameter fits.

We use uniform priors for all parameters.
Since all observables depend on $g_{Z^\prime}$ only through $g_{Z^\prime}^2$, we take $g_{Z^\prime} \geq 0$ without loss of generality, with $g_{Z^\prime}\in[0,0.5]$.
For the mixing angles, we take $\theta_{sb}\in[-0.5,0.5]$ and $\theta_{db}\in[-0.05,0.05]$.
In the four-parameter fit, we let $\delta$ vary over a full period, $\delta\in[-\pi/2,3\pi/2]$, and restrict $\theta_{db}$ to $[0,0.05]$.
This avoids double counting: by \refeq{Lambda_ansatz}, changing the sign of $\sin\theta_{db}$ is equivalent to shifting $\delta$ by $\pi$.
The range of $\theta_{sb}$ is wider than that of $\theta_{db}$, because the $b\to s\ell^+\ell^-$ data fix only the combination $g_{Z^\prime}^2\sin(2\theta_{sb})$, see \refeq{C9_numerical}.
The posterior therefore extends along a valley in the $g_{Z^\prime}$--$\theta_{sb}$ plane, which is closed only by $B_s$ mixing and LEP-2 data.
The parameter domains are chosen to contain the region in which the likelihood is non-negligible, so that the posterior distributions are not cut by the priors.

\begin{figure}[t]
    \centering
    \includegraphics[width=0.9\textwidth]{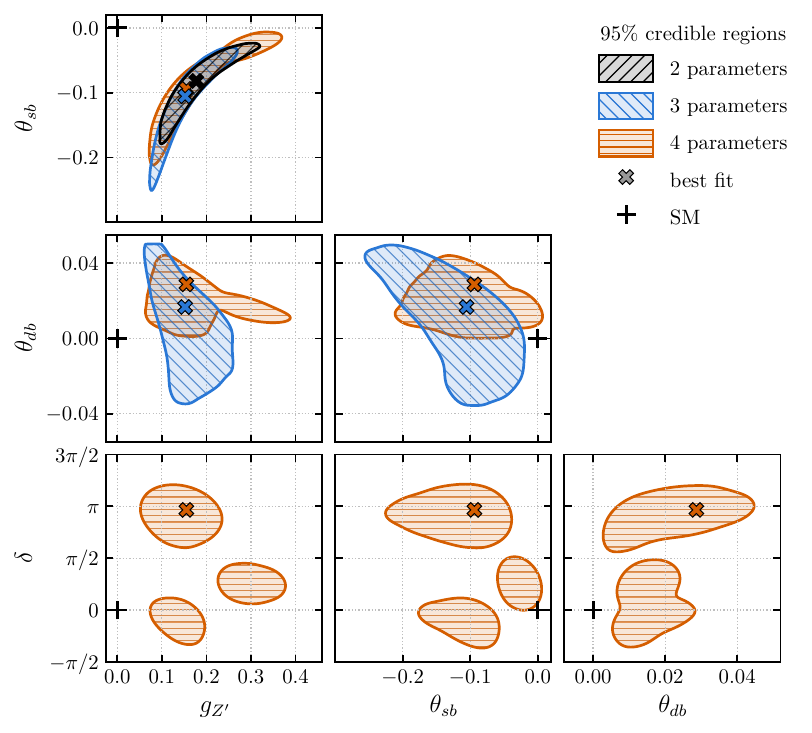}
    \caption{
    Two-dimensional marginal posterior distributions of the parameters of the Plan~B \(Z^\prime\) Model for the two-, three-, and four-parameter fits. The contours enclose the \(95\%\) credible regions. The SM point is shown by \(+\) and the best-fit point of each fit by \(\times\).
    }
    \label{fig:contour_uv}
\end{figure}

We show the two-dimensional marginal posterior distributions of the three fits in \reffig{contour_uv}, and collect their best-fit points, minimum $\chi^2$, and evidence in \reftab{uv_model_selection}.
For all three fits, the credible regions show the valley in the $g_{Z^\prime}$--$\theta_{sb}$ plane, with a strong correlation between the two parameters.
In the three-parameter fit, $\theta_{db}$ is constrained to small values, $|\theta_{db}|\lesssim0.04$, and is compatible with zero.
When $\delta$ is free, the best-fit value of $\theta_{db}$ increases, and the posterior of $\delta$ has three separate narrow maxima, near $-0.2$, $0.75$, and just below~$\pi$.

\begin{table}[t]
    \centering
    \renewcommand{\arraystretch}{1.3}
    \begin{tabular}{lcccc}
        \toprule
        & SM & 2 parameters & 3 parameters & 4 parameters \\
        \midrule
        $g_{Z^\prime}$      & -- & $0.177$  & $0.152$  & $0.155$  \\
        $\theta_{sb}$  & -- & $-0.082$ & $-0.105$ & $-0.094$ \\
        $\theta_{db}$  & -- & --      & $0.017$  & $0.029$  \\
        $\delta$       & -- & --      & --      & $3.03$   \\
        \midrule
        $\chi^2_{\rm best}$               & 909.3 & 854.5 & 853.0 & 841.8 \\
        $\Delta\chi^2$                     & --   & 54.8  & 56.3  & 67.5 \\
        $\ln\mathcal{Z}$                   & $-454.6$ & $-432.6$ & $-432.9$ & $-431.2$ \\
        $\Delta\ln\mathcal{Z}$             & --   & 22.0  & 21.7  & 23.4 \\
        \bottomrule
    \end{tabular}
    \caption{Plan~B $Z^\prime$ Model fits to 618 observables, showing
      best-fit values of the $Z^\prime$ parameters, minimum $\chi^2$, and log-evidence
      for the SM and for the two-, three-, and four-parameter fits, with
      $M_{Z^\prime}=3$~TeV. The differences $\Delta\chi^2$ and
      $\Delta\ln\mathcal{Z}$ are taken with respect to the SM.
      Since the SM has no free parameters, its evidence is its likelihood, $\ln\mathcal{Z}=-\chi^2/2$.
      A dash marks a
      parameter that is not free: $\theta_{db}=0$ in the two-parameter fit and
      $\delta=0$ in the three-parameter fit. The $95\%$ credible regions of the parameters are shown in \reffig{contour_uv}.
    \label{tab:uv_model_selection}}
\end{table}

\reftab{uv_model_selection} also shows the SM for comparison.
All three fits are strongly preferred over the SM on the scale of \refsubsec{fit_methodology}.
In general, the Plan~B $Z^\prime$ Model improves upon the $\chi^2$ of \texttt{smelli}'s SM computation (\emph{without} including a contribution to $\Delta C_9(q^2)$ from the charm loop) by 55 units or more.
Each additional parameter lowers $\chi^2_{\rm best}$, but only changes the evidence a little, because the gain in $\chi^2$ is partly or fully compensated by the Occam penalty in \refeq{evidence_kl}.
Adding $\theta_{db}$ lowers $\chi^2$ by only $1.5$, while the data constrain $\theta_{db}$ to a small range, so that the evidence stays essentially unchanged.
Adding $\delta$ lowers $\chi^2$ by $11.2$, but increases the evidence only weakly, because the lower $\chi^2$ is reached only in the narrow regions of $\delta$ described above.
According to the scale in \refsubsec{fit_methodology}, there is only a weak preference for the four-parameter fit.
The three fits therefore describe the current data approximately equally well, and the evidence does not yet single out one of them.
One reason for this is that $\theta_{db}$ is fixed by $B_d$ mixing and by $b\to d\ell^+\ell^-$ decays, whose measurements still have large uncertainties.
The LHCb Upgrade~II at the HL-LHC is expected to bring these measurements to the precision reached today for $b\to s\ell^+\ell^-$ transitions~\cite{Vagnoni:2025qfv}, so that the $b\to d$ couplings of the $Z^\prime$ can then be determined, as we discuss in \refsubsec{prospects}.

The posterior distributions, and hence the best-fit points and credible intervals that we use in the following, are independent of the prior ranges, since these contain the whole region of non-negligible likelihood.
The evidence depends on the prior ranges through the Occam penalty, but its preference for the $Z^\prime$ over the SM, $\Delta\ln\mathcal{Z}\simeq22$, is so large that it holds for any reasonable choice of the priors.

\begin{figure}[t]
  \centering
  \includegraphics[width=0.48\textwidth]{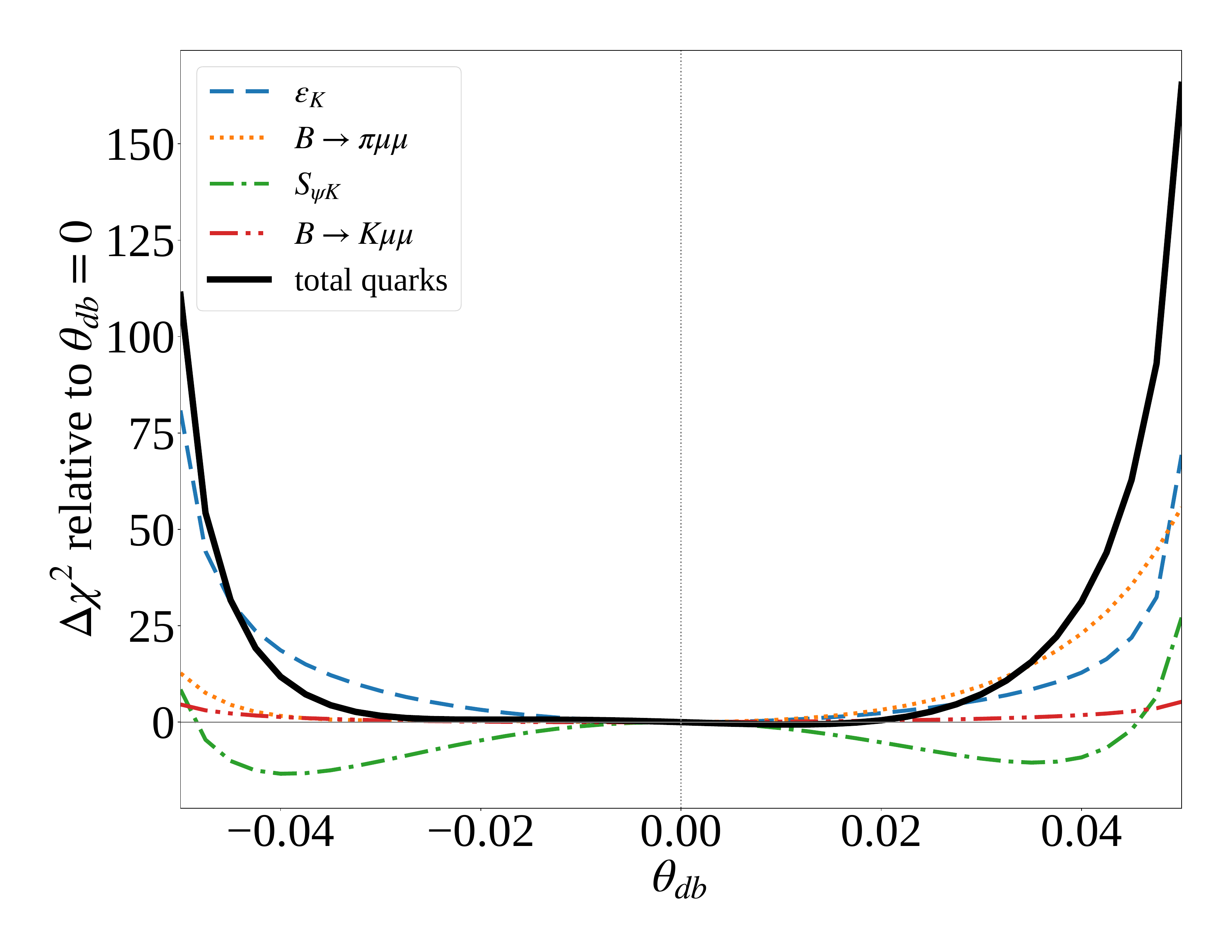}
  \includegraphics[width=0.48\textwidth]{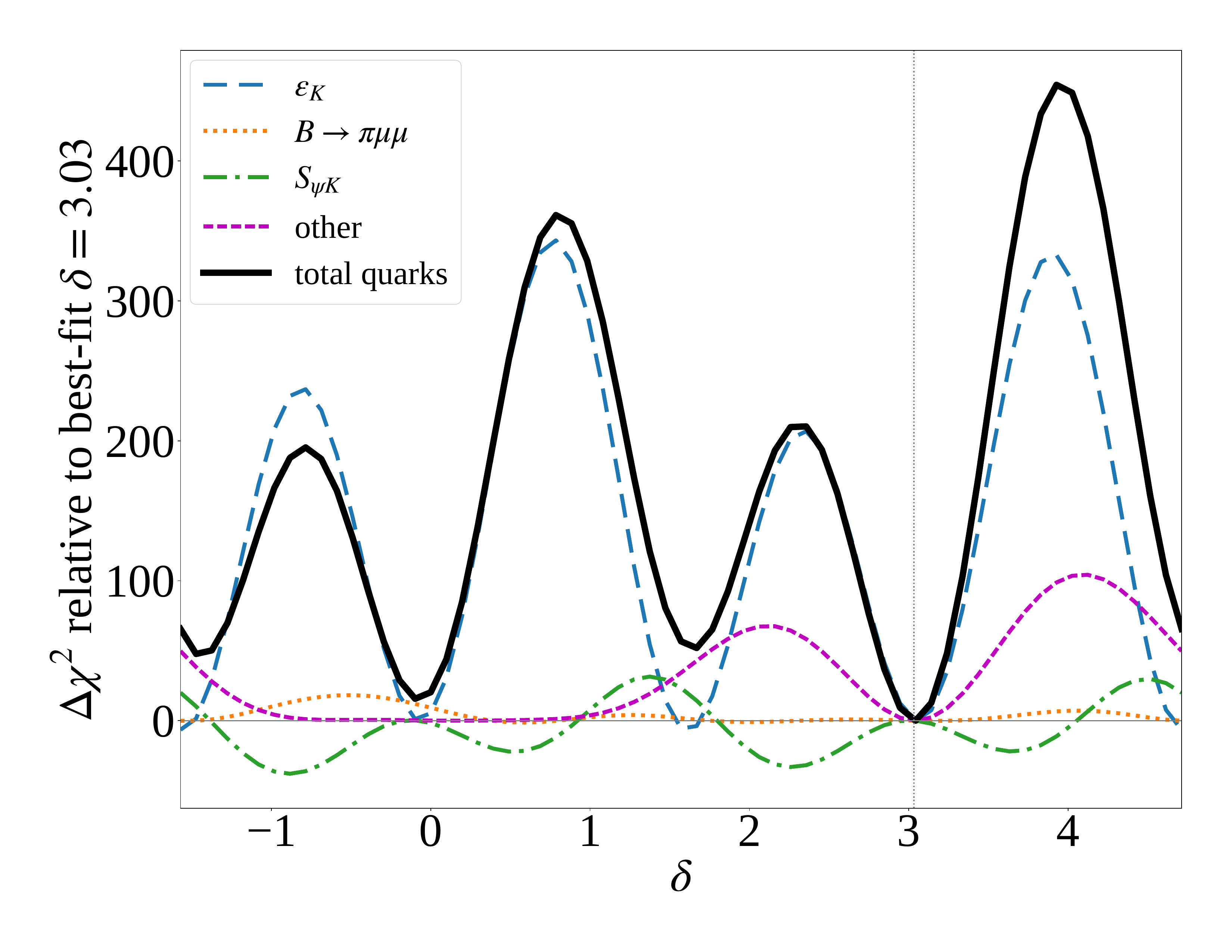}
  \caption{Investigation of the parameter space of the Plan~B $Z^\prime$ Model in the (left panel) three-parameter fit and (right panel) four-parameter fit for $M_{Z^\prime}=3$~TeV.
    Plan~B Model parameters other than that on the abscissa are fixed at their respective best-fit values (see \reftab{uv_model_selection}).
    The ``other'' category in the right-hand panel displays the sum of the contributions of observables in the quarks category that are not otherwise displayed.
    \label{fig:regions}}
  \end{figure}
We see an indication of how the Plan~B $Z^\prime$ Model's parameter space is shaped by the parameter scans in \reffig{regions} in certain directions around the best-fit parameter point for the three- and four-parameter fits.
The figure shows that the indirect $CP$-violation observable $\epsilon_K$ is instrumental in constraining the fit in each case.
The $Z^\prime$ contribution to $K$--$\bar K$ mixing is proportional to $(\Lambda^{d_L})_{12}^2$, which \refeq{Lambda_ansatz} shows is proportional to $e^{-2 i \delta}$.
The $\epsilon_K$ constraint therefore has a period of $\pi$ in $\delta$.
Even when $\delta=0$, as in the three-parameter best-fit case (the left-hand panel of \reffig{regions}), $\epsilon_K$ is the main observable constraining $|\theta_{db}|$ to be small, together with $B\to\pi\mu^+\mu^-$ for $\theta_{db}>0$, via its effect on the prediction of $\Delta M_d/\Delta M_s$ and the CKM-input scheme, as explained towards the end of \refsubsec{EFT_Matching}.

The improvement in the fit obtained by varying $\delta$ comes mostly from the $CP$ asymmetries of $\Delta F=2$ processes, $S_{\psi K}$ and $\epsilon_K$, whose predictions are correlated.
\texttt{smelli} determines the CKM elements from a small set of observables that includes $\Delta M_d/\Delta M_s$~\cite{Aebischer:2018iyb}.
Since the $Z^\prime$ contributes to $B_s$ and $B_d$ mixing, it shifts the CKM elements obtained in this way, and hence the predictions of both $S_{\psi K}$ and $\epsilon_K$, even for $\delta=0$.
For $\delta=0$, the $Z^\prime$ contribution to $K$--$\bar K$ mixing itself is real, see \refsubsec{EFT_Matching}, so that the $Z^\prime$ changes $\epsilon_K$ only through the CKM elements, in a way correlated with the shift of $S_{\psi K}$.
A non-zero $\delta$ gives this contribution an imaginary part proportional to $\sin2\delta$ and changes the phase of the contribution to $B_d$ mixing, so that the fit can shift $\epsilon_K$ and $S_{\psi K}$ independently and ease the tension between them.
A study of this effect requires a more complete set of $CP$-violating
observables (see e.g.\ Ref.~\cite{Capolupo:2026ygh}) and is beyond the scope of this work.
For the comparison with the residual charm-loop contributions in \refsubsec{charm_vs_Zp}, we therefore use the three-parameter fit, in which the $Z^\prime$ couplings are real.

\subsection{Fits of residual charm-loop effects in the SM}
\label{subsec:SM_params_fit}

We now determine the residual charm-loop contributions of \refsubsec{charm_fit_scenarios} from data, keeping all short-distance Wilson coefficients at their SM values.
As throughout this work, we use our modified versions of \texttt{flavio} and \texttt{smelli}, based on releases v2.6.2 and v2.4.2 and described in \refsubsec{flavio_param} and \refsubsec{dataset}, respectively; both are publicly available at \url{https://github.com/gubernari/flavio} and \url{https://github.com/gubernari/smelli}.
The fits use the \texttt{smelli} fast likelihood for quark-flavour observables described in \refsubsec{dataset} and minimise $\chi^2=-2\ln L$ with respect to the real hadronic coefficients of each scenario, with $a_0=0$ as discussed in \refsubsec{charm_fit_scenarios}.
The theory covariance matrix is computed once at the SM point, using the default \texttt{flavio} parameter uncertainties, which include its estimates of subleading hadronic corrections.
The fitted coefficients therefore change only the central values of the predictions, not their uncertainties.
In the following, ``SM'' denotes the hypothesis $\Delta C_9=0$, i.e.\ SM Wilson coefficients with the default \texttt{flavio} treatment of non-local effects; it yields $\chi^2_{\rm SM}=704.8$ for the 421 observables of the likelihood.

The best-fit values for the three scenarios of \refsubsec{charm_fit_scenarios}, with their $1\sigma$ uncertainties, are collected in \reftab{deltaC9_bestfit}.
In Scenario~2, $a_1$ and $a_2$ are anti-correlated ($\rho\simeq-0.7$) and $c_1$ and $c_2$ are mildly correlated ($\rho\simeq0.3$), while the correlations between low- and high-$q^2$ coefficients are negligible.
In Scenario~2, the four coefficients improve the fit by $\Delta\chi^2=\chi^2_{\rm SM}-\chi^2_{\rm min}=62.5$, which corresponds to a $7.1\sigma$ preference for a non-vanishing residual charm-loop contribution over the SM.\footnote{%
    The $\Delta\chi^2$ value is turned into a $p$-value using a $\chi^2$ distribution with $N_{\rm par}$ degrees of freedom, where $N_{\rm par}$ is the number of additional parameters; this is the probability that adding $N_{\rm par}$ parameters improves $\chi^2$ by at least $\Delta\chi^2$ by chance alone. The quoted number of standard deviations is the corresponding two-sided significance of a one-dimensional Gaussian distribution.
}
Scenario~1, which separates pseudoscalar and vector final states, improves the fit by $\Delta\chi^2=73.0$ with respect to the SM, i.e.\ by $10.5$ units for four additional parameters with respect to Scenario~2.
We discuss below whether these additional parameters are needed.

As a cross-check of the choice $a_0=0$ made in \refsubsec{charm_fit_scenarios}, we have repeated the fits of Scenarios~1 and~2 with free pole coefficients.
Releasing $a_0$ improves the fit by $\Delta\chi^2=4.0$ in Scenario~2, with $a_0=-1.13\pm0.56\,\GeV^2$, and by $\Delta\chi^2=9.9$ for the two additional parameters of Scenario~1, corresponding to $2.0\sigma$ and $2.7\sigma$, respectively.
The latter gain comes from the pseudoscalar coefficient $a_0^P=-5.7\pm2.7\,\GeV^2$, which is compensated by large values of $a_1^P=3.2\pm1.9$ and $a_2^P=-0.78\pm0.38\,\GeV^{-2}$.
Over the fitted range, the $1/q^2$ term is therefore largely degenerate with the constant and linear terms, and the data do not yet require a pole term.
We therefore keep $a_0=0$ in the main fits.

\begin{table}[t]
    \centering
    \renewcommand{\arraystretch}{1.3}
    \begin{tabular}{lcccc}
        \toprule
        & \multicolumn{2}{c}{Scenario~1} & Scenario~2 & Scenario~3 \\
        \cmidrule(lr){2-3}
        & $B\to P$ & $B\to V$ & & \\
        \midrule
        $a_1$                      & $-1.22 \pm 0.50$ & $-1.01 \pm 0.29$ & $-0.92 \pm 0.24$ & $-0.84 \pm 0.10$ \\
        $a_2\,[\mathrm{GeV}^{-2}]$ & $-0.073 \pm 0.090$ & $-0.037 \pm 0.065$ & $-0.053 \pm 0.050$ & $0$ \\
        $c_1$                      & $-1.21 \pm 0.24$ & $-0.32 \pm 0.20$ & $-0.70 \pm 0.11$ & $=a_1$ \\
        $c_2\,[\mathrm{GeV}^{-2}]$ & $\phantom{-}0.097 \pm 0.058$ & $\phantom{-}0.134 \pm 0.079$ & $\phantom{-}0.054 \pm 0.040$ & $0$ \\
        \midrule
        $N_{\rm par}$            & \multicolumn{2}{c}{8} & 4 & 1 \\
        $\Delta\chi^2$ w.r.t.\ SM & \multicolumn{2}{c}{73.0} & 62.5 & 56.0 \\
        \bottomrule
    \end{tabular}
    \caption{Best-fit values of the residual charm-loop coefficients defined in \refeqs{deltaC9-low-P}{deltaC9-high-V}, with $a_0=0$, for Scenario~1, \refeq{charm-spin-separated}, Scenario~2, \refeq{charm-universal}, and Scenario~3, \refeq{charm-constant}, in which $c_1=a_1$ and $a_2=c_2=0$ are fixed. $\Delta\chi^2$ is measured with respect to the SM, i.e.\ to $\Delta C_9=0$ with the default \texttt{flavio} treatment of non-local effects, which gives $\chi^2_{\rm SM}=704.8$.}
    \label{tab:deltaC9_bestfit}
\end{table}

\begin{figure}[t]
    \centering
    \includegraphics[width=0.75\textwidth]{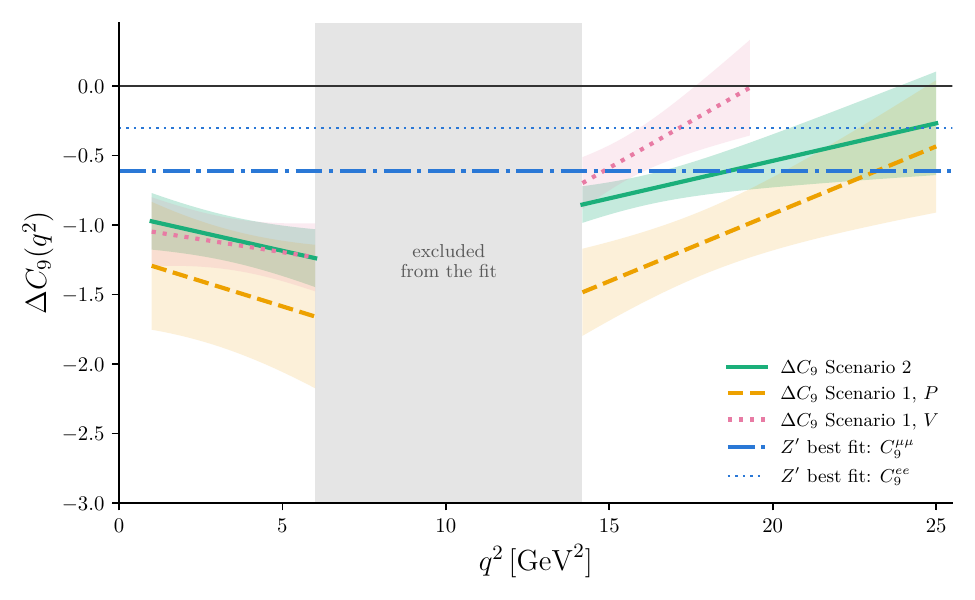}
    \caption{Fitted residual charm-loop contribution $\Delta C_9(q^2)$ at
      $1\sigma$ for Scenario~2 (solid) and for the pseudoscalar (dashed) and
      vector (dotted) contributions of Scenario~1, shown over the $q^2$ ranges
      covered by the fitted data, $q^2\leq6\,\GeV^2$ and $14.18\leq
      q^2\leq25\,\GeV^2$, where the vector-meson data, and hence the dotted
      curve, end at $19.3\,\GeV^2$; above the charmonium resonances the
      correction is linear in $q^2$,
      \refeqa{deltaC9-high-P}{deltaC9-high-V}. Data in the region
      $6<q^2<14\,\GeV^2$, shaded in grey, are deliberately excluded from the
      fit because this would require a fit to the
      charmonium resonances, which is beyond the scope of this paper. The horizontal dash-dotted and dotted lines show the short-distance shifts $C_9^{sb\mu\mu}$ and $C_9^{sbee}$ generated by the best-fit point of the three-parameter fit of the Plan~B $Z^\prime$ Model used in \refsubsec{charm_vs_Zp}.}
    \label{fig:deltaC9_q2}
\end{figure}

The fitted functions $\Delta C_9(q^2)$ of Scenarios~1 and~2, including their $1\sigma$ uncertainty bands, are shown in \reffig{deltaC9_q2}.
The dotted vector-meson curve rises visibly at high $q^2$, from $\Delta C_9\simeq-0.7$ at $14.18\,\GeV^2$ to $\Delta C_9\simeq0$ at the end of the vector-meson data at $19.3\,\GeV^2$.
This visual effect should not be overinterpreted: it reflects the slope $c_2^V=0.134\pm0.079\,\GeV^{-2}$, which differs from zero by only $1.7\sigma$, and the pointwise band widens accordingly towards the endpoint.
Moreover, the long-distance contributions vary rapidly at high $q^2$ because of the broad charmonium resonances~\cite{Bordone:2026wov}, so a linear function describes them only on average over the fitted range.

Four features of the fit results stand out:
\begin{enumerate}
    \item In Scenario~2, the residual charm-loop contribution at low $q^2$ is nearly constant: the slope $a_2=-0.053\pm0.050\,\GeV^{-2}$ is compatible with zero, and $\Delta C_9$ only changes from $-0.97$ at $q^2=1\,\GeV^2$ to $-1.24$ at $6\,\GeV^2$.

    \item Above the charmonium resonances, Scenario~2 gives a correction of similar size, $c_1=-0.70\pm0.11$, with a mild positive slope, $c_2=0.054\pm0.040\,\GeV^{-2}$.
    In Scenarios~1 and~2, none of the fitted slopes differs from zero by more than $1.7\sigma$.

    \item The $\chi^2$ improvement of Scenario~1 over Scenario~2 comes from high $q^2$.
    At low $q^2$ the pseudoscalar and vector coefficients agree within their uncertainties, whereas above the charmonium resonances the $B\to K\mu^+\mu^-$ branching fractions require a larger shift, $c_1^P=-1.21\pm0.24$, than the $B\to K^*\mu^+\mu^-$ and $B_s\to\phi\mu^+\mu^-$ observables, $c_1^V=-0.32\pm0.20$.
    This difference, $c_1^P-c_1^V=-0.89\pm0.30$, deviates from zero by $3.0\sigma$ and accounts for most of the $\Delta\chi^2=10.5$ between Scenarios~1 and~2.
    This number does not mean that Scenario~2 is excluded at $3\sigma$.
    It refers to a single combination of coefficients, singled out after the fit as the largest of the four differences between pseudoscalar and vector coefficients.
    A fair comparison of the two scenarios must account for all four additional parameters of Scenario~1, and then the preference for Scenario~1 over Scenario~2 is only $2.1\sigma$, as we show below with a likelihood-ratio test.
    Moreover, at high $q^2$ the $B\to K$ data are mainly branching fractions, which fix only the overall rate.
    A shift of $C_9$ and a change of the $B\to K$ form factors both change this rate, and the fit cannot distinguish them.
    Part of the difference between $c_1^P$ and $c_1^V$ could therefore come from the $B\to K$ form factors rather than from charm loops.

    \item The fit parameters of Scenario~2 are close to those of Scenario~3.
    In Scenario~2, the constants at low and high $q^2$ are similar, $a_1=-0.92\pm0.24$ and $c_1=-0.70\pm0.11$, and both slopes are compatible with zero, which is what Scenario~3 assumes.
    Indeed, Scenario~3, with its single constant $\Delta C_9=-0.84\pm0.10$, improves on the SM by $\Delta\chi^2=56.0$ for one parameter ($7.5\sigma$).
    This constant has the same effect on the fitted $b\to s\ell^+\ell^-$ amplitudes as a real shift $C_9^{\rm NP}\simeq-0.8$ of the short-distance Wilson coefficient.
    Its size is large compared with the residual non-local effects expected from the light-cone operator product expansion and dispersive analyses~\cite{Gubernari:2020eft,Gubernari:2022hxn}.
    This is the well-known ambiguity between short-distance NP and long-distance charm-loop effects in $b\to s\ell^+\ell^-$ decays~\cite{Jager:2012uw,Lyon:2014hpa,Jager:2014rwa,Ciuchini:2015qxb,Ciuchini:2022wbq,Isidori:2024lng,Mutke:2024tww,Isidori:2025dkp}.
    The fits presented here, which exclude the charmonium region, cannot resolve this ambiguity on their own.
    Additional information on the non-local contributions can help to separate the two interpretations, for example from the dispersive approach of Refs.~\cite{Gubernari:2020eft,Gubernari:2022hxn}, which uses the measured $B\to K^{(*)}J/\psi$ and $B\to K^{(*)}\psi(2S)$ amplitudes, or from the LHCb amplitude analyses that fit short- and long-distance contributions together, including the charmonium region~\cite{LHCb:2016due,LHCb:2023gpo,LHCb:2023gel,LHCb:2024onj}.
\end{enumerate}

We now test whether the additional parameters of Scenarios~1 and~2 are needed, or whether Scenario~3 suffices.
A scenario with more parameters always fits at least as well, so the relevant criterion is whether its $\chi^2$ gain is larger than expected by chance.
We assess this with a likelihood-ratio test~\cite{Cowan:2010js,ParticleDataGroup:2024cfk}, which applies when one scenario is a special case of the other, as Scenario~3 is of Scenarios~1 and~2.
If the simpler scenario were true, the $\Delta\chi^2$ between the two would follow a $\chi^2$ distribution with as many degrees of freedom as additional parameters, and we convert the corresponding $p$-value into a number of standard deviations.
We read a significance below about $2\sigma$ ($p\gtrsim0.05$) as compatible with a statistical fluctuation, i.e.\ the additional parameters are not needed.
A significance of at least $3\sigma$ ($p\lesssim3\times10^{-3}$) is the threshold conventionally used in particle physics for evidence~\cite{Lyons:2013yja,ParticleDataGroup:2024cfk}, and values in between indicate a mild preference.
With respect to Scenario~3, Scenario~2 improves the fit by $\Delta\chi^2=6.4$ for three additional parameters ($1.7\sigma$), and Scenario~1 by $\Delta\chi^2=17.0$ for seven additional parameters ($2.4\sigma$).
The same test gives $2.1\sigma$ for Scenario~1 with respect to Scenario~2, so the difference between pseudoscalar and vector modes discussed above is not significant once all four additional parameters are taken into account.
The current data therefore do not require more than a single constant shift, although they leave room for the different high-$q^2$ behaviour of pseudoscalar and vector modes discussed above.

The slopes visible in \reffig{deltaC9_q2} cannot therefore be interpreted as evidence for a $q^2$ dependence of the residual charm-loop contribution.
These slopes are also defined relative to the \texttt{flavio} description of the non-local contributions, which includes the perturbative charm loop and QCD factorisation but not the narrow charmonium resonances.
The predictions of Ref.~\cite{Gubernari:2022hxn} include the $J/\psi$ and $\psi(2S)$ resonances through a dispersive parametrisation constrained by $B\to K^{(*)}J/\psi$ and $B\to K^{(*)}\psi(2S)$ data.
At low $q^2$, their central values agree with QCD factorisation within uncertainties, while their uncertainties grow towards the $J/\psi$ resonance, mainly because the phase of the $J/\psi$ contribution relative to the short-distance amplitude is not measured~\cite{Gubernari:2022hxn}.
With these predictions as reference, the bins close to $6\,\GeV^2$ would therefore carry less weight, and the data would be, if anything, even more compatible with a $q^2$-independent $\Delta C_9$.
\medskip

\begin{figure}[!t]
    \centering
    \includegraphics[width=\textwidth]{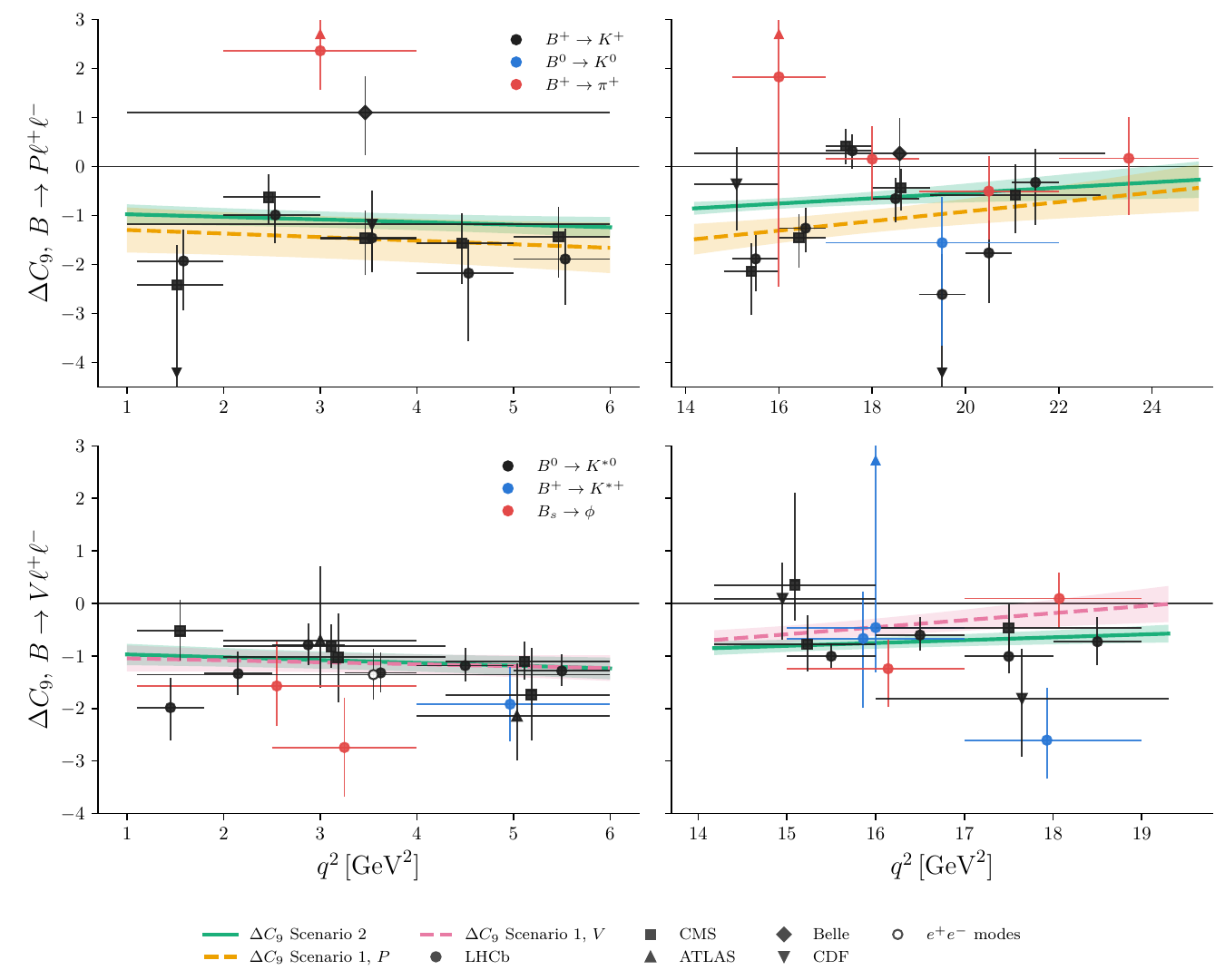}
    \caption{Individual measurements translated into $\Delta C_9$ bin by bin, compared with the fitted functions of Scenario~2 (solid) and of the pseudoscalar (dashed, upper panels) and vector (dashed, lower panels) contributions of Scenario~1, for $B\to P\ell^+\ell^-$ (upper) and $B\to V\ell^+\ell^-$ (lower) decays at low (left) and high (right) $q^2$. Each point combines all observables of one publication in one $q^2$ bin; colours indicate the decay channel, markers the experiment, and open markers the $e^+e^-$ modes. Arrows indicate that the $1\sigma$ interval extends beyond the plotted range. Measurements that do not constrain $\Delta C_9$ to better than $\pm1$ on either side are not shown, except for $B^+\to\pi^+\mu^+\mu^-$, for which every measurement whose solution lies within the plotted range is shown. The omitted measurements are mainly the less precise branching fractions (those of CDF, and of LHCb for $B^0\to K^0$, $B^+\to K^{*+}$, and $B_s\to\phi$ in some bins), $P_1$ and $P'_5$ from CMS at $\sqrt{s}=8\,\mathrm{TeV}$, and the angular analyses of $B^+\to K^{*+}\mu^+\mu^-$ and $B_s\to\phi\ell^+\ell^-$. For $B^+\to\pi^+\mu^+\mu^-$, the vertical axis shows the residual charm function itself, which enters the $b\to d$ amplitude as $(1+\epsilon_u)\Delta C_9$, see \refsubsec{flavio_param}. See the text for details.}
    \label{fig:deltaC9_bins}
\end{figure}

To see which measurements drive the fitted functions of \reffig{deltaC9_q2}, we convert each measurement into an effective value of $\Delta C_9$ in its $q^2$ bin, in the spirit of Ref.~\cite{Bordone:2024hui}.
For each measurement and each bin, we proceed in three steps.
First, we take the best-fit function of Scenario~1, $\Delta C_9^{\rm fit}(q^2)$, and add to it a single constant $\kappa$, so that $\Delta C_9(q^2)=\Delta C_9^{\rm fit}(q^2)+\kappa$.
Second, we fit $\kappa$ to the observables of this measurement in this bin only, with the same experimental and theory uncertainties as in the global fit, and take its $1\sigma$ interval from $\Delta\chi^2=1$.
Third, we plot $\Delta C_9^{\rm fit}+\kappa$ at the centre of the bin in \reffig{deltaC9_bins}.
A point on the band therefore agrees with the global fit, while its distance from the band shows in which direction and how strongly the measurement pulls.
For narrow bins, this is simply a constant $\Delta C_9$ fitted bin by bin, similar to Ref.~\cite{Bordone:2024hui}, which however treats the non-local contributions differently; for wide bins, the fitted $q^2$ dependence within the bin is kept.
Since a branching fraction depends quadratically on $\Delta C_9$, it is reproduced by two distinct values of $\kappa$.
We show the one closest to the fitted function; if $\chi^2$ stays within one unit of its minimum between the two, the $1\sigma$ interval includes both, and arrows mark intervals that extend beyond the plotted range.
The points are correlated, because the form-factor uncertainties are common to all bins and the global fit also includes the experimental correlations between bins, so the bands need not coincide with a naive average of the points.

At low $q^2$, the $B\to K\mu^+\mu^-$ branching fractions from LHCb and CMS and the $B^0\to K^{*0}\mu^+\mu^-$ observables from LHCb, which carry most of the weight, scatter around the fitted functions, whereas the $B_s\to\phi\mu^+\mu^-$ branching fraction in the $[2.5,4]\,\GeV^2$ bin prefers a larger negative shift.
At high $q^2$, the $B^+\to K^+\mu^+\mu^-$ data of LHCb and CMS show the same structure from bin to bin, with both measurements lying above the fitted function in the $[17,18]\,\GeV^2$ bin.
This is where LHCb observed the broad charmonium resonance $\psi(4160)$ in this decay~\cite{LHCb:2013ywr}, a structure that a linear $\Delta C_9(q^2)$ cannot follow.
Taken together, the high-$q^2$ $B^0\to K^{*0}\mu^+\mu^-$ observables of LHCb prefer a shift below the vector band, which is pulled upwards by the other vector-meson data.
\medskip

Finally, we compare our results with other recent analyses.
The data-driven analysis of Ref.~\cite{Bordone:2024hui} finds no significant $q^2$ dependence of the shift in $C_9$ extracted from $B\to K^{(*)}\mu^+\mu^-$ data, in line with our nearly constant correction at low $q^2$.
That analysis, however, includes a dispersive description of the charmonium contributions and therefore does not extract the same quantity.
Two more recent analyses focus on the LHCb $B\to K^*\mu^+\mu^-$ data.
Ref.~\cite{Bordone:2026wov} describes the long-distance contributions, including the charmonium resonances, with a dispersive model whose parameters are fixed by the LHCb amplitude analysis, and extracts $C_9$ from the same angular data in narrow $q^2$ bins that we use.
It finds no evidence for a $q^2$ or helicity dependence, and a shift of $C_9$
with respect to the SM of $-0.52\pm0.25$, smaller in magnitude than our
Scenario~1 vector-meson coefficient $a_1^V=-1.01\pm0.29$.
The two numbers are not expected to coincide: the dispersive model accounts for part of the non-local contributions that our residual function absorbs, and the local form factors, the renormalisation scale, and the data sets differ.
Ref.~\cite{Altmannshofer:2026cwk} fits complex hadronic shifts of the $B\to K^*$ helicity amplitudes to the LHCb data at low $q^2$.
The fitted contributions are compatible with being approximately independent of $q^2$ and of equal size for the $\lambda=0$ and $\lambda=-$ amplitudes, with real parts that mimic a shift of $C_9$ of about $-1$; this agrees with our vector-meson results and with our assumption of a common correction for all helicities.
With the hadronic effects instead fixed to the \texttt{flavio} defaults and all Wilson coefficients free, their fit gives ${\rm Re}\,C_9^{\rm NP}=-0.88\pm0.29$, close to our Scenario~3 value $\Delta C_9=-0.84\pm0.10$.

The uncertainties of the two analyses of Refs.~\cite{Bordone:2026wov,Altmannshofer:2026cwk} are larger than ours for three reasons.
First, both use only $B\to K^*\mu^+\mu^-$ data, whereas our fit also includes the branching fractions of $B\to K\mu^+\mu^-$ and $B_s\to\phi\mu^+\mu^-$, with fine bins at low and high $q^2$, and data from several experiments.
Second, the error of Ref.~\cite{Bordone:2026wov} is dominated by the theory uncertainty of its dispersive model: the fit alone gives $\pm0.13$, comparable to ours, while the choice of subtraction point adds $\pm0.21$.
Our residual $\Delta C_9$ carries no such model uncertainty, because it is itself the free parameter that absorbs the non-local contributions.
Third, the number quoted from Ref.~\cite{Altmannshofer:2026cwk} comes from a fit with eight free Wilson coefficients (real and imaginary parts of $C_9$, $C_9'$, $C_{10}$, and $C_{10}'$), whose correlations inflate the uncertainty on ${\rm Re}\,C_9$.
Ref.~\cite{Altmannshofer:2026cwk} also argues that the non-zero angular observable $S_7$ measured by LHCb requires a strong phase in the hadronic contributions, which our real coefficients cannot generate.
Allowing for imaginary parts of the coefficients is left for future work.

In the next subsection we compare the $\Delta C_9$ fits with the Plan~B $Z^\prime$
Model interpretation of \refsec{Zp_model} and discuss observables that can separate the two.

\subsection{Residual charm loops versus the Plan~B \texorpdfstring{$\boldsymbol{Z^\prime}$}{Z'} Model}
\label{subsec:charm_vs_Zp}

The fits of \refsubsec{SM_params_fit} show that a residual charm-loop contribution with SM Wilson coefficients can also describe the current data, and is therefore an alternative to an NP explanation.
This ambiguity is well known in the literature~\cite{Jager:2012uw,Jager:2014rwa,Lyon:2014hpa,Ciuchini:2015qxb,Ciuchini:2022wbq}.
We now compare the two interpretations, taking as NP explanation the $Z^\prime$ model of \refsec{Zp_model}, in which the shift of $C_9$ is a short-distance effect generated by tree-level $Z^\prime$ exchange.
Our aim is to disentangle them through the different effects they leave on the observables.
Combined analyses of $b\to s$ and $b\to d$ transitions offer a good opportunity to do so, as we discuss at the end of this subsection.

For the residual charm-loop contribution we take Scenario~1 as reference, since it differs most from the $Z^\prime$.
Its correction can depend on $q^2$ and on whether the final-state meson is a pseudoscalar or a vector, whereas the $Z^\prime$ generates a $q^2$-independent shift of $C_9$, common to all final-state mesons.
For the $Z^\prime$ we take the best-fit point of the three-parameter fit of \refsubsec{UV_model_selection}, with $\delta=0$ and $M_{Z^\prime}=3$~TeV: $g_{Z^\prime}=0.15$, $\theta_{sb}=-0.105$, and $\theta_{db}=0.017$.
At $\mu=4.8\,\GeV$ this point gives $C_9^{sb\mu\mu}=-0.61$,
$C_9^{sbee}=-0.30$, and $C_9^{db\mu\mu}=-0.41+0.16\,i$, while $C_{10}$ and the
primed coefficients stay below $0.02$ in magnitude.\footnote{%
    The CKM elements used in our numerical computation are extracted by \texttt{smelli} including the $Z^\prime$ contribution to $\Delta M_d/\Delta M_s$, see \refsubsec{EFT_Matching}.
    This is why the values above differ slightly from those obtained from \refeqs{C9_numerical}{c9dbmm} with the CKM elements of \refeq{VCKM}.
}
The $Z^\prime$ parameters are fitted to the full likelihood of \refsubsec{UV_model_selection}, which also contains the LFU ratios and the electroweak and LEP-2 data.
The $\Delta C_9$ coefficients are fitted to the quark likelihood alone, since a residual charm-loop contribution leaves the LFU ratios at their SM values and does not enter the electroweak and LEP-2 observables.

\begin{table}[t]
    \centering
    \renewcommand{\arraystretch}{1.3}
    \begin{tabular}{lccccc}
        \toprule
        Hypothesis & $N_{\rm par}$ & $\chi^2_{\rm quarks}$ & $\Delta\chi^2$ & pull $[\sigma]$ & $\chi^2_{\rm LFU}$ \\
        \midrule
        SM                                  & 0 & 704.8 & 0    & -- & 17.9 \\
        $\Delta C_9$ Scenario~1             & 8 & 631.7 & 73.0 & 7.1 & 17.9 \\
        $\Delta C_9$ Scenario~2             & 4 & 642.3 & 62.5 & 7.1 & 17.9 \\
        $\Delta C_9$ Scenario~3             & 1 & 648.7 & 56.0 & 7.5 & 17.9 \\
        $Z^\prime$ ($g_{Z^\prime}$, $\theta_{sb}$, $\theta_{db}$) & 3 & 646.3 & 58.4 & 7.1 & 20.4 \\
        \bottomrule
    \end{tabular}
    \caption{Comparison of the SM, the three residual charm-loop scenarios, and the
      $Z^\prime$ model on a common likelihood. $\chi^2_{\rm quarks}$ refers to
      the fast likelihood for quark-flavour observables and $\Delta\chi^2$
      is measured with respect to the SM; the pull converts $\Delta\chi^2$
      into a significance for $N_{\rm par}$ degrees of
      freedom. $\chi^2_{\rm LFU}$ refers to the LFU ratios, which are not
      used in the $\Delta C_9$ fits. }
    \label{tab:charm_vs_Zp_chi2}
\end{table}

To compare the hypotheses, we evaluate them on a common likelihood, namely the quark likelihood supplemented by the LFU ratios.
The resulting $\chi^2$ values are listed in \reftab{charm_vs_Zp_chi2}, which also includes Scenarios~2 and~3 for comparison.
Scenario~1 and the $Z^\prime$ improve on the SM with the same significance of $7.1\sigma$.
Scenario~1 gains more in $\chi^2$, $73.0$ against $58.4$, but with eight parameters instead of three, and the $Z^\prime$ also increases $\chi^2_{\rm LFU}$ by $2.5$.
On the present data, the fit quality alone therefore does not single out one of the two interpretations.

\begin{figure}[!t]
    \centering
    \includegraphics[width=0.8\textwidth]{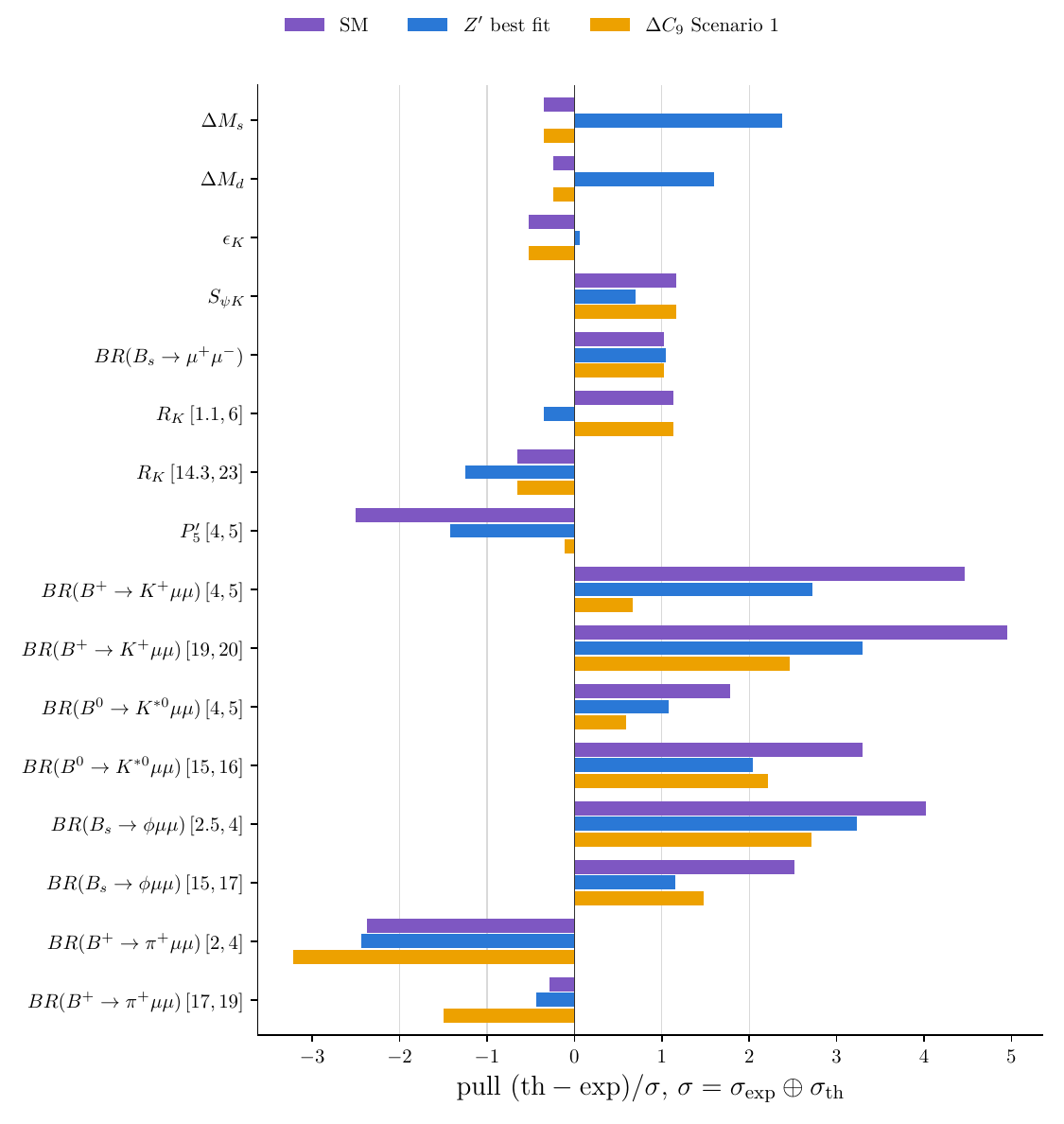}
    \caption{Pulls $(\text{theory}-\text{experiment})/\sigma$ of selected
      observables in the SM, in the $Z^\prime$ model, and in Scenario~1 of the
      $\Delta C_9$ fits. Experimental and theoretical uncertainties are added
      in quadrature. Two kinds of entries are not directly part of the
      likelihood and are shown with Gaussian uncertainties. $\Delta M_d$
      enters \texttt{smelli} only through the ratio $\Delta M_d/\Delta M_s$,
      which is used to determine the CKM elements. $P'_5$ in the
      $[4,5]\,\GeV^2$ bin is obtained from the LHCb values of $S_5$ and
      $F_L$~\cite{LHCb:2025mqb}, which enter the fits, as
      $P'_5=S_5/\sqrt{F_L(1-F_L)}$~\cite{Descotes-Genon:2012isb} including
      their correlation.}
    \label{fig:pulls_charm_vs_Zp}
\end{figure}

The pulls of individual observables are compared in \reffig{pulls_charm_vs_Zp}.
Both hypotheses reduce the main SM tensions, which arise in the branching fractions of $B^+\to K^+\mu^+\mu^-$ and $B_s\to\phi\mu^+\mu^-$, with SM pulls of $4$--$5\sigma$, and in the angular observable $P'_5$.
Scenario~1 removes the tension in $P'_5$ and reduces the large SM pulls in the $B^+\to K^+\mu^+\mu^-$ branching fraction to at most $2.5\sigma$, whereas the $B_s\to\phi\mu^+\mu^-$ branching fraction in the $[2.5,4]\,\GeV^2$ bin keeps a pull of about $3\sigma$, consistent with the larger negative shift that this bin prefers in \reffig{deltaC9_bins}.
The $Z^\prime$ reduces these tensions less and leaves pulls of about $3\sigma$ in both branching fractions, since its shift $C_9^{sb\mu\mu}=-0.61$ is smaller in magnitude than the Scenario~1 correction at low $q^2$ and, for $B\to K$ decays, also at high $q^2$, see \reffig{deltaC9_q2}.
The size of this shift is limited mainly by $B_s$ mixing and by the LFU ratios, as we discuss below.

The two hypotheses make different predictions for several classes of observables, where the current data already show first, not yet significant, differences:
\begin{itemize}
    \item \textbf{Lepton-flavour universality.}
    The residual charm-loop contribution couples to leptons through the photon and is therefore lepton-flavour universal: it leaves the ratios $R_K$, $R_{K^{*0}}$, and $R_\phi$ at their SM values.
    In the $Z^\prime$ model, the $Z^\prime$ couples vectorially to electrons and muons with charges $-1$ and $-2$, so that $C_9^{ee}=C_9^{\mu\mu}/2$ and the LFU ratios deviate from unity.
    At its best-fit point, the $Z^\prime$ lowers all LFU ratios, which improves the
    agreement for the ratios measured below unity, such as the low-$q^2$ $R_K$ from LHCb, but worsens it for most others, so that $\chi^2_{\rm LFU}$ increases by $2.5$.
    Precise LFU measurements, including the electron modes such as $B_s\to\phi e^+e^-$, therefore directly test this $Z^\prime$ interpretation.

    \item \textbf{Correlation between $\bs{b\to s}$ and $\bs{b\to d}$ transitions.}
    In the $\Delta C_9$ fits, the shift of $C_9$ in $b\to d$ decays is fixed by the one fitted in $b\to s$ decays.
    The charm loop arises in both transitions from the same $c\bar c$ pair, which is created by the current-current operators and converts into the lepton pair through a photon.
    Replacing the final $s$ quark by a $d$ quark changes only the CKM factor, which gives the factor $(1+\epsilon_u)$, and the light meson in the final state, which leads to small $SU(3)$-breaking effects.
    In the $Z^\prime$ model, instead, the $b\to d$ shift $C_9^{db\mu\mu}$ is controlled by the independent mixing angle $\theta_{db}$.
    The $B^+\to\pi^+\mu^+\mu^-$ branching fraction measured in the $[2,4]\,\GeV^2$ bin lies above the SM prediction.
    The residual charm-loop contribution lowers this prediction and increases the tension from $2.4\sigma$ to about $3\sigma$, whereas the $Z^\prime$ leaves it almost unchanged.
    The ratio $\B_\pi/\B_K$ of the $B^+\to\pi^+\mu^+\mu^-$ and $B^+\to K^+\mu^+\mu^-$ branching fractions in the same $q^2$ bin is therefore a sensitive probe that distinguishes the two hypotheses, as we discuss in more detail below.

    \item \textbf{$\bs{q^2}$ dependence.}
    The $Z^\prime$ generates a $q^2$-independent shift of $C_9$, which is the same at low and high $q^2$ and for all final states.
    A residual charm-loop contribution can in general depend on $q^2$, on the final state, and on the helicity.
    In Scenario~1 (\refsubsec{SM_params_fit}), none of the fitted slopes differs from zero by more than $1.7\sigma$, whereas the pseudoscalar and vector corrections above the charmonium resonances differ by $3.0\sigma$ in the constant term $c_1$.
    Once all four additional parameters are taken into account, however, the preference for Scenario~1 over Scenario~2 is only $2.1\sigma$.
    A dependence on the final state of this kind is not generated by a universal shift of $C_9$.

    \item \textbf{Observables beyond semileptonic decays.}
    The $Z^\prime$ also contributes at tree level to $B_s$--$\bar B_s$ and $B_d$--$\bar B_d$ mixing, while the residual charm-loop contribution does not.
    At its best-fit point, it raises the predicted $\Delta M_s$ and $\Delta
    M_d$ to $2.4\sigma$ and $1.6\sigma$ above the measurements, respectively, see \reffig{pulls_charm_vs_Zp}. 
    Together with the LFU ratios, $\Delta M_s$ therefore limits the $Z^\prime$ couplings and hence the size of $C_9^{sb\mu\mu}$.
    Since $\Delta M_s$ and $\Delta M_d$ are measured very precisely, this test is limited by the SM predictions, i.e.\ by the hadronic matrix elements from lattice QCD and by the CKM elements, in particular $|V_{cb}|$~\cite{Charles:2020dfl}.
    Since the $Z^\prime$ couples vectorially to muons, neither hypothesis modifies $C_{10}$, and hence $B_s\to\mu^+\mu^-$, at leading order.
\end{itemize}

Among these tests, combined analyses of $b\to s$ and $b\to d$ transitions are particularly promising, because the two hypotheses make clearly different predictions for them.
In Scenario~1, $B\to K$ and $B\to\pi$ decays share the same correction, so the residual charm-loop contribution lowers both branching fractions by about $30\%$ and leaves $\B_\pi/\B_K$ at its SM value.
In the $Z^\prime$ model, instead, the $b\to d$ shift is set independently by $\theta_{db}$ and $\delta$, see \refeq{c9dbmm}.
At the best-fit points, the $Z^\prime$ lowers the $B\to K$ branching fraction by about $13\%$ but leaves the $B\to\pi$ one almost unchanged, or even increases it for $\delta\simeq\pi$, so that $\B_\pi/\B_K$ rises by up to about $25\%$.
If future measurements find the $B\to\pi\mu^+\mu^-$ branching fraction at or above the SM prediction while the deficit in $b\to s$ decays persists, a residual charm-loop contribution common to $b\to s$ and $b\to d$ decays would be strongly disfavoured.
This conclusion requires control of the hadronic effects specific to $b\to d$ transitions: the up-quark loops, which are not CKM suppressed ($|\epsilon_u|\simeq0.4$), and weak annihilation in $B^+\to\pi^+\ell^+\ell^-$.
These can be tested by comparing $B^0\to\pi^0$ with $B^+\to\pi^+$ decays and low with high $q^2$, through the direct $CP$ asymmetry, and with $b\to d$ decays into vector mesons such as $B_s\to\bar K^{*0}\mu^+\mu^-$.
Finally, the ratio $R_\pi$ of the $B\to\pi\mu^+\mu^-$ and $B\to\pi e^+e^-$ branching fractions stays at its SM value for any hadronic effect, but not in the $Z^\prime$ model, where $C_9^{dbee}=C_9^{db\mu\mu}/2$.
We discuss the reach of future measurements for these and the other tests above in the next subsection.

\subsection{Prospects at the HL-LHC and FCC-ee}
\label{subsec:prospects}

We now estimate how well future measurements can separate the two hypotheses.
With the setup of \refsubsec{charm_vs_Zp}, we compute the predictions of the SM, of Scenario~1, and of the $Z^\prime$ best-fit points of the three- and four-parameter fits of \refsubsec{UV_model_selection} for observables whose expected experimental precision has been published.
We do not fit pseudo-data; instead, we compare the differences between the predictions with the projected experimental uncertainties and with the present theory uncertainties.
The quoted separations are indicative single-observable estimates, obtained by adding experimental, theory, and Scenario~1 fit uncertainties in quadrature while holding the $Z^\prime$ best-fit points fixed.
They refer to the three-parameter $Z^\prime$ point used in \refsubsec{charm_vs_Zp}; the four-parameter point is listed in \reftab{prospects} and discussed only where it differs.
For the HL-LHC we use the projections for the LHCb Upgrade~II with $300\,\mathrm{fb}^{-1}$~\cite{LHCb:2018roe,ATLAS:2025lrr}, and for the FCC-ee those of Ref.~\cite{Bordone:2025cde} for $6\times10^{12}$ $Z$ bosons.
The results are collected in \reftab{prospects}.

\begin{table}[t]
    \centering
    \small
    \renewcommand{\arraystretch}{1.25}
    \begin{tabular}{lcccccccc}
        \toprule
        Observable & $q^2\,[\GeV^2]$ & SM & Sc.~1 & $Z^\prime$ (3p) & $Z^\prime$ (4p) & $\sigma_{\rm th}$ & $\sigma_{\rm exp}^{\rm proj}$ & Ref. \\
        \midrule
        \multicolumn{9}{l}{\textit{HL-LHC (LHCb Upgrade~II, $300\,\mathrm{fb}^{-1}$)}} \\
        $10^2\,\B_\pi/\B_K$ & $[1.1,6]$   & $2.16$ & $2.18$ & $2.45$ & $2.73$ & $17.8\%$ & $4\%$ & \cite{LHCb:2018roe} \\
        $10^2\,\B_\pi/\B_K$ & $[15,22]$   & $4.04$ & $4.06$ & $4.53$ & $5.14$ & $9.4\%$ & $4\%$ & \cite{LHCb:2018roe} \\
        $R_\pi$              & $[1.1,6]$   & $1.00$ & $1.00$ & $0.95$ & $1.11$ & $<0.1\%$ & $0.047$ & \cite{LHCb:2018roe} \\
        $R_K$                & $[1.1,6]$   & $1.00$ & $1.00$ & $0.93$ & $0.94$ & $<0.1\%$ & $0.007$ & \cite{LHCb:2018roe} \\
        $R_{K^{*0}}$         & $[1.1,6]$   & $1.00$ & $1.00$ & $0.95$ & $0.95$ & $<0.1\%$ & $0.008$ & \cite{LHCb:2018roe} \\
        $P'_5$               & $[4,6]$     & $-0.76$ & $-0.46$ & $-0.63$ & $-0.64$ & $0.07$ & $0.012$ & \cite{ATLAS:2025lrr} \\
        \midrule
        \multicolumn{9}{l}{\textit{FCC-ee ($6\times10^{12}$ $Z$ bosons)}} \\
        $R_{K^{*0}}$         & $[1.1,2.5]$ & $1.00$ & $1.00$ & $0.96$ & $0.96$ & $<0.1\%$ & $1.0\%$ & \cite{Bordone:2025cde} \\
        $R_{K^{*0}}$         & $[2.5,4]$   & $1.00$ & $1.00$ & $0.95$ & $0.95$ & $<0.1\%$ & $1.0\%$ & \cite{Bordone:2025cde} \\
        $R_{K^{*0}}$         & $[4,6]$     & $1.00$ & $1.00$ & $0.94$ & $0.94$ & $<0.1\%$ & $1.0\%$ & \cite{Bordone:2025cde} \\
        $\B_{K^*ee}/\B_{K^*ee}^{\rm SM}$ & $[1.1,2.5]$ & $1$ & $0.88$ & $0.96$ & $0.97$ & $15\%$ & $0.7\%$ & \cite{Bordone:2025cde} \\
        $\B_{K^*ee}/\B_{K^*ee}^{\rm SM}$ & $[2.5,4]$   & $1$ & $0.83$ & $0.94$ & $0.96$ & $16\%$ & $0.7\%$ & \cite{Bordone:2025cde} \\
        $\B_{K^*ee}/\B_{K^*ee}^{\rm SM}$ & $[4,6]$     & $1$ & $0.80$ & $0.94$ & $0.95$ & $16\%$ & $0.7\%$ & \cite{Bordone:2025cde} \\
        \bottomrule
    \end{tabular}
    \caption{Predictions of the SM, of Scenario~1 of the $\Delta C_9$ fits, and of the $Z^\prime$ best-fit points of the three- (3p) and four-parameter (4p) fits, compared with experimental projections. As in \refsubsec{charm_vs_Zp}, $\B_\pi/\B_K$ is the ratio of the $B^+\to\pi^+\mu^+\mu^-$ and $B^+\to K^+\mu^+\mu^-$ branching fractions in the same $q^2$ bin, and $\B_{K^*ee}$ the $B^0\to K^{*0}e^+e^-$ branching fraction. $\sigma_{\rm th}$ is the present theory uncertainty of the SM prediction in our setup; for the LFU ratios it excludes QED effects, for which we allow in the text a $1\%$ uncertainty at the HL-LHC~\cite{LHCb:2018roe} and $0.1\%$ at the FCC-ee~\cite{deBlas:2025gyz}. For $\B_\pi/\B_K$, we adopt an illustrative $4\%$ experimental uncertainty in each bin, motivated by the projected experimental precision of better than $2\%$ on $|V_{td}/V_{ts}|$~\cite{LHCb:2018roe}, since the ratio scales with $|V_{td}/V_{ts}|^2$; that reference does not give separate projections for these bins. The projections for $R_\pi$, $R_K$, and $R_{K^{*0}}$ are statistical uncertainties~\cite{LHCb:2018roe}, and those for the FCC-ee are the statistical uncertainties of Ref.~\cite{Bordone:2025cde}, combined for the electron and muon modes in $R_{K^{*0}}$. The fit uncertainty of the Scenario~1 predictions is about $1\%$ or less, except for $P'_5$ ($\pm0.07$) and $\B_{K^*ee}$ ($2$--$3\%$).}
    \label{tab:prospects}
\end{table}

The ratio $\B_\pi/\B_K$ is the most direct test of the relation between $b\to s$ and $b\to d$ transitions discussed in \refsubsec{charm_vs_Zp}.
In Scenario~1 it stays close to its SM value, because the same residual charm-loop contribution lowers both branching fractions by nearly the same fraction.
The $Z^\prime$ instead raises it, because its $b\to d$ coupling is not tied to the $b\to s$ one.
The present measurement cannot resolve this difference, but the Upgrade~II projection suggests an experimental precision of a few per cent on $\B_\pi/\B_K$~\cite{LHCb:2018roe}.
The test is then limited by the theory uncertainty, which comes from the ratio of the $B\to\pi$ and $B\to K$ form factors.
With the current theory uncertainties and the illustrative $4\%$ experimental uncertainty of \reftab{prospects}, the high-$q^2$ bin separates the $Z^\prime$ from Scenario~1 by only $1.1\sigma$, and the low-$q^2$ bin is less sensitive.
The four-parameter point, whose phase $\delta\simeq\pi$ increases the
$B\to\pi$ rate, gives $2.6\sigma$. 
A more precise form-factor ratio, for example from lattice QCD, would therefore turn $\B_\pi/\B_K$ into a strong test of the charm-loop interpretation itself.
The same relation can be tested for vector mesons through a full angular analysis of $B_s\to\bar K^{*0}\mu^+\mu^-$, which the Upgrade~II data set will allow for the first time~\cite{LHCb:2018roe}.
More generally, the Upgrade~II data set is expected to bring the precision of $b\to d\ell^+\ell^-$ studies to the level currently reached for $b\to s\ell^+\ell^-$ transitions~\cite{Vagnoni:2025qfv}.
The ratio $R_\pi$ is free of form-factor uncertainties, but it separates the two hypotheses by only $1.0\sigma$ ($2.3\sigma$ for the four-parameter point), because the $B^+\to\pi^+e^+e^-$ sample will remain small~\cite{LHCb:2018roe}.

The LFU ratios $R_K$ and $R_{K^{*0}}$ at low $q^2$ provide the clearest test at the HL-LHC.
A residual charm-loop contribution couples to leptons through the photon and cannot change them, whereas the $Z^\prime$ lowers them by $7\%$ and $5\%$, respectively, because it couples differently to electrons and muons.
With the precision expected from the Upgrade~II~\cite{LHCb:2018roe}, the separation from Scenario~1 is $5.7\sigma$ in $R_K$ and $3.8\sigma$ in $R_{K^{*0}}$, allowing conservatively for a $1\%$ theory uncertainty from QED effects~\cite{LHCb:2018roe}, which is expected to decrease to $\O(0.1\%)$ by 2040~\cite{deBlas:2025gyz}.
In this model the deviation of the LFU ratios is fixed by $C_9^{\mu\mu}$, since $C_9^{ee}=C_9^{\mu\mu}/2$, so any $Z^\prime$ contribution large enough to explain the $b\to s\mu^+\mu^-$ data lowers them.
Measurements of $R_K$ and $R_{K^{*0}}$ compatible with their SM predictions at this precision would therefore exclude such contributions, while remaining compatible with the charm-loop interpretation.
The angular observable $P'_5$, in contrast, will be measured much more precisely than it can be predicted today, and it separates the two hypotheses only if its theory uncertainty is reduced substantially.

At the FCC-ee, the main gain is in the electron modes, which LHCb reconstructs with a lower efficiency than the muon modes~\cite{LHCb:2018roe,Bordone:2025cde}.
The $B^0\to K^{*0}e^+e^-$ and $B^0\to K^{*0}\mu^+\mu^-$ branching fractions can be measured with sub-per-cent statistical precision in several bins at low $q^2$~\cite{Bordone:2025cde}, which allows two tests.
First, $R_{K^{*0}}$ can be measured with a statistical precision of about $1\%$ in each bin, giving a separation from Scenario~1 of $3.5\sigma$ in the lowest and $5.7\sigma$ in the highest bin, with the $\O(0.1\%)$ theory uncertainty expected by then~\cite{deBlas:2025gyz}.
The pattern across bins tests whether the data are consistent with a common short-distance shift of $C_9$; the ratio itself need not be constant in $q^2$, as the predictions in \reftab{prospects} illustrate.
Second, the electron branching fractions alone show whether $C_9$ is shifted equally for electrons and muons, as for a charm-loop contribution, or only half as much, as in the $Z^\prime$ model.
This second test requires theory uncertainties of a few per cent, as envisaged in the long-term scenario of Ref.~\cite{Bordone:2025cde}.
For illustration, reducing our present theory uncertainties by a factor of five gives separations of $2.3\sigma$ in the lowest and $3.8\sigma$ in the highest bin, even if the present uncertainty of the Scenario~1 fit is kept.
In addition, $C_9$ can be extracted bin by bin to test for a $q^2$-dependent shift, which could signal long-distance effects; with its long-term theory assumptions and SM-like central values, Ref.~\cite{Bordone:2025cde} finds a precision of about $2\%$ on $C_9$.
The reach of flavour-changing measurements at the FCC-ee for NP models motivated by the present $B$-physics data, and their interplay with electroweak precision tests, are studied in Ref.~\cite{Allwicher:2025bub}.

The two kinds of tests are complementary.
The LFU ratios can falsify the $Z^\prime$ explanation but cannot establish a charm-loop origin of the tensions, since they are equally compatible with the SM.
The relation between $b\to s$ and $b\to d$ transitions and the $q^2$ dependence of the extracted $C_9$, instead, probe the residual charm-loop contribution itself.
These estimates refer to the present best-fit points, which future data will also change.
To our knowledge, no projections are available for the LFU ratios at high $q^2$ at the HL-LHC, nor for $b\to d\ell^+\ell^-$ decays at the FCC-ee, although the two hypotheses differ there as well, as shown for $R_K$ at high $q^2$ in \reffig{pulls_charm_vs_Zp}.

\section{Conclusion}
\label{sec:conclusion}

Tensions between the measured $b\to s\mu^+\mu^-$ observables and their SM predictions have persisted for more than a decade.
They can currently be explained by either NP or underestimated hadronic effects --- particularly the so-called charm-loop contributions --- as both can mimic a shift in $C_9$, making them difficult to distinguish using $b\to s\ell^+\ell^-$ data alone.
In this work, we have shown that $b\to d\ell^+\ell^-$ decays may provide the missing handle.
The charm loop arises in an analogous way in both transitions, so that its contribution to $b\to d$ decays is fixed by the one to $b\to s$ decays, up to small $SU(3)$-breaking effects.
NP contributions need not obey this relation.
In the Plan~B $Z^\prime$ Model considered here, for instance, the magnitude and sign of the $b\to d$ contribution are independently controlled by the parameters $\theta_{db}$ and $\delta$.

We have confronted both explanations with an updated set of $b\to s\ell^+\ell^-$ and $b\to d\ell^+\ell^-$ measurements in the finest available binning.
Both improve the description of the data by about $7\sigma$ with respect to the SM.
The residual charm-loop contribution is well described by a constant shift, $\Delta C_9=-0.84\pm0.10$, with no significant dependence on $q^2$.
The Plan~B $Z^\prime$ Model, which we have extended by a $d$--$b$ mixing angle, reaches the same significance with
three parameters. 
Adding the $CP$-violating phase $\delta$ as a fourth parameter lowers the best-fit $\chi^2$ by a
further $11$ units. 
This improvement comes mainly from the correlated $CP$ asymmetries in $B_d$ and $K$ 
mixing, $S_{\psi K}$ and $\epsilon_K$, and partly from the
$B^+\to\pi^+\mu^+\mu^-$ branching fractions, but currently not much from the direct
$CP$ asymmetries in $B\to\pi\ell^+\ell^-$.
This makes $CP$ violation in meson mixing a promising additional probe of the model.

The $b\to d$ data already give a first hint.
The measured $B^+\to\pi^+\mu^+\mu^-$ branching fraction in the $[2,4]\,\GeV^2$ bin lies above the SM prediction.
A charm-loop contribution common to both transitions lowers this prediction and increases the tension to about $3\sigma$, whereas the $Z^\prime$ leaves it almost unchanged.
The current data therefore mildly disfavour a charm-loop contribution common to $b\to s$ and $b\to d$ transitions.

Future measurements will turn this hint into a decisive test.
LHCb Upgrade~II is expected to bring the precision of $b\to d\ell^+\ell^-$ measurements to the level reached today for $b\to s\ell^+\ell^-$ decays~\cite{Vagnoni:2025qfv}.
The key observables are the $B^0\to\pi^0\mu^+\mu^-$ and $B^+\to\pi^+\mu^+\mu^-$ branching fractions at low and high $q^2$, the ratio $R_\pi$, the direct $CP$ asymmetry, and the angular observables of $B_s\to\bar K^{*0}\mu^+\mu^-$.
In particular, the ratio $\B_\pi/\B_K$ of the $B\to\pi\mu^+\mu^-$ and
$B\to K\mu^+\mu^-$ branching fractions is insensitive to the residual
charm-loop contribution, but rises by up to $25\%$ in the Plan~B $Z^\prime$ Model.
With a more precise ratio of the $B\to\pi$ and $B\to K$ form factors, for example from lattice QCD, this ratio becomes a direct test of the charm-loop explanation itself.
The LFU ratios provide a complementary and particularly clean test.
A residual charm-loop contribution cannot change them, whereas the $Z^\prime$ lowers $R_K$ and $R_{K^{*0}}$ at low $q^2$ by $7\%$ and $5\%$, respectively.
With the LHCb Upgrade~II sensitivity, $R_K$ alone separates the two explanations by approximately $6\sigma$, and the FCC-ee will add a similar sensitivity by including the electron modes and $R_{K^{*0}}$.

To support future analyses, we make our modified versions of \texttt{flavio} and \texttt{smelli}, with the updated $b\to s\ell^+\ell^-$ and $b\to d\ell^+\ell^-$ inputs, publicly available, see \refsubsec{dataset}.

In conclusion, combined future measurements of $b\to s$ and $b\to d$ transitions, together with the LFU ratios, may provide a means of determining whether the $b\to s\ell^+\ell^-$ tensions originate from NP or hadronic effects, potentially resolving this long-standing puzzle.

\section*{Acknowledgements}

\sloppy We thank the Cambridge Pheno Working Group, Peter Stangl and Aleks Smolkovi\v{c} for useful discussions
and advice.
This work has been partially supported by STFC consolidated grants
ST/X000664/1 and UKRI4224.
N.G. has been funded by the Deutsche Forschungsgemeinschaft (DFG, German Research Foundation) -- Emmy Noether Grant No. 558599025.
E.H. is supported by the Swiss National Science Foundation.

\appendix

\newcounter{APP}
\renewcommand{\theAPP}{\Alph{APP}}
\setcounter{APP}{0}
\renewcommand{\theequation}{\theAPP.\arabic{equation}}
\renewcommand{\theHequation}{\theAPP.\arabic{equation}}
\renewcommand{\thesubsection}{\theAPP.\arabic{subsection}}

\bibliographystyle{JHEP}
\bibliography{references}

@article{Albrecht:2024oyn,
    author = "Albrecht, Johannes and Bernlochner, Florian and Lenz, Alexander and Rusov, Aleksey",
    title = "{Lifetimes of b-hadrons and mixing of neutral B-mesons: theoretical and experimental status}",
    eprint = "2402.04224",
    archivePrefix = "arXiv",
    primaryClass = "hep-ph",
    reportNumber = "SI-HEP-2024-04",
    doi = "10.1140/epjs/s11734-024-01124-3",
    journal = "Eur. Phys. J. ST",
    volume = "233",
    number = "2",
    pages = "359--390",
    year = "2024"
}

@article{LHCb:2021zwz,
    author = "Aaij, Roel and others",
    collaboration = "LHCb",
    title = "{Branching Fraction Measurements of the Rare $B_s^0 \rightarrow \phi \mu^+ \mu^-$ and $B_s^0 \rightarrow f_2^\prime(1525) \mu^+ \mu^-$ Decays}",
    eprint = "2105.14007",
    archivePrefix = "arXiv",
    primaryClass = "hep-ex",
    reportNumber = "LHCb-PAPER-2021-014, CERN-EP-2021-092",
    doi = "10.1103/PhysRevLett.127.151801",
    journal = "Phys. Rev. Lett.",
    volume = "127",
    number = "15",
    pages = "151801",
    year = "2021"
}

@article{CDF:2012qwd,
    collaboration = "CDF",
    title = "{Precise Measurements of Exclusive $b \rightarrow s \mu^+ \mu^-$ Decay Amplitudes Using the Full CDF Data Set}",
    reportNumber = "CDF-NOTE-10894",
    month = "6",
    year = "2012"
}

@article{Parrott:2022zte,
    author = "Parrott, W. G. and Bouchard, C. and Davies, C. T. H.",
    collaboration = "HPQCD",
    title = "{Standard Model predictions for $B \rightarrow K \ell^+ \ell^-$, $B \rightarrow K \ell_1^- \ell_2^+$ and $B \rightarrow K \nu \bar{\nu}$ using form factors from $N_f = 2 + 1 + 1$ lattice QCD}",
    eprint = "2207.13371",
    archivePrefix = "arXiv",
    primaryClass = "hep-ph",
    doi = "10.1103/PhysRevD.107.014511",
    journal = "Phys. Rev. D",
    volume = "107",
    number = "1",
    pages = "014511",
    year = "2023",
    note = "[Erratum: Phys.Rev.D 107, 119903 (2023)]"
}

@article{CMS:2015bcy,
    author = "Khachatryan, Vardan and others",
    collaboration = "CMS",
    title = "{Angular analysis of the decay $B^0 \to K^{*0} \mu^+ \mu^-$ from pp collisions at $\sqrt{s} = 8$ TeV}",
    eprint = "1507.08126",
    archivePrefix = "arXiv",
    primaryClass = "hep-ex",
    reportNumber = "CMS-BPH-13-010, CERN-PH-EP-2015-178",
    doi = "10.1016/j.physletb.2015.12.020",
    journal = "Phys. Lett. B",
    volume = "753",
    pages = "424--448",
    year = "2016"
}

@article{CMS:2017rzx,
    author = "Sirunyan, Albert M and others",
    collaboration = "CMS",
    title = "{Measurement of angular parameters from the decay $\mathrm{B}^0 \to \mathrm{K}^{*0} \mu^+ \mu^-$ in proton-proton collisions at $\sqrt{s} = 8$ TeV}",
    eprint = "1710.02846",
    archivePrefix = "arXiv",
    primaryClass = "hep-ex",
    reportNumber = "CMS-BPH-15-008, CERN-EP-2017-240",
    doi = "10.1016/j.physletb.2018.04.030",
    journal = "Phys. Lett. B",
    volume = "781",
    pages = "517--541",
    year = "2018"
}

@article{LHCb:2015svh,
    author = "Aaij, Roel and others",
    collaboration = "LHCb",
    title = "{Angular analysis of the $B^{0} \to K^{*0} \mu^{+} \mu^{-}$ decay using 3 fb$^{-1}$ of integrated luminosity}",
    eprint = "1512.04442",
    archivePrefix = "arXiv",
    primaryClass = "hep-ex",
    reportNumber = "CERN-PH-EP-2015-314, LHCB-PAPER-2015-051",
    doi = "10.1007/JHEP02(2016)104",
    journal = "JHEP",
    volume = "02",
    pages = "104",
    year = "2016"
}

@article{LHCb:2013ghj,
    author = "Aaij, R and others",
    collaboration = "LHCb",
    title = "{Measurement of Form-Factor-Independent Observables in the Decay $B^{0} \to K^{*0} \mu^+ \mu^-$}",
    eprint = "1308.1707",
    archivePrefix = "arXiv",
    primaryClass = "hep-ex",
    reportNumber = "LHCB-PAPER-2013-037, CERN-PH-EP-2013-146",
    doi = "10.1103/PhysRevLett.111.191801",
    journal = "Phys. Rev. Lett.",
    volume = "111",
    pages = "191801",
    year = "2013"
}

@article{Allanach:2023uxz,
  author = {Allanach, Ben and Mullin, Anna},
  title = {{Plan B: new $Z^\prime$ models for $b \rightarrow s \ell^+ \ell^-$ anomalies}},
  eprint = {2306.08669},
  archiveprefix = {arXiv},
  primaryclass = {hep-ph},
  doi = {10.1007/JHEP09(2023)173},
  journal = {JHEP},
  volume = {09},
  pages = {173},
  year = {2023}
}

@article{ParticleDataGroup:2024cfk,
    author = "Navas, S. and others",
    collaboration = "Particle Data Group",
    title = "{Review of particle physics}",
    doi = "10.1103/PhysRevD.110.030001",
    journal = "Phys. Rev. D",
    volume = "110",
    number = "3",
    pages = "030001",
    year = "2024"
}

@article{Isidori:2025dkp,
    author = "Isidori, Gino and Polonsky, Zachary and Tinari, Arianna",
    title = "{Charm rescattering in $B^0 \rightarrow K^0 \bar{\ell} \ell$: an improved analysis}",
    eprint = "2507.17824",
    archivePrefix = "arXiv",
    primaryClass = "hep-ph",
    doi = "10.1140/epjc/s10052-025-14973-6",
    journal = "Eur. Phys. J. C",
    volume = "85",
    number = "10",
    pages = "1221",
    year = "2025"
}

@article{Mutke:2024tww,
    author = "Mutke, Simon and Hoferichter, Martin and Kubis, Bastian",
    title = "{Anomalous thresholds in $B \rightarrow (P, V) \gamma^*$ form factors}",
    eprint = "2406.14608",
    archivePrefix = "arXiv",
    primaryClass = "hep-ph",
    doi = "10.1007/JHEP07(2024)276",
    journal = "JHEP",
    volume = "07",
    pages = "276",
    year = "2024"
}

@article{Ciuchini:2022wbq,
    author = "Ciuchini, Marco and Fedele, Marco and Franco, Enrico and Paul, Ayan and Silvestrini, Luca and Valli, Mauro",
    title = "{Constraints on lepton universality violation from rare B decays}",
    eprint = "2212.10516",
    archivePrefix = "arXiv",
    primaryClass = "hep-ph",
    reportNumber = "P3H-22-127, TTP22-073, YITP-SB-22-42",
    doi = "10.1103/PhysRevD.107.055036",
    journal = "Phys. Rev. D",
    volume = "107",
    number = "5",
    pages = "055036",
    year = "2023"
}

@article{Allanach:2024jls,
    author = "Allanach, Ben",
    title = "{LHC di-lepton searches for $Z^\prime$ bosons which explain measurements of $b \rightarrow s \ell^+ \ell^-$ transitions}",
    eprint = "2404.14748",
    archivePrefix = "arXiv",
    primaryClass = "hep-ph",
    doi = "10.1016/j.physletb.2024.139055",
    journal = "Phys. Lett. B",
    volume = "858",
    pages = "139055",
    year = "2024"
}

@article{Allanach:2024ozu,
    author = "Allanach, Ben and Gubernari, Nico",
    title = "{Malaphoric $Z'$ models for $b \rightarrow s \ell^+ \ell^-$ anomalies}",
    eprint = "2409.06804",
    archivePrefix = "arXiv",
    primaryClass = "hep-ph",
    doi = "10.1140/epjc/s10052-025-13908-5",
    journal = "Eur. Phys. J. C",
    volume = "85",
    pages = "190",
    year = "2025"
}

@article{Gubernari:2022hxn,
    author = "Gubernari, Nico and Reboud, M\'eril and van Dyk, Danny and Virto, Javier",
    title = "{Improved theory predictions and global analysis of exclusive $b \to s \mu^+ \mu^-$ processes}",
    eprint = "2206.03797",
    archivePrefix = "arXiv",
    primaryClass = "hep-ph",
    reportNumber = "SI-HEP-2022-12, P3H-22-059, TUM-HEP-1401/22, EOS-2022-02",
    doi = "10.1007/JHEP09(2022)133",
    journal = "JHEP",
    volume = "09",
    pages = "133",
    year = "2022"
}

@article{Chetyrkin:1996vx,
    author = "Chetyrkin, Konstantin G. and Misiak, Mikolaj and Munz, Manfred",
    title = "{Weak radiative B meson decay beyond leading logarithms}",
    eprint = "hep-ph/9612313",
    archivePrefix = "arXiv",
    reportNumber = "ZU-TH-24-96, TUM-HEP-263-96, MPI-PHT-96-123",
    doi = "10.1016/S0370-2693(97)00324-9",
    journal = "Phys. Lett. B",
    volume = "400",
    pages = "206--219",
    year = "1997",
    note = "[Erratum: Phys.Lett.B 425, 414 (1998)]"
}

@article{Altmannshofer:2014rta,
    author = "Altmannshofer, Wolfgang and Straub, David M.",
    title = "{New physics in $b \rightarrow s$ transitions after LHC run 1}",
    eprint = "1411.3161",
    archivePrefix = "arXiv",
    primaryClass = "hep-ph",
    doi = "10.1140/epjc/s10052-015-3602-7",
    journal = "Eur. Phys. J. C",
    volume = "75",
    number = "8",
    pages = "382",
    year = "2015"
}

@article{Beneke:2001at,
    author = "Beneke, M. and Feldmann, T. and Seidel, D.",
    title = "{Systematic approach to exclusive $B \to V \ell^+ \ell^-$, $V \gamma$ decays}",
    eprint = "hep-ph/0106067",
    archivePrefix = "arXiv",
    reportNumber = "PITHA-01-05",
    doi = "10.1016/S0550-3213(01)00366-2",
    journal = "Nucl. Phys. B",
    volume = "612",
    pages = "25--58",
    year = "2001"
}

@article{Khodjamirian:2010vf,
    author = "Khodjamirian, A. and Mannel, Th. and Pivovarov, A. A. and Wang, Y. -M.",
    title = "{Charm-loop effect in $B \to K^{(*)} \ell^+ \ell^-$ and $B \to K^* \gamma$}",
    eprint = "1006.4945",
    archivePrefix = "arXiv",
    primaryClass = "hep-ph",
    reportNumber = "SI-HEP-2010-08",
    doi = "10.1007/JHEP09(2010)089",
    journal = "JHEP",
    volume = "09",
    pages = "089",
    year = "2010"
}

@article{Khodjamirian:2012rm,
    author = "Khodjamirian, A. and Mannel, Th. and Wang, Y. M.",
    title = "{$B \to K \ell^+ \ell^-$ decay at large hadronic recoil}",
    eprint = "1211.0234",
    archivePrefix = "arXiv",
    primaryClass = "hep-ph",
    reportNumber = "SI-HEP-2012-10",
    doi = "10.1007/JHEP02(2013)010",
    journal = "JHEP",
    volume = "02",
    pages = "010",
    year = "2013"
}

@article{Hurth:2025neo,
    author = "Hurth, T. and Khodjamirian, A. and Mahmoudi, F. and Mishra, D. and Monceaux, Y. and Neshatpour, S.",
    title = "{Nonlocal form factor of chromomagnetic penguin in $B \to K \ell^+ \ell^-$ from QCD light-cone sum rules}",
    eprint = "2512.10868",
    archivePrefix = "arXiv",
    primaryClass = "hep-ph",
    reportNumber = "CERN-TH-2025-253, MITP-25-076, SI-HEP-2025-28, P3H-25-109",
    doi = "10.1007/JHEP06(2026)120",
    journal = "JHEP",
    volume = "06",
    pages = "120",
    year = "2026"
}

@article{Straub:2018kue,
    author = "Straub, David M.",
    title = "{flavio: a Python package for flavour and precision phenomenology in the Standard Model and beyond}",
    eprint = "1810.08132",
    archivePrefix = "arXiv",
    primaryClass = "hep-ph",
    month = "10",
    year = "2018"
}

@article{LHCb:2025mqb,
    author = "Aaij, Roel and others",
    collaboration = "LHCb",
    title = "{Comprehensive Analysis of the $B^0 \rightarrow K^{*0} \mu^+ \mu^-$ Decay}",
    eprint = "2512.18053",
    archivePrefix = "arXiv",
    primaryClass = "hep-ex",
    reportNumber = "LHCb-PAPER-2025-041, CERN-EP-2025-278",
    doi = "10.1103/24g9-yn9d",
    journal = "Phys. Rev. Lett.",
    volume = "137",
    number = "2",
    pages = "021802",
    year = "2026"
}

@article{LHCb:2025rfy,
    author = "Aaij, Roel and others",
    collaboration = "LHCb",
    title = "{Angular analysis of the decay $B_s^0 \rightarrow \phi e^+ e^-$}",
    eprint = "2504.06346",
    archivePrefix = "arXiv",
    primaryClass = "hep-ex",
    reportNumber = "LHCb-PAPER-2025-006, CERN-EP-2025-064",
    doi = "10.1007/JHEP07(2025)069",
    journal = "JHEP",
    volume = "07",
    pages = "069",
    year = "2025"
}

@article{LHCb:2026hjr,
    author = "Aaij, Roel and others",
    collaboration = "LHCb",
    title = "{Test of Lepton Flavor Universality with $B^0 \to K^{*0} \ell^+ \ell^-$ Decays at Large Dilepton Invariant Mass}",
    eprint = "2604.08631",
    archivePrefix = "arXiv",
    primaryClass = "hep-ex",
    reportNumber = "LHCb-PAPER-2025-066, CERN-EP-2026-064",
    doi = "10.1103/vzv9-hcks",
    journal = "Phys. Rev. Lett.",
    volume = "137",
    number = "5",
    pages = "051803",
    year = "2026"
}

@article{LHCb:2026dfm,
    author = "Aaij, Roel and others",
    collaboration = "LHCb",
    title = "{First evidence of the decay $B^+ \to \pi^+ e^+ e^-$}",
    eprint = "2604.26784",
    archivePrefix = "arXiv",
    primaryClass = "hep-ex",
    reportNumber = "CERN-EP-2026-055, LHCb-PAPER-2025-050",
    doi = "10.1103/97c9-jl1m",
    journal = "Phys. Rev. Lett.",
    volume = "137",
    number = "7",
    pages = "071804",
    year = "2026"
}

@article{LHCb:2026xvw,
    author = "Charpentier, Ph. and others",
    collaboration = "LHCb",
    title = "{Angular analysis of the $B^+ \to \pi^+ \mu^+ \mu^-$ decay}",
    eprint = "2604.21987",
    archivePrefix = "arXiv",
    primaryClass = "hep-ex",
    reportNumber = "CERN-EP-2026-105, LHCb-PAPER-2026-015",
    doi = "10.1007/JHEP08(2026)004",
    journal = "JHEP",
    volume = "08",
    pages = "004",
    year = "2026"
}

@article{LHCb:2026huw,
    author = "Aaij, Roel and others",
    collaboration = "LHCb",
    title = "{Differential measurement of the branching fraction and $C\!P$ asymmetry of the decay $B^\pm \to \pi^\pm \mu^+ \mu^-$}",
    eprint = "2606.23646",
    archivePrefix = "arXiv",
    primaryClass = "hep-ex",
    reportNumber = "LHCb-PAPER-2026-016, CERN-EP-2026-163, CERN-EP-2026-163, LHCb-PAPER-2026-016",
    month = "6",
    year = "2026"
}

@article{Bordone:2024hui,
    author = {Bordone, Marzia and Isidori, Gino and M{\"a}chler, Sandro and Tinari, Arianna},
    title = "{Short- vs. long-distance physics in $B\rightarrow K^{(*)} \ell ^+\ell ^-$: a data-driven analysis}",
    eprint = "2401.18007",
    archivePrefix = "arXiv",
    primaryClass = "hep-ph",
    reportNumber = "CERN-TH-2024-017",
    doi = "10.1140/epjc/s10052-024-12869-5",
    journal = "Eur. Phys. J. C",
    volume = "84",
    number = "5",
    pages = "547",
    year = "2024"
}

@article{CMS:2024syx,
    author = "Hayrapetyan, Aram and others",
    collaboration = "CMS",
    title = "{Test of lepton flavor universality in B$^{\pm}$$\to$ K$^{\pm}\mu^+\mu^-$ and B$^{\pm}$$\to$ K$^{\pm}$e$^+$e$^-$ decays in proton-proton collisions at $\sqrt{s}$ = 13 TeV}",
    eprint = "2401.07090",
    archivePrefix = "arXiv",
    primaryClass = "hep-ex",
    reportNumber = "CMS-BPH-22-005, CERN-EP-2023-297",
    doi = "10.1088/1361-6633/ad4e65",
    journal = "Rept. Prog. Phys.",
    volume = "87",
    number = "7",
    pages = "077802",
    year = "2024"
}

@article{LHCb:2025pxz,
    author = "Aaij, R. and others",
    collaboration = "LHCb",
    title = "{Angular analysis of $B^0\to K^{*0}e^+e^-$ decays}",
    eprint = "2502.10291",
    archivePrefix = "arXiv",
    primaryClass = "hep-ex",
    reportNumber = "LHCb-PAPER-2024-022, CERN-EP-2025-001",
    doi = "10.1007/JHEP06(2025)140",
    journal = "JHEP",
    volume = "06",
    pages = "140",
    year = "2025"
}

@article{BELLE:2019xld,
    author = "Choudhury, S. and others",
    collaboration = "BELLE",
    title = "{Test of lepton flavor universality and search for lepton flavor violation in $B \rightarrow K\ell \ell$ decays}",
    eprint = "1908.01848",
    archivePrefix = "arXiv",
    primaryClass = "hep-ex",
    reportNumber = "BELLE-CONF-1904, Belle Preprint 2020-11, KEK Preprint 2020-12",
    doi = "10.1007/JHEP03(2021)105",
    journal = "JHEP",
    volume = "03",
    pages = "105",
    year = "2021"
}

@article{Belle:2019oag,
    author = "Abdesselam, A. and others",
    collaboration = "Belle",
    title = "{Test of Lepton-Flavor Universality in ${B\to K^\ast\ell^+\ell^-}$ Decays at Belle}",
    eprint = "1904.02440",
    archivePrefix = "arXiv",
    primaryClass = "hep-ex",
    reportNumber = "BELLE-CONF-1901, Belle Preprint 2020-14, KEK Preprint 2020-16",
    doi = "10.1103/PhysRevLett.126.161801",
    journal = "Phys. Rev. Lett.",
    volume = "126",
    number = "16",
    pages = "161801",
    year = "2021"
}

@article{LHCb:2025ilq,
    author = "Aaij, Roel and others",
    collaboration = "LHCb",
    title = "{Measurement of the branching fraction ratio R$_{K}$ at large dilepton invariant mass}",
    eprint = "2505.03483",
    archivePrefix = "arXiv",
    primaryClass = "hep-ex",
    reportNumber = "LHCb-PAPER-2024-056, CERN-EP-2025-069",
    doi = "10.1007/JHEP07(2025)198",
    journal = "JHEP",
    volume = "07",
    pages = "198",
    year = "2025"
}

@article{ATLAS:2018gqc,
    author = "Aaboud, Morad and others",
    collaboration = "ATLAS",
    title = "{Angular analysis of $B^0_d \rightarrow K^{*}\mu^+\mu^-$ decays in $pp$ collisions at $\sqrt{s}= 8$ TeV with the ATLAS detector}",
    eprint = "1805.04000",
    archivePrefix = "arXiv",
    primaryClass = "hep-ex",
    reportNumber = "CERN-EP-2017-161",
    doi = "10.1007/JHEP10(2018)047",
    journal = "JHEP",
    volume = "10",
    pages = "047",
    year = "2018"
}

@article{CMS:2024atz,
    author = "Hayrapetyan, Aram and others",
    collaboration = "CMS",
    title = "{Angular analysis of the $B^0\to K^*(892)^0\mu^+\mu^-$ decay in proton-proton collisions at $\sqrt{s}$ = 13 TeV}",
    eprint = "2411.11820",
    archivePrefix = "arXiv",
    primaryClass = "hep-ex",
    reportNumber = "CMS-BPH-21-002, CERN-EP-2024-268",
    doi = "10.1016/j.physletb.2025.139406",
    journal = "Phys. Lett. B",
    volume = "864",
    pages = "139406",
    year = "2025"
}

@article{LHCb:2014cxe,
    author = "Aaij, R. and others",
    collaboration = "LHCb",
    title = "{Differential branching fractions and isospin asymmetries of $B \to K^{(*)} \mu^+ \mu^-$ decays}",
    eprint = "1403.8044",
    archivePrefix = "arXiv",
    primaryClass = "hep-ex",
    reportNumber = "LHCB-PAPER-2014-006, CERN-PH-EP-2014-055",
    doi = "10.1007/JHEP06(2014)133",
    journal = "JHEP",
    volume = "06",
    pages = "133",
    year = "2014"
}

@article{LHCb:2020gog,
    author = "Aaij, Roel and others",
    collaboration = "LHCb",
    title = "{Angular Analysis of the $B^{+}\rightarrow K^{\ast+}\mu^{+}\mu^{-}$ Decay}",
    eprint = "2012.13241",
    archivePrefix = "arXiv",
    primaryClass = "hep-ex",
    reportNumber = "LHCb-PAPER-2020-041, CERN-EP-2020-239",
    doi = "10.1103/PhysRevLett.126.161802",
    journal = "Phys. Rev. Lett.",
    volume = "126",
    number = "16",
    pages = "161802",
    year = "2021"
}

@article{LHCb:2021xxq,
    author = "Aaij, Roel and others",
    collaboration = "LHCb",
    title = "{Angular analysis of the rare decay $B_s^0\to\phi\mu^+\mu^-$}",
    eprint = "2107.13428",
    archivePrefix = "arXiv",
    primaryClass = "hep-ex",
    reportNumber = "LHCb-PAPER-2021-022, CERN-EP-2021-138",
    doi = "10.1007/JHEP11(2021)043",
    journal = "JHEP",
    volume = "11",
    pages = "043",
    year = "2021"
}

@article{Belle:2016fev,
    author = "Wehle, S. and others",
    collaboration = "Belle",
    title = "{Lepton-Flavor-Dependent Angular Analysis of $B\to K^\ast \ell^+\ell^-$}",
    eprint = "1612.05014",
    archivePrefix = "arXiv",
    primaryClass = "hep-ex",
    reportNumber = "BELLE-PREPRINT-2016-15, KEK-PREPRINT-2016-54",
    doi = "10.1103/PhysRevLett.118.111801",
    journal = "Phys. Rev. Lett.",
    volume = "118",
    number = "11",
    pages = "111801",
    year = "2017"
}

@article{LHCb:2022vje,
    author = "Aaij, R. and others",
    collaboration = "LHCb",
    title = "{Measurement of lepton universality parameters in $B^+\to K^+\ell^+\ell^-$ and $B^0\to K^{*0}\ell^+\ell^-$ decays}",
    eprint = "2212.09153",
    archivePrefix = "arXiv",
    primaryClass = "hep-ex",
    reportNumber = "LHCb-PAPER-2022-045, CERN-EP-2022-278",
    doi = "10.1103/PhysRevD.108.032002",
    journal = "Phys. Rev. D",
    volume = "108",
    number = "3",
    pages = "032002",
    year = "2023"
}

@article{LHCb:2022qnv,
    author = "Aaij, R. and others",
    collaboration = "LHCb",
    title = "{Test of lepton universality in $b \rightarrow s \ell^+ \ell^-$ decays}",
    eprint = "2212.09152",
    archivePrefix = "arXiv",
    primaryClass = "hep-ex",
    reportNumber = "LHCb-PAPER-2022-046, CERN-EP-2022-277",
    doi = "10.1103/PhysRevLett.131.051803",
    journal = "Phys. Rev. Lett.",
    volume = "131",
    number = "5",
    pages = "051803",
    year = "2023"
}

@article{LHCb:2021lvy,
    author = "Aaij, Roel and others",
    collaboration = "LHCb",
    title = "{Tests of lepton universality using $B^0\to K^0_S \ell^+ \ell^-$ and $B^+\to K^{*+} \ell^+ \ell^-$ decays}",
    eprint = "2110.09501",
    archivePrefix = "arXiv",
    primaryClass = "hep-ex",
    reportNumber = "LHCb-PAPER-2021-038, CERN-EP-2021-208",
    doi = "10.1103/PhysRevLett.128.191802",
    journal = "Phys. Rev. Lett.",
    volume = "128",
    number = "19",
    pages = "191802",
    year = "2022"
}

@article{LHCb:2024rto,
    author = "Aaij, Roel and others",
    collaboration = "LHCb",
    title = "{Test of Lepton Flavor Universality with $B_s^0\to\phi\ell^+\ell^-$ Decays}",
    eprint = "2410.13748",
    archivePrefix = "arXiv",
    primaryClass = "hep-ex",
    reportNumber = "LHCb-PAPER-2024-032, CERN-EP-2024-255",
    doi = "10.1103/PhysRevLett.134.121803",
    journal = "Phys. Rev. Lett.",
    volume = "134",
    number = "12",
    pages = "121803",
    year = "2025"
}

@article{LHCb:2020lmf,
    author = "Aaij, Roel and others",
    collaboration = "LHCb",
    title = "{Measurement of $CP$-Averaged Observables in the $B^{0}\rightarrow K^{*0}\mu^{+}\mu^{-}$ Decay}",
    eprint = "2003.04831",
    archivePrefix = "arXiv",
    primaryClass = "hep-ex",
    reportNumber = "LHCb-PAPER-2020-002, CERN-EP-2020-027",
    doi = "10.1103/PhysRevLett.125.011802",
    journal = "Phys. Rev. Lett.",
    volume = "125",
    number = "1",
    pages = "011802",
    year = "2020"
}

@article{LHCb:2016ykl,
    author = "Aaij, Roel and others",
    collaboration = "LHCb",
    title = "{Measurements of the S-wave fraction in $B^{0}\rightarrow K^{+}\pi^{-}\mu^{+}\mu^{-}$ decays and the $B^{0}\rightarrow K^{\ast}(892)^{0}\mu^{+}\mu^{-}$ differential branching fraction}",
    eprint = "1606.04731",
    archivePrefix = "arXiv",
    primaryClass = "hep-ex",
    reportNumber = "CERN-EP-2016-141, LHCB-PAPER-2016-012",
    doi = "10.1007/JHEP11(2016)047",
    journal = "JHEP",
    volume = "11",
    pages = "047",
    year = "2016",
    note = "[Erratum: JHEP 04, 142 (2017)]"
}

@article{Aebischer:2018iyb,
    author = "Aebischer, Jason and Kumar, Jacky and Stangl, Peter and Straub, David M.",
    title = "{A Global Likelihood for Precision Constraints and Flavour Anomalies}",
    eprint = "1810.07698",
    archivePrefix = "arXiv",
    primaryClass = "hep-ph",
    doi = "10.1140/epjc/s10052-019-6977-z",
    journal = "Eur. Phys. J. C",
    volume = "79",
    number = "6",
    pages = "509",
    year = "2019"
}

@article{LHCb:2018rym,
    author = "Aaij, Roel and others",
    collaboration = "LHCb",
    title = "{Evidence for the decay $ {B}_S^0\to {\overline{K}}^{\ast 0}{\mu}^{+}{\mu}^{-} $}",
    eprint = "1804.07167",
    archivePrefix = "arXiv",
    primaryClass = "hep-ex",
    reportNumber = "LHCb-PAPER-2018-004, CERN-EP-2018-059, LHCB-PAPER-2018-004",
    doi = "10.1007/JHEP07(2018)020",
    journal = "JHEP",
    volume = "07",
    pages = "020",
    year = "2018"
}

@article{Belle:2008tjs,
    author = "Wei, J. -T. and others",
    collaboration = "Belle",
    title = "{Search for $B\to\pi\ell^+\ell^-$ Decays at Belle}",
    eprint = "0804.3656",
    archivePrefix = "arXiv",
    primaryClass = "hep-ex",
    reportNumber = "BELLE-2008-10, KEK-2008-4",
    doi = "10.1103/PhysRevD.78.011101",
    journal = "Phys. Rev. D",
    volume = "78",
    pages = "011101",
    year = "2008"
}

@article{LHCb:2013ywr,
    author = "Aaij, R and others",
    collaboration = "LHCb",
    title = "{Observation of a resonance in $B^+ \to K^+ \mu^+\mu^-$ decays at low recoil}",
    eprint = "1307.7595",
    archivePrefix = "arXiv",
    primaryClass = "hep-ex",
    reportNumber = "LHCB-PAPER-2013-039, CERN-PH-EP-2013-137",
    doi = "10.1103/PhysRevLett.111.112003",
    journal = "Phys. Rev. Lett.",
    volume = "111",
    number = "11",
    pages = "112003",
    year = "2013"
}

@article{Bordone:2026wov,
    author = "Bordone, Marzia and Isidori, Gino and Tinari, Arianna",
    title = "{Disentangling short- vs. long-distance dynamics in $B\to K^{*}\mu^+\mu^-$}",
    eprint = "2607.09458",
    archivePrefix = "arXiv",
    primaryClass = "hep-ph",
    month = "7",
    year = "2026"
}

@article{Altmannshofer:2026cwk,
    author = "Altmannshofer, Wolfgang and Christensen, Samuel G. and Stangl, Peter",
    title = "{Large Hadronic Effects in $B \to K^* \mu\mu$?}",
    eprint = "2603.27753",
    archivePrefix = "arXiv",
    primaryClass = "hep-ph",
    reportNumber = "MITP-26-013",
    month = "3",
    year = "2026"
}

@article{Grzadkowski:2010es,
    author = "Grzadkowski, B. and Iskrzynski, M. and Misiak, M. and Rosiek, J.",
    title = "{Dimension-Six Terms in the Standard Model Lagrangian}",
    eprint = "1008.4884",
    archivePrefix = "arXiv",
    primaryClass = "hep-ph",
    doi = "10.1007/JHEP10(2010)085",
    journal = "JHEP",
    volume = "10",
    pages = "085",
    year = "2010"
}

@article{Aebischer:2017ugx,
    author = "Aebischer, Jason and others",
    title = "{WCxf: an exchange format for Wilson coefficients beyond the Standard Model}",
    eprint = "1712.05298",
    archivePrefix = "arXiv",
    primaryClass = "hep-ph",
    doi = "10.1016/j.cpc.2018.05.022",
    journal = "Comput. Phys. Commun.",
    volume = "232",
    pages = "71--83",
    year = "2018"
}

@article{Aebischer:2018bkb,
    author = "Aebischer, Jason and Kumar, Jacky and Straub, David M.",
    title = "{Wilson: a Python package for the running and matching of Wilson coefficients above and below the electroweak scale}",
    eprint = "1804.05033",
    archivePrefix = "arXiv",
    primaryClass = "hep-ph",
    doi = "10.1140/epjc/s10052-018-6492-7",
    journal = "Eur. Phys. J. C",
    volume = "78",
    number = "12",
    pages = "1026",
    year = "2018"
}

@article{Jenkins:2013zja,
    author = "Jenkins, Elizabeth E. and Manohar, Aneesh V. and Trott, Michael",
    title = "{Renormalization Group Evolution of the Standard Model Dimension Six Operators I: Formalism and lambda Dependence}",
    eprint = "1308.2627",
    archivePrefix = "arXiv",
    primaryClass = "hep-ph",
    doi = "10.1007/JHEP10(2013)087",
    journal = "JHEP",
    volume = "10",
    pages = "087",
    year = "2013"
}

@article{Jenkins:2013wua,
    author = "Jenkins, Elizabeth E. and Manohar, Aneesh V. and Trott, Michael",
    title = "{Renormalization Group Evolution of the Standard Model Dimension Six Operators II: Yukawa Dependence}",
    eprint = "1310.4838",
    archivePrefix = "arXiv",
    primaryClass = "hep-ph",
    reportNumber = "CERN-PH-TH/2015-247",
    doi = "10.1007/JHEP01(2014)035",
    journal = "JHEP",
    volume = "01",
    pages = "035",
    year = "2014"
}

@article{Alonso:2013hga,
    author = "Alonso, Rodrigo and Jenkins, Elizabeth E. and Manohar, Aneesh V. and Trott, Michael",
    title = "{Renormalization Group Evolution of the Standard Model Dimension Six Operators III: Gauge Coupling Dependence and Phenomenology}",
    eprint = "1312.2014",
    archivePrefix = "arXiv",
    primaryClass = "hep-ph",
    reportNumber = "CERN-PH-TH-2013-305, CERN-PH-TH/2013-305",
    doi = "10.1007/JHEP04(2014)159",
    journal = "JHEP",
    volume = "04",
    pages = "159",
    year = "2014"
}

@article{Jenkins:2017jig,
    author = "Jenkins, Elizabeth E. and Manohar, Aneesh V. and Stoffer, Peter",
    title = "{Low-Energy Effective Field Theory below the Electroweak Scale: Operators and Matching}",
    eprint = "1709.04486",
    archivePrefix = "arXiv",
    primaryClass = "hep-ph",
    doi = "10.1007/JHEP03(2018)016",
    journal = "JHEP",
    volume = "03",
    pages = "016",
    year = "2018"
}

@article{Aebischer:2015fzz,
    author = "Aebischer, Jason and Crivellin, Andreas and Fael, Matteo and Greub, Christoph",
    title = "{Matching of gauge invariant dimension-six operators for $b\to s$ and $b\to c$ transitions}",
    eprint = "1512.02830",
    archivePrefix = "arXiv",
    primaryClass = "hep-ph",
    doi = "10.1007/JHEP05(2016)037",
    journal = "JHEP",
    volume = "05",
    pages = "037",
    year = "2016"
}

@article{Inami:1980fz,
    author = "Inami, T. and Lim, C. S.",
    title = "{Effects of Superheavy Quarks and Leptons in Low-Energy Weak Processes $K_L \to \mu \bar\mu$, $K^+ \to \pi^+ \nu \bar\nu$ and $K^0 \leftrightarrow \bar K^0$}",
    doi = "10.1143/PTP.65.297",
    journal = "Prog. Theor. Phys.",
    volume = "65",
    pages = "297",
    year = "1981",
    note = "[Erratum: Prog.Theor.Phys. 65, 1772 (1981)]"
}

@article{Buchalla:1995vs,
    author = "Buchalla, Gerhard and Buras, Andrzej J. and Lautenbacher, Markus E.",
    title = "{Weak decays beyond leading logarithms}",
    eprint = "hep-ph/9512380",
    archivePrefix = "arXiv",
    doi = "10.1103/RevModPhys.68.1125",
    journal = "Rev. Mod. Phys.",
    volume = "68",
    pages = "1125--1144",
    year = "1996"
}

@article{Altmannshofer:2008dz,
    author = "Altmannshofer, Wolfgang and Ball, Patricia and Bharucha, Aoife and Buras, Andrzej J. and Straub, David M. and Wick, Michael",
    title = "{Symmetries and Asymmetries of $B \to K^{*} \mu^{+} \mu^{-}$ Decays in the Standard Model and Beyond}",
    eprint = "0811.1214",
    archivePrefix = "arXiv",
    primaryClass = "hep-ph",
    reportNumber = "IPPP-08-58, DCPT-08-116, TUM-HEP-696-08",
    doi = "10.1088/1126-6708/2009/01/019",
    journal = "JHEP",
    volume = "01",
    pages = "019",
    year = "2009"
}

@article{Gauld:2013qba,
    author = "Gauld, Rhorry and Goertz, Florian and Haisch, Ulrich",
    title = "{On minimal $Z'$ explanations of the $B\to K^*\mu^+\mu^-$ anomaly}",
    eprint = "1308.1959",
    archivePrefix = "arXiv",
    primaryClass = "hep-ph",
    doi = "10.1103/PhysRevD.89.015005",
    journal = "Phys. Rev. D",
    volume = "89",
    pages = "015005",
    year = "2014"
}

@article{Buras:2013qja,
    author = "Buras, Andrzej J. and Girrbach, Jennifer",
    title = "{Left-handed $Z'$ and $Z$ FCNC quark couplings facing new $b \to s \mu^+ \mu^-$ data}",
    eprint = "1309.2466",
    archivePrefix = "arXiv",
    primaryClass = "hep-ph",
    reportNumber = "FLAVOUR(267104)-ERC-50",
    doi = "10.1007/JHEP12(2013)009",
    journal = "JHEP",
    volume = "12",
    pages = "009",
    year = "2013"
}

@article{Altmannshofer:2014cfa,
    author = "Altmannshofer, Wolfgang and Gori, Stefania and Pospelov, Maxim and Yavin, Itay",
    title = "{Quark flavor transitions in $L_\mu-L_\tau$ models}",
    eprint = "1403.1269",
    archivePrefix = "arXiv",
    primaryClass = "hep-ph",
    doi = "10.1103/PhysRevD.89.095033",
    journal = "Phys. Rev. D",
    volume = "89",
    pages = "095033",
    year = "2014"
}

@article{Crivellin:2015mga,
    author = "Crivellin, Andreas and D'Ambrosio, Giancarlo and Heeck, Julian",
    title = "{Explaining $h\to\mu^\pm\tau^\mp$, $B\to K^* \mu^+\mu^-$ and $B\to K \mu^+\mu^-/B\to K e^+e^-$ in a two-Higgs-doublet model with gauged $L_\mu-L_\tau$}",
    eprint = "1501.00993",
    archivePrefix = "arXiv",
    primaryClass = "hep-ph",
    reportNumber = "CERN-PH-TH-2015-001, ULB-TH-14-26",
    doi = "10.1103/PhysRevLett.114.151801",
    journal = "Phys. Rev. Lett.",
    volume = "114",
    pages = "151801",
    year = "2015"
}

@article{Falkowski:2015zwa,
    author = "Falkowski, Adam and Nardecchia, Marco and Ziegler, Robert",
    title = "{Lepton Flavor Non-Universality in B-meson Decays from a U(2) Flavor Model}",
    eprint = "1509.01249",
    archivePrefix = "arXiv",
    primaryClass = "hep-ph",
    doi = "10.1007/JHEP11(2015)173",
    journal = "JHEP",
    volume = "11",
    pages = "173",
    year = "2015"
}

@article{Bonilla:2017lsq,
    author = "Bonilla, Cesar and Modak, Tanmoy and Srivastava, Rahul and Valle, Jose W. F.",
    title = "{$U(1)_{B_3-3L_\mu}$ gauge symmetry as a simple description of $b\to s$ anomalies}",
    eprint = "1705.00915",
    archivePrefix = "arXiv",
    primaryClass = "hep-ph",
    reportNumber = "IFIC/17-XX, IFIC-17-XX",
    doi = "10.1103/PhysRevD.98.095002",
    journal = "Phys. Rev. D",
    volume = "98",
    number = "9",
    pages = "095002",
    year = "2018"
}

@article{Alonso:2017uky,
    author = "Alonso, Rodrigo and Cox, Peter and Han, Chengcheng and Yanagida, Tsutomu T.",
    title = "{Flavoured $B-L$ local symmetry and anomalous rare $B$ decays}",
    eprint = "1705.03858",
    archivePrefix = "arXiv",
    primaryClass = "hep-ph",
    reportNumber = "IPMU17-0075, CERN-TH-2017-106",
    doi = "10.1016/j.physletb.2017.10.027",
    journal = "Phys. Lett. B",
    volume = "774",
    pages = "643--648",
    year = "2017"
}

@article{Allanach:2018lvl,
    author = "Allanach, B. C. and Davighi, Joe",
    title = "{Third family hypercharge model for $ {R}_{K^{\left(\ast \right)}} $ and aspects of the fermion mass problem}",
    eprint = "1809.01158",
    archivePrefix = "arXiv",
    primaryClass = "hep-ph",
    reportNumber = "DAMTP-2018-30",
    doi = "10.1007/JHEP12(2018)075",
    journal = "JHEP",
    volume = "12",
    pages = "075",
    year = "2018"
}

@article{Allanach:2020kss,
    author = "Allanach, B. C.",
    title = "{$U(1)_{B_3-L_2}$ explanation of the neutral current $B${\ensuremath{-}}anomalies}",
    eprint = "2009.02197",
    archivePrefix = "arXiv",
    primaryClass = "hep-ph",
    doi = "10.1140/epjc/s10052-021-08855-w",
    journal = "Eur. Phys. J. C",
    volume = "81",
    number = "1",
    pages = "56",
    year = "2021",
    note = "[Erratum: Eur.Phys.J.C 81, 321 (2021)]"
}

@article{LHCb:2026oio,
    author = "Aaij, Roel and others",
    collaboration = "LHCb",
    title = "{Evidence for the decay $B^0 \to \mu^+ \mu^-$ and improved measurements of the decay $B^0_s \to \mu^+ \mu^-$}",
    eprint = "2611.00230",
    archivePrefix = "arXiv",
    primaryClass = "hep-ex",
    reportNumber = "LHCb-PAPER-2026-053, CERN-EP-2026-287",
    month = "10",
    year = "2026"
}

@article{LHCb:2021awg,
    author = "Aaij, Roel and others",
    collaboration = "LHCb",
    title = "{Measurement of the $B^0_s\to\mu^+\mu^-$ decay properties and search for the $B^0\to\mu^+\mu^-$ and $B^0_s\to\mu^+\mu^-\gamma$ decays}",
    eprint = "2108.09283",
    archivePrefix = "arXiv",
    primaryClass = "hep-ex",
    reportNumber = "CERN-EP-2021-133, LHCb-PAPER-2021-008",
    doi = "10.1103/PhysRevD.105.012010",
    journal = "Phys. Rev. D",
    volume = "105",
    number = "1",
    pages = "012010",
    year = "2022"
}

@article{CMS:2022mgd,
    author = "Tumasyan, Armen and others",
    collaboration = "CMS",
    title = "{Measurement of the B$^0_\mathrm{S}$$\to$$\mu^+\mu^-$ decay properties and search for the B$^0$$\to$$\mu^+\mu^-$ decay in proton-proton collisions at $\sqrt{s}$ = 13 TeV}",
    eprint = "2212.10311",
    archivePrefix = "arXiv",
    primaryClass = "hep-ex",
    reportNumber = "CMS-BPH-21-006, CERN-EP-2022-270",
    doi = "10.1016/j.physletb.2023.137955",
    journal = "Phys. Lett. B",
    volume = "842",
    pages = "137955",
    year = "2023"
}

@article{Greljo:2022jac,
    author = "Greljo, Admir and Salko, Jakub and Smolkovi{\v{c}}, Aleks and Stangl, Peter",
    title = "{Rare b decays meet high-mass Drell-Yan}",
    eprint = "2212.10497",
    archivePrefix = "arXiv",
    primaryClass = "hep-ph",
    reportNumber = "CERN-TH-2023-037",
    doi = "10.1007/JHEP05(2023)087",
    journal = "JHEP",
    volume = "05",
    pages = "087",
    year = "2023"
}

@article{Jager:2012uw,
    author = {J{\"a}ger, S. and Martin Camalich, J.},
    title = "{On $B \to  V \ell \ell$ at small dilepton invariant mass, power corrections, and new physics}",
    eprint = "1212.2263",
    archivePrefix = "arXiv",
    primaryClass = "hep-ph",
    doi = "10.1007/JHEP05(2013)043",
    journal = "JHEP",
    volume = "05",
    pages = "043",
    year = "2013"
}

@article{Lyon:2014hpa,
    author = "Lyon, James and Zwicky, Roman",
    title = "{Resonances gone topsy turvy - the charm of QCD or new physics in $b \to s \ell^+ \ell^-$?}",
    eprint = "1406.0566",
    archivePrefix = "arXiv",
    primaryClass = "hep-ph",
    reportNumber = "EDINBURGH-14-10, CP3-ORIGINS-2014-021, DIAS-2014-21",
    month = "6",
    year = "2014"
}

@article{Jager:2014rwa,
    author = {J{\"a}ger, Sebastian and Martin Camalich, Jorge},
    title = "{Reassessing the discovery potential of the $B \to K^{*} \ell^+\ell^-$ decays in the large-recoil region: SM challenges and BSM opportunities}",
    eprint = "1412.3183",
    archivePrefix = "arXiv",
    primaryClass = "hep-ph",
    doi = "10.1103/PhysRevD.93.014028",
    journal = "Phys. Rev. D",
    volume = "93",
    number = "1",
    pages = "014028",
    year = "2016"
}

@article{Ciuchini:2015qxb,
    author = "Ciuchini, Marco and Fedele, Marco and Franco, Enrico and Mishima, Satoshi and Paul, Ayan and Silvestrini, Luca and Valli, Mauro",
    title = "{$B\to K^* \ell^+ \ell^-$ decays at large recoil in the Standard Model: a theoretical reappraisal}",
    eprint = "1512.07157",
    archivePrefix = "arXiv",
    primaryClass = "hep-ph",
    doi = "10.1007/JHEP06(2016)116",
    journal = "JHEP",
    volume = "06",
    pages = "116",
    year = "2016"
}

@article{Isidori:2024lng,
    author = "Isidori, Gino and Polonsky, Zachary and Tinari, Arianna",
    title = "{Explicit estimate of charm rescattering in $B^0\to K^0\bar{\ell}\ell$}",
    eprint = "2405.17551",
    archivePrefix = "arXiv",
    primaryClass = "hep-ph",
    doi = "10.1103/PhysRevD.111.093007",
    journal = "Phys. Rev. D",
    volume = "111",
    number = "9",
    pages = "093007",
    year = "2025"
}

@article{Gubernari:2020eft,
    author = "Gubernari, Nico and van Dyk, Danny and Virto, Javier",
    title = "{Non-local matrix elements in $B_{(s)}\to \{K^{(*)},\phi\}\ell^+\ell^-$}",
    eprint = "2011.09813",
    archivePrefix = "arXiv",
    primaryClass = "hep-ph",
    reportNumber = "EOS-2020-01, TUM-HEP-1292/20, P3H-20-066, SI-HEP-2020-27",
    doi = "10.1007/JHEP02(2021)088",
    journal = "JHEP",
    volume = "02",
    pages = "088",
    year = "2021"
}

@article{LHCb:2016due,
    author = "Aaij, Roel and others",
    collaboration = "LHCb",
    title = "{Measurement of the phase difference between short- and long-distance amplitudes in the $B^{+}\to K^{+}\mu^{+}\mu^{-}$ decay}",
    eprint = "1612.06764",
    archivePrefix = "arXiv",
    primaryClass = "hep-ex",
    reportNumber = "CERN-EP-2016-301, LHCB-PAPER-2016-045",
    doi = "10.1140/epjc/s10052-017-4703-2",
    journal = "Eur. Phys. J. C",
    volume = "77",
    number = "3",
    pages = "161",
    year = "2017"
}

@article{LHCb:2023gpo,
    author = "Aaij, Roel and others",
    collaboration = "LHCb",
    title = "{Amplitude Analysis of the $B^0\to K^{*0}\mu^+\mu^-$ Decay}",
    eprint = "2312.09115",
    archivePrefix = "arXiv",
    primaryClass = "hep-ex",
    reportNumber = "LHCb-PAPER-2023-033, CERN-EP-2023-273",
    doi = "10.1103/PhysRevLett.132.131801",
    journal = "Phys. Rev. Lett.",
    volume = "132",
    number = "13",
    pages = "131801",
    year = "2024"
}

@article{LHCb:2023gel,
    author = "Aaij, Roel and others",
    collaboration = "LHCb",
    title = "{Determination of short- and long-distance contributions in $B^0\to K^{*0}\mu^+\mu^-$ decays}",
    eprint = "2312.09102",
    archivePrefix = "arXiv",
    primaryClass = "hep-ex",
    reportNumber = "LHCb-PAPER-2023-032, CERN-EP-2023-237",
    doi = "10.1103/PhysRevD.109.052009",
    journal = "Phys. Rev. D",
    volume = "109",
    number = "5",
    pages = "052009",
    year = "2024"
}

@article{LHCb:2024onj,
    author = "Aaij, Roel and others",
    collaboration = "LHCb",
    title = "{Comprehensive analysis of local and nonlocal amplitudes in the $B^0\to K^{*0}\mu^+\mu^-$ decay}",
    eprint = "2405.17347",
    archivePrefix = "arXiv",
    primaryClass = "hep-ex",
    reportNumber = "LHCb-PAPER-2024-011, CERN-EP-2024-122",
    doi = "10.1007/JHEP09(2024)026",
    journal = "JHEP",
    volume = "09",
    pages = "026",
    year = "2024",
    note = "[Erratum: JHEP 05, 208 (2025)]"
}

@article{Lyons:2013yja,
    author = "Lyons, Louis",
    title = "{Discovering the Significance of 5 sigma}",
    eprint = "1310.1284",
    archivePrefix = "arXiv",
    primaryClass = "physics.data-an",
    month = "10",
    year = "2013"
}

@article{Cowan:2010js,
    author = "Cowan, Glen and Cranmer, Kyle and Gross, Eilam and Vitells, Ofer",
    title = "{Asymptotic formulae for likelihood-based tests of new physics}",
    eprint = "1007.1727",
    archivePrefix = "arXiv",
    primaryClass = "physics.data-an",
    doi = "10.1140/epjc/s10052-011-1554-0",
    journal = "Eur. Phys. J. C",
    volume = "71",
    pages = "1554",
    year = "2011",
    note = "[Erratum: Eur.Phys.J.C 73, 2501 (2013)]"
}

@article{Descotes-Genon:2012isb,
    author = "Descotes-Genon, Sebastien and Matias, Joaquim and Ramon, Marc and Virto, Javier",
    title = "{Implications from clean observables for the binned analysis of $B \to K^* \mu^+\mu^-$ at large recoil}",
    eprint = "1207.2753",
    archivePrefix = "arXiv",
    primaryClass = "hep-ph",
    reportNumber = "UAB-FT-275, LPT-ORSAY-12-81, UAB-FT-710",
    doi = "10.1007/JHEP01(2013)048",
    journal = "JHEP",
    volume = "01",
    pages = "048",
    year = "2013"
}

@article{LHCb:2018roe,
    author = "Aaij, Roel and others",
    collaboration = "LHCb",
    title = "{Physics case for an LHCb Upgrade II - Opportunities in flavour physics, and beyond, in the HL-LHC era}",
    eprint = "1808.08865",
    archivePrefix = "arXiv",
    primaryClass = "hep-ex",
    reportNumber = "LHCB-PUB-2018-009, CERN-LHCC-2018-027",
    month = "8",
    year = "2018"
}

@article{ATLAS:2025lrr,
    collaboration = "ATLAS, Belle-II, CMS, LHCb",
    title = "{Projections for Key Measurements in Heavy Flavour Physics}",
    eprint = "2503.24346",
    archivePrefix = "arXiv",
    primaryClass = "hep-ex",
    reportNumber = "ATL-PHYS-PUB-2025-020, CMS-BPH-25-001, LHCb-PUB-2025-008, Belle II Preprint 2025-007, KEK Preprint 2025-5",
    month = "3",
    year = "2025"
}

@article{Bordone:2025cde,
    author = "Bordone, Marzia and Cornella, Claudia and Davighi, Joe",
    title = "{Precision Tests in $b\to s\ell^+\ell^-$ ($\ell=e,\mu$) at FCC-ee}",
    eprint = "2503.22635",
    archivePrefix = "arXiv",
    primaryClass = "hep-ph",
    reportNumber = "CERN-TH-2025-065, ZU-TH 22/25",
    doi = "10.1140/epjc/s10052-025-14696-8",
    journal = "Eur. Phys. J. C",
    volume = "85",
    number = "9",
    pages = "995",
    year = "2025"
}

@article{deBlas:2025gyz,
    author = "de Blas, Jorge and others",
    title = "{Physics Briefing Book: Input for the 2026 update of the European Strategy for Particle Physics}",
    eprint = "2511.03883",
    archivePrefix = "arXiv",
    primaryClass = "hep-ex",
    reportNumber = "CERN--2025-008, CERN-ESU-2025-001",
    doi = "10.23731/CYRM-2025-008",
    journal = "CERN Yellow Rep. Monogr.",
    volume = "8",
    year = "2025"
}

@article{Vagnoni:2025qfv,
    author = "Vagnoni, Vincenzo",
    collaboration = "LHCb",
    title = "{Discovery potential of LHCb Upgrade II}",
    eprint = "2503.23087",
    archivePrefix = "arXiv",
    primaryClass = "hep-ex",
    reportNumber = "LHCb-PUB-2025-001, CERN-LHCb-PUB-2025-001",
    month = "3",
    year = "2025"
}

@article{Allwicher:2025bub,
    author = "Allwicher, Lukas and Isidori, Gino and Pesut, Marko",
    title = "{Flavored circular collider: cornering New Physics at FCC-ee via flavor-changing processes}",
    eprint = "2503.17019",
    archivePrefix = "arXiv",
    primaryClass = "hep-ph",
    reportNumber = "DESY-25-046",
    doi = "10.1140/epjc/s10052-025-14359-8",
    journal = "Eur. Phys. J. C",
    volume = "85",
    number = "6",
    pages = "631",
    year = "2025"
}

@article{Charles:2020dfl,
    author = "Charles, J{\'e}r{\^o}me and Descotes-Genon, S{\'e}bastien and Ligeti, Zoltan and Monteil, St{\'e}phane and Papucci, Michele and Trabelsi, Karim and Vale Silva, Luiz",
    title = "{New physics in $B$ meson mixing: future sensitivity and limitations}",
    eprint = "2006.04824",
    archivePrefix = "arXiv",
    primaryClass = "hep-ph",
    doi = "10.1103/PhysRevD.102.056023",
    journal = "Phys. Rev. D",
    volume = "102",
    number = "5",
    pages = "056023",
    year = "2020"
}

@article{Bharucha:2015bzk,
    author = "Bharucha, Aoife and Straub, David M. and Zwicky, Roman",
    title = "{$B\to V\ell^+\ell^-$ in the Standard Model from light-cone sum rules}",
    eprint = "1503.05534",
    archivePrefix = "arXiv",
    primaryClass = "hep-ph",
    reportNumber = "TUM-HEP-957-14, CP3-Origins-2015-010, DIAS-2015-10",
    doi = "10.1007/JHEP08(2016)098",
    journal = "JHEP",
    volume = "08",
    pages = "098",
    year = "2016"
}

@article{Gubernari:2018wyi,
    author = "Gubernari, Nico and Kokulu, Ahmet and van Dyk, Danny",
    title = "{$B\to P$ and $B\to V$ Form Factors from $B$-Meson Light-Cone Sum Rules beyond Leading Twist}",
    eprint = "1811.00983",
    archivePrefix = "arXiv",
    primaryClass = "hep-ph",
    reportNumber = "EOS-2018-02, TUM-HEP-1172/18",
    doi = "10.1007/JHEP01(2019)150",
    journal = "JHEP",
    volume = "01",
    pages = "150",
    year = "2019"
}

@article{Horgan:2013hoa,
    author = "Horgan, Ronald R. and Liu, Zhaofeng and Meinel, Stefan and Wingate, Matthew",
    title = "{Lattice QCD calculation of form factors describing the rare decays $B \to K^* \ell^+ \ell^-$ and $B_s \to \phi \ell^+ \ell^-$}",
    eprint = "1310.3722",
    archivePrefix = "arXiv",
    primaryClass = "hep-lat",
    reportNumber = "DAMTP-2013-45, MIT-CTP-4507",
    doi = "10.1103/PhysRevD.89.094501",
    journal = "Phys. Rev. D",
    volume = "89",
    number = "9",
    pages = "094501",
    year = "2014"
}

@article{Parrott:2022rgu,
    author = "Parrott, W. G. and Bouchard, C. and Davies, C. T. H.",
    collaboration = "(HPQCD collaboration){\textsection}, HPQCD",
    title = "{$B\to K$ and $D\to K$ form factors from fully relativistic lattice QCD}",
    eprint = "2207.12468",
    archivePrefix = "arXiv",
    primaryClass = "hep-lat",
    doi = "10.1103/PhysRevD.107.014510",
    journal = "Phys. Rev. D",
    volume = "107",
    number = "1",
    pages = "014510",
    year = "2023"
}

@article{Bailey:2015dka,
    author = "Bailey, Jon A. and others",
    title = "{$B\to Kl^+l^-$ Decay Form Factors from Three-Flavor Lattice QCD}",
    eprint = "1509.06235",
    archivePrefix = "arXiv",
    primaryClass = "hep-lat",
    reportNumber = "FERMILAB-PUB-15-403-T",
    doi = "10.1103/PhysRevD.93.025026",
    journal = "Phys. Rev. D",
    volume = "93",
    number = "2",
    pages = "025026",
    year = "2016"
}

@article{FermilabLattice:2015cdh,
    author = "Bailey, Jon A. and others",
    collaboration = "Fermilab Lattice, MILC",
    title = "{$B\to\pi\ell\ell$ form factors for new-physics searches from lattice QCD}",
    eprint = "1507.01618",
    archivePrefix = "arXiv",
    primaryClass = "hep-ph",
    reportNumber = "FERMILAB-PUB-15-288-T",
    doi = "10.1103/PhysRevLett.115.152002",
    journal = "Phys. Rev. Lett.",
    volume = "115",
    number = "15",
    pages = "152002",
    year = "2015"
}

@article{Alguero:2023jeh,
    author = "Alguer{\'o}, Marcel and Biswas, Aritra and Capdevila, Bernat and Descotes-Genon, S{\'e}bastien and Matias, Joaquim and Novoa-Brunet, Mart{\'\i}n",
    title = "{To (b)e or not to (b)e: no electrons at LHCb}",
    eprint = "2304.07330",
    archivePrefix = "arXiv",
    primaryClass = "hep-ph",
    reportNumber = "BARI-TH/23-747",
    doi = "10.1140/epjc/s10052-023-11824-0",
    journal = "Eur. Phys. J. C",
    volume = "83",
    number = "7",
    pages = "648",
    year = "2023"
}

@article{Altmannshofer:2021qrr,
    author = "Altmannshofer, Wolfgang and Stangl, Peter",
    title = "{New physics in rare B decays after Moriond 2021}",
    eprint = "2103.13370",
    archivePrefix = "arXiv",
    primaryClass = "hep-ph",
    doi = "10.1140/epjc/s10052-021-09725-1",
    journal = "Eur. Phys. J. C",
    volume = "81",
    number = "10",
    pages = "952",
    year = "2021"
}

@article{Hurth:2023jwr,
    author = "Hurth, T. and Mahmoudi, F. and Neshatpour, S.",
    title = "{$B$ anomalies in the post $R_{K^{(*)}}$ era}",
    eprint = "2310.05585",
    archivePrefix = "arXiv",
    primaryClass = "hep-ph",
    reportNumber = "CERN-TH-2023-182, MITP-23-54",
    doi = "10.1103/PhysRevD.108.115037",
    journal = "Phys. Rev. D",
    volume = "108",
    number = "11",
    pages = "115037",
    year = "2023"
}

@article{LHCb:2012de,
    author = "Aaij, R and others",
    collaboration = "LHCb",
    title = "{First observation of the decay $B^{+} \rightarrow \pi^{+} \mu^{+} \mu^{-}$}",
    eprint = "1210.2645",
    archivePrefix = "arXiv",
    primaryClass = "hep-ex",
    reportNumber = "LHCB-PAPER-2012-020, CERN-PH-EP-2012-284",
    doi = "10.1007/JHEP12(2012)125",
    journal = "JHEP",
    volume = "12",
    pages = "125",
    year = "2012"
}

@article{LHCb:2015hsa,
    author = "Aaij, Roel and others",
    collaboration = "LHCb",
    title = "{First measurement of the differential branching fraction and $C\!P$ asymmetry of the $B^\pm\to\pi^\pm\mu^+\mu^-$ decay}",
    eprint = "1509.00414",
    archivePrefix = "arXiv",
    primaryClass = "hep-ex",
    reportNumber = "LHCB-PAPER-2015-035, CERN-PH-EP-2015-219",
    doi = "10.1007/JHEP10(2015)034",
    journal = "JHEP",
    volume = "10",
    pages = "034",
    year = "2015"
}

@article{Ali:2013zfa,
    author = "Ali, Ahmed and Parkhomenko, Alexander Ya. and Rusov, Aleksey V.",
    title = "{Precise Calculation of the Dilepton Invariant-Mass Spectrum and the Decay Rate in $B^\pm \to \pi^\pm \mu^+ \mu^-$ in the SM}",
    eprint = "1312.2523",
    archivePrefix = "arXiv",
    primaryClass = "hep-ph",
    reportNumber = "DESY-13-153",
    doi = "10.1103/PhysRevD.89.094021",
    journal = "Phys. Rev. D",
    volume = "89",
    number = "9",
    pages = "094021",
    year = "2014"
}

@article{Hambrock:2015wka,
    author = "Hambrock, Christian and Khodjamirian, Alexander and Rusov, Aleksey",
    title = "{Hadronic effects and observables in $B\to \pi\ell^{+}\ell^{-}$ decay at large recoil}",
    eprint = "1506.07760",
    archivePrefix = "arXiv",
    primaryClass = "hep-ph",
    reportNumber = "SI-HEP-2015-10, QFET-2015-11",
    doi = "10.1103/PhysRevD.92.074020",
    journal = "Phys. Rev. D",
    volume = "92",
    number = "7",
    pages = "074020",
    year = "2015"
}

@article{Capdevila:2017bsm,
    author = "Capdevila, Bernat and Crivellin, Andreas and Descotes-Genon, S{\'e}bastien and Matias, Joaquim and Virto, Javier",
    title = "{Patterns of New Physics in $b\to s\ell^+\ell^-$ transitions in the light of recent data}",
    eprint = "1704.05340",
    archivePrefix = "arXiv",
    primaryClass = "hep-ph",
    reportNumber = "PSI-PR-17-05, LPT-ORSAY-17-19",
    doi = "10.1007/JHEP01(2018)093",
    journal = "JHEP",
    volume = "01",
    pages = "093",
    year = "2018"
}

@article{Biswas:2022lhu,
    author = "Biswas, Aritra and Nandi, Soumitra and Patra, Sunando Kumar and Ray, Ipsita",
    title = "{Study of the $b\to d\ell\ell$ transitions in the Standard Model and test of New Physics sensitivities}",
    eprint = "2208.14463",
    archivePrefix = "arXiv",
    primaryClass = "hep-ph",
    doi = "10.1007/JHEP03(2023)247",
    journal = "JHEP",
    volume = "03",
    pages = "247",
    year = "2023"
}

@article{Bause:2022rrs,
    author = "Bause, Rigo and Gisbert, Hector and Golz, Marcel and Hiller, Gudrun",
    title = "{Model-independent analysis of $b \rightarrow d$ processes}",
    eprint = "2209.04457",
    archivePrefix = "arXiv",
    primaryClass = "hep-ph",
    reportNumber = "DO-TH 21/30",
    doi = "10.1140/epjc/s10052-023-11586-9",
    journal = "Eur. Phys. J. C",
    volume = "83",
    number = "5",
    pages = "419",
    year = "2023"
}

@article{Rusov:2019ixr,
    author = "Rusov, Aleksey V.",
    title = "{Probing New Physics in $b \to d$ transitions}",
    eprint = "1911.12819",
    archivePrefix = "arXiv",
    primaryClass = "hep-ph",
    reportNumber = "IPPP/19/88",
    doi = "10.1007/JHEP07(2020)158",
    journal = "JHEP",
    volume = "07",
    pages = "158",
    year = "2020"
}

@article{Belle:2001oey,
    author = "Abe, Kazuo and others",
    collaboration = "Belle",
    title = "{Observation of the decay $B \to K \ell^{+} \ell^{-}$}",
    eprint = "hep-ex/0109026",
    archivePrefix = "arXiv",
    reportNumber = "KEK-PREPRINT-2001-118, BELLE-PREPRINT-2001-13, DPNU-01-30",
    doi = "10.1103/PhysRevLett.88.021801",
    journal = "Phys. Rev. Lett.",
    volume = "88",
    pages = "021801",
    year = "2002"
}

@article{LHCb:2014vgu,
    author = "Aaij, Roel and others",
    collaboration = "LHCb",
    title = "{Test of lepton universality using $B^{+}\rightarrow K^{+}\ell^{+}\ell^{-}$ decays}",
    eprint = "1406.6482",
    archivePrefix = "arXiv",
    primaryClass = "hep-ex",
    reportNumber = "CERN-PH-EP-2014-140, LHCB-PAPER-2014-024",
    doi = "10.1103/PhysRevLett.113.151601",
    journal = "Phys. Rev. Lett.",
    volume = "113",
    pages = "151601",
    year = "2014"
}

@article{Frezzotti:2025hif,
    author = "Frezzotti, Roberto and Tantalo, Nazario and Gagliardi, Giuseppe and Lubicz, Vittorio and Martinelli, Guido and Sachrajda, Chris T. and Sanfilippo, Francesco and Simula, Silvano and Silvestrini, Luca",
    title = "{Theoretical framework for lattice QCD computations of $B\to K\ell^+\ell^-$ and $\bar B_s\to\ell^+\ell^-\gamma$ decays rates, including contributions from charming penguin diagrams}",
    eprint = "2508.03655",
    archivePrefix = "arXiv",
    primaryClass = "hep-lat",
    doi = "10.1103/qk4f-1dv5",
    journal = "Phys. Rev. D",
    volume = "113",
    number = "3",
    pages = "034509",
    year = "2026"
}

@article{CLEO:1993nic,
    author = "Ammar, R. and others",
    collaboration = "CLEO",
    title = "{Evidence for penguins: First observation of $B\to K^*(892)\gamma$}",
    reportNumber = "CLNS-93-1212, CLEO-93-06",
    doi = "10.1103/PhysRevLett.71.674",
    journal = "Phys. Rev. Lett.",
    volume = "71",
    pages = "674--678",
    year = "1993"
}

@article{Lucha:2006vc,
    author = "Lucha, Wolfgang and Melikhov, Dmitri and Simula, Silvano",
    title = "{Dispersion representations and anomalous singularities of the triangle diagram}",
    eprint = "hep-ph/0610330",
    archivePrefix = "arXiv",
    doi = "10.1103/PhysRevD.75.016001",
    journal = "Phys. Rev. D",
    volume = "75",
    pages = "016001",
    year = "2007",
    note = "[Erratum: Phys.Rev.D 92, 019901 (2015)]"
}

@article{Gopal:2024mgb,
    author = "Gopal, Abinand and Gubernari, Nico",
    title = "{Unitarity bounds with subthreshold and anomalous cuts for
$b$-hadron decays}",
    eprint = "2412.04388",
    archivePrefix = "arXiv",
    primaryClass = "hep-ph",
    doi = "10.1103/PhysRevD.111.L031501",
    journal = "Phys. Rev. D",
    volume = "111",
    number = "3",
    pages = "L031501",
    year = "2025"
}

@article{Gubernari:2026sqc,
    author = "Gubernari, Nico",
    title = "{Unitarity bounds and form-factor predictions for $B$-meson decays}",
    eprint = "2605.26213",
    archivePrefix = "arXiv",
    primaryClass = "hep-ph",
    reportNumber = "EOS-2026-03",
    doi = "10.1007/JHEP10(2026)067",
    journal = "JHEP",
    volume = "10",
    pages = "067",
    year = "2026"
}

@article{Giani:2023gfq,
    author = "Giani, Tommaso and Magni, Giacomo and Rojo, Juan",
    title = "{SMEFiT: a flexible toolbox for global interpretations of particle physics data with effective field theories}",
    eprint = "2302.06660",
    archivePrefix = "arXiv",
    primaryClass = "hep-ph",
    reportNumber = "Nikhef-2022-023",
    doi = "10.1140/epjc/s10052-023-11534-7",
    journal = "Eur. Phys. J. C",
    volume = "83",
    number = "5",
    pages = "393",
    year = "2023"
}

@article{Celada:2024mcf,
    author = "Celada, Eugenia and Giani, Tommaso and ter Hoeve, Jaco and Mantani, Luca and Rojo, Juan and Rossia, Alejo N. and Thomas, Marion O. A. and Vryonidou, Eleni",
    title = "{Mapping the SMEFT at high-energy colliders: from LEP and the (HL-)LHC to the FCC-ee}",
    eprint = "2404.12809",
    archivePrefix = "arXiv",
    primaryClass = "hep-ph",
    doi = "10.1007/JHEP09(2024)091",
    journal = "JHEP",
    volume = "09",
    pages = "091",
    year = "2024"
}

@article{Gialidi:2026tao,
    author = "Gialidi, Lemonia and Hammou, Elie and Laurent, Kamil and Plakkot, Vaisakh and Rojo, Juan and de Vries, Jordy",
    title = "{Disentangling $V_{ud}$ from New Physics in Beta Decays with the FCC-ee}",
    eprint = "2609.31834",
    archivePrefix = "arXiv",
    primaryClass = "hep-ph",
    month = "9",
    year = "2026"
}

@article{Skilling:2006gxv,
    author = "Skilling, John",
    title = "{Nested sampling for general Bayesian computation}",
    doi = "10.1214/06-BA127",
    journal = "Bayesian Analysis",
    volume = "1",
    number = "4",
    pages = "833--859",
    year = "2006"
}

@article{Trotta:2008qt,
    author = "Trotta, Roberto",
    title = "{Bayes in the sky: Bayesian inference and model selection in cosmology}",
    eprint = "0803.4089",
    archivePrefix = "arXiv",
    primaryClass = "astro-ph",
    doi = "10.1080/00107510802066753",
    journal = "Contemp. Phys.",
    volume = "49",
    pages = "71--104",
    year = "2008"
}

@article{Ciuchini:2026hxy,
    author = "Ciuchini, Marco and Fedele, Marco and Paul, Ayan and Scholze, Josua and Silvestrini, Luca and Simula, Silvano and Valli, Mauro and Vittorio, Ludovico",
    title = "{A Dispersive Look at Rare $B$-meson Semileptonic Decays}",
    eprint = "2607.03531",
    archivePrefix = "arXiv",
    primaryClass = "hep-ph",
    reportNumber = "MITP-26-030",
    month = "7",
    year = "2026"
}

@article{Isidori:2010kg,
    author = "Isidori, Gino and Nir, Yosef and Perez, Gilad",
    title = "{Flavor Physics Constraints for Physics Beyond the Standard Model}",
    eprint = "1002.0900",
    archivePrefix = "arXiv",
    primaryClass = "hep-ph",
    doi = "10.1146/annurev.nucl.012809.104534",
    journal = "Ann. Rev. Nucl. Part. Sci.",
    volume = "60",
    pages = "355",
    year = "2010"
}

@article{Descotes-Genon:2013wba,
    author = "Descotes-Genon, Sebastien and Matias, Joaquim and Virto, Javier",
    title = "{Understanding the $B\to K^*\mu^+\mu^-$ Anomaly}",
    eprint = "1307.5683",
    archivePrefix = "arXiv",
    primaryClass = "hep-ph",
    reportNumber = "UAB-FT-737, LPT-ORSAY-13-58",
    doi = "10.1103/PhysRevD.88.074002",
    journal = "Phys. Rev. D",
    volume = "88",
    pages = "074002",
    year = "2013"
}

@article{Altmannshofer:2013foa,
    author = "Altmannshofer, Wolfgang and Straub, David M.",
    title = "{New Physics in $B \to K^*\mu\mu$?}",
    eprint = "1308.1501",
    archivePrefix = "arXiv",
    primaryClass = "hep-ph",
    reportNumber = "FERMILAB-PUB-13-310-T, MITP-13-047",
    doi = "10.1140/epjc/s10052-013-2646-9",
    journal = "Eur. Phys. J. C",
    volume = "73",
    pages = "2646",
    year = "2013"
}

@article{Hiller:2014yaa,
    author = "Hiller, Gudrun and Schmaltz, Martin",
    title = "{$R_K$ and future $b \to s \ell \ell$ physics beyond the standard model opportunities}",
    eprint = "1408.1627",
    archivePrefix = "arXiv",
    primaryClass = "hep-ph",
    reportNumber = "DO-TH-14-17",
    doi = "10.1103/PhysRevD.90.054014",
    journal = "Phys. Rev. D",
    volume = "90",
    pages = "054014",
    year = "2014"
}

@article{Glashow:2014iga,
    author = "Glashow, Sheldon L. and Guadagnoli, Diego and Lane, Kenneth",
    title = "{Lepton Flavor Violation in $B$ Decays?}",
    eprint = "1411.0565",
    archivePrefix = "arXiv",
    primaryClass = "hep-ph",
    reportNumber = "LAPTH-227-14, CERN-PH-TH-2014-229",
    doi = "10.1103/PhysRevLett.114.091801",
    journal = "Phys. Rev. Lett.",
    volume = "114",
    pages = "091801",
    year = "2015"
}

@article{Greljo:2015mma,
    author = "Greljo, Admir and Isidori, Gino and Marzocca, David",
    title = "{On the breaking of Lepton Flavor Universality in B decays}",
    eprint = "1506.01705",
    archivePrefix = "arXiv",
    primaryClass = "hep-ph",
    reportNumber = "ZU-TH-16-15",
    doi = "10.1007/JHEP07(2015)142",
    journal = "JHEP",
    volume = "07",
    pages = "142",
    year = "2015"
}

@article{Barbieri:2015yvd,
    author = "Barbieri, Riccardo and Isidori, Gino and Pattori, Andrea and Senia, Fabrizio",
    title = "{Anomalies in $B$-decays and $U(2)$ flavour symmetry}",
    eprint = "1512.01560",
    archivePrefix = "arXiv",
    primaryClass = "hep-ph",
    reportNumber = "ZU-TH-44-15",
    doi = "10.1140/epjc/s10052-016-3905-3",
    journal = "Eur. Phys. J. C",
    volume = "76",
    number = "2",
    pages = "67",
    year = "2016"
}

@article{Crivellin:2016ejn,
    author = "Crivellin, Andreas and Fuentes-Martin, Javier and Greljo, Admir and Isidori, Gino",
    title = "{Lepton Flavor Non-Universality in B decays from Dynamical Yukawas}",
    eprint = "1611.02703",
    archivePrefix = "arXiv",
    primaryClass = "hep-ph",
    reportNumber = "PSI-PR-16-13, IFIC-16-78, ZU-TH-40-16",
    doi = "10.1016/j.physletb.2016.12.057",
    journal = "Phys. Lett. B",
    volume = "766",
    pages = "77--85",
    year = "2017"
}

@article{Bordone:2017bld,
    author = "Bordone, Marzia and Cornella, Claudia and Fuentes-Martin, Javier and Isidori, Gino",
    title = "{A three-site gauge model for flavor hierarchies and flavor anomalies}",
    eprint = "1712.01368",
    archivePrefix = "arXiv",
    primaryClass = "hep-ph",
    reportNumber = "ZU-TH-36-17",
    doi = "10.1016/j.physletb.2018.02.011",
    journal = "Phys. Lett. B",
    volume = "779",
    pages = "317--323",
    year = "2018"
}

@article{Crivellin:2015lwa,
    author = "Crivellin, Andreas and D'Ambrosio, Giancarlo and Heeck, Julian",
    title = "{Addressing the LHC flavor anomalies with horizontal gauge symmetries}",
    eprint = "1503.03477",
    archivePrefix = "arXiv",
    primaryClass = "hep-ph",
    reportNumber = "CERN-PH-TH-2015-046, ULB-TH-15-03",
    doi = "10.1103/PhysRevD.91.075006",
    journal = "Phys. Rev. D",
    volume = "91",
    number = "7",
    pages = "075006",
    year = "2015"
}

@article{Celis:2015ara,
    author = "Celis, Alejandro and Fuentes-Martin, Javier and Jung, Mart{\'\i}n and Serodio, Hugo",
    title = "{Family nonuniversal Z' models with protected flavor-changing interactions}",
    eprint = "1505.03079",
    archivePrefix = "arXiv",
    primaryClass = "hep-ph",
    reportNumber = "LMU-ASC-22-15, IFIC-15-23, FLAVOUR(267104)-ERC-95",
    doi = "10.1103/PhysRevD.92.015007",
    journal = "Phys. Rev. D",
    volume = "92",
    number = "1",
    pages = "015007",
    year = "2015"
}

@article{Greljo:2021xmg,
    author = "Greljo, Admir and Stangl, Peter and Thomsen, Anders Eller",
    title = "{A model of muon anomalies}",
    eprint = "2103.13991",
    archivePrefix = "arXiv",
    primaryClass = "hep-ph",
    doi = "10.1016/j.physletb.2021.136554",
    journal = "Phys. Lett. B",
    volume = "820",
    pages = "136554",
    year = "2021"
}

@article{Greljo:2021npi,
    author = "Greljo, Admir and Soreq, Yotam and Stangl, Peter and Thomsen, Anders Eller and Zupan, Jure",
    title = "{Muonic force behind flavor anomalies}",
    eprint = "2107.07518",
    archivePrefix = "arXiv",
    primaryClass = "hep-ph",
    doi = "10.1007/JHEP04(2022)151",
    journal = "JHEP",
    volume = "04",
    pages = "151",
    year = "2022"
}

@article{Jager:2017gal,
    author = {J{\"a}ger, Sebastian and Kirk, Matthew and Lenz, Alexander and Leslie, Kirsten},
    title = "{Charming new physics in rare B-decays and mixing?}",
    eprint = "1701.09183",
    archivePrefix = "arXiv",
    primaryClass = "hep-ph",
    reportNumber = "IPPP-17-5, IPPP/17/5",
    doi = "10.1103/PhysRevD.97.015021",
    journal = "Phys. Rev. D",
    volume = "97",
    number = "1",
    pages = "015021",
    year = "2018"
}

@article{Capdevila:2023yhq,
    author = "Capdevila, Bernat and Crivellin, Andreas and Matias, Joaquim",
    title = "{Review of semileptonic B anomalies}",
    eprint = "2309.01311",
    archivePrefix = "arXiv",
    primaryClass = "hep-ph",
    reportNumber = "PSI-PR-23-33, ZU-TH 50/23",
    doi = "10.1140/epjs/s11734-023-01012-2",
    journal = "Eur. Phys. J. ST",
    volume = "233",
    number = "2",
    pages = "409--428",
    year = "2024"
}

@article{Crivellin:2023zui,
    author = "Crivellin, Andreas and Mellado, Bruce",
    title = "{Anomalies in particle physics and their implications for physics beyond the standard model}",
    eprint = "2309.03870",
    archivePrefix = "arXiv",
    primaryClass = "hep-ph",
    reportNumber = "PSI-PR-23-34, ZU-TH 53/23, ICPP-73",
    doi = "10.1038/s42254-024-00703-6",
    journal = "Nature Rev. Phys.",
    volume = "6",
    number = "5",
    pages = "294--309",
    year = "2024"
}

@article{DiLuzio:2017fdq,
    author = "Di Luzio, Luca and Kirk, Matthew and Lenz, Alexander",
    title = "{Updated $B_s$-mixing constraints on new physics models for $b\to s\ell^+\ell^-$ anomalies}",
    eprint = "1712.06572",
    archivePrefix = "arXiv",
    primaryClass = "hep-ph",
    reportNumber = "IPPP-17-106",
    doi = "10.1103/PhysRevD.97.095035",
    journal = "Phys. Rev. D",
    volume = "97",
    number = "9",
    pages = "095035",
    year = "2018"
}

@article{DiLuzio:2019jyq,
    author = "Di Luzio, Luca and Kirk, Matthew and Lenz, Alexander and Rauh, Thomas",
    title = "{$\Delta M_s$ theory precision confronts flavour anomalies}",
    eprint = "1909.11087",
    archivePrefix = "arXiv",
    primaryClass = "hep-ph",
    reportNumber = "IPPP/19/70",
    doi = "10.1007/JHEP12(2019)009",
    journal = "JHEP",
    volume = "12",
    pages = "009",
    year = "2019"
}

@article{Greljo:2017vvb,
    author = "Greljo, Admir and Marzocca, David",
    title = "{High-$p_T$ dilepton tails and flavor physics}",
    eprint = "1704.09015",
    archivePrefix = "arXiv",
    primaryClass = "hep-ph",
    reportNumber = "ZU-TH-12-17",
    doi = "10.1140/epjc/s10052-017-5119-8",
    journal = "Eur. Phys. J. C",
    volume = "77",
    number = "8",
    pages = "548",
    year = "2017"
}

@article{Capolupo:2026ygh,
    author = "Capolupo, Antonio and Pisacane, Gabriele and Serao, Raoul",
    title = "{Resolving complex flavor-amplitude degeneracies in rare B decays: Z' and S3 mediators}",
    eprint = "2611.39980",
    archivePrefix = "arXiv",
    primaryClass = "hep-ph",
    month = "11",
    year = "2026"
}

@article{Hergt:2021qlh,
    author = "Hergt, Lukas T. and Handley, Will J. and Hobson, Michael P. and Lasenby, Anthony N.",
    title = "{Bayesian evidence for the tensor-to-scalar ratio $r$ and neutrino masses $m_\nu$: Effects of uniform vs logarithmic priors}",
    eprint = "2102.11511",
    archivePrefix = "arXiv",
    primaryClass = "astro-ph.CO",
    doi = "10.1103/PhysRevD.103.123511",
    journal = "Phys. Rev. D",
    volume = "103",
    pages = "123511",
    year = "2021"
}

@article{Hoferichter:2026jlh,
    author = "Hoferichter, Martin and Kubis, Bastian and Mutke, Simon",
    title = "{Reconciling hadronic and partonic analyticity in $b\to s \ell\ell$ transitions}",
    eprint = "2604.01284",
    archivePrefix = "arXiv",
    primaryClass = "hep-ph",
    reportNumber = "EOS-2026-01",
    doi = "10.1016/j.physletb.2026.140841",
    journal = "Phys. Lett. B",
    volume = "881",
    pages = "140841",
    year = "2026"
}

@article{Alvarez-Cartelle:2026nhp,
    author = "Alvarez-Cartelle, P. and Capdevila, B. and Lunghi, E. and Matias, J.",
    title = "{Probing unknown nonperturbative effects in $b\to s\ell\ell$ with inclusive and exclusive observables}",
    eprint = "2605.06567",
    archivePrefix = "arXiv",
    primaryClass = "hep-ph",
    doi = "10.1103/zrp8-84fg",
    journal = "Phys. Rev. D",
    volume = "114",
    number = "7",
    pages = "073009",
    year = "2026"
}

\end{document}